\pdfoutput=1
\documentclass[9pt]{extarticle}

\ifdefined\pdfminorversion\pdfminorversion=7\fi
\usepackage[utf8]{inputenc}
\usepackage[T1]{fontenc}
\IfFileExists{XCharter.sty}{\usepackage{XCharter}}{\usepackage{charter}}                         %
\usepackage[scaled=0.86]{helvet}              %
\IfFileExists{zi4.sty}{\usepackage[varqu,scaled=0.92]{zi4}}{\usepackage{courier}}           %
\usepackage{microtype}
\usepackage{amsmath,amssymb}
\usepackage{url}
\usepackage[square,numbers,sort&compress]{natbib}
\usepackage{booktabs}
\usepackage{tabularx,array}
\newcolumntype{Y}{>{\raggedright\arraybackslash}X}
\usepackage[table]{xcolor}
\usepackage{fancyhdr}
\usepackage{graphicx}
\usepackage{float}
\usepackage{stfloats}
\usepackage{multicol}                        %
\usepackage{placeins}                        %
\usepackage{enumitem}
\usepackage{needspace}
\usepackage[breakable,skins]{tcolorbox}

\definecolor{sg_ink}{HTML}{16120D}
\definecolor{sg_paper}{HTML}{FDFAF3}
\definecolor{sg_paper2}{HTML}{F5F1E7}
\definecolor{sg_solar}{HTML}{E17B1C}
\definecolor{sg_solar_deep}{HTML}{B85E12}
\definecolor{sg_solar_lt}{HTML}{F6E3CC}
\definecolor{sg_green}{HTML}{1B6B4F}
\definecolor{sg_green_deep}{HTML}{124A37}
\definecolor{sg_green_lt}{HTML}{DCE9E2}
\definecolor{sg_mute}{HTML}{7C7264}
\definecolor{sg_body}{HTML}{3B3428}
\definecolor{sg_line}{HTML}{E4DCCC}
\definecolor{sg_line2}{HTML}{D3C9B6}
\definecolor{fig_node}{HTML}{3B3428}
\definecolor{fig_local}{HTML}{1B7A57}
\definecolor{fig_remote}{HTML}{D9741A}
\definecolor{fig_ref}{HTML}{7C7264}
\definecolor{fig_ink}{HTML}{16120D}
\definecolor{mdl_q08}{HTML}{86B6EF}
\definecolor{mdl_q2}{HTML}{3987E5}
\definecolor{mdl_q4}{HTML}{1C5CAB}
\definecolor{mdl_q9}{HTML}{0D366B}
\definecolor{mdl_q27}{HTML}{C2356F}
\definecolor{mdl_moe}{HTML}{A87900}
\definecolor{mdl_l70}{HTML}{16120D}
\definecolor{mdl_inkling}{HTML}{813C0E}
\definecolor{mdl_glm}{HTML}{7C25EA}
\definecolor{mdl_gptoss}{HTML}{B67DB2}
\definecolor{fig_seen}{HTML}{A89F91}
\definecolor{term_graph}{HTML}{2A78D6}
\definecolor{term_bytes}{HTML}{B0457E}
\definecolor{term_trip}{HTML}{D9741A}
\definecolor{term_wait}{HTML}{B9B1A3}

\newcommand{\dOne}{13.0}
\newcommand{\dLocal}{35.3}
\newcommand{\dRemote}{6.3}
\newcommand{\dThree}{3.6}
\newcommand{\gainLocal}{2.7}

\newcommand{\tRemoteLong}{18.8}

\newcommand{\lawC}{27.5}
\newcommand{\lawK}{1.02}
\newcommand{\lawResid}{0.3}

\newcommand{\lawDelays}{10, 20, 50, 100 and 200}
\newcommand{\tokMbit}{2.7}
\newcommand{\rttLan}{0.8}
\newcommand{\rttWan}{115}
\newcommand{\itlRemote}{154}
\newcommand{\computeRemote}{39}

\newcommand{\kbPrompt}{49}
\newcommand{\kbGen}{53}
\newcommand{\mbLongPrompt}{108}

\newcommand{\cRemote}{24}
\newcommand{\cThree}{5.8}
\newcommand{\cGainRemote}{3.8}

\newcommand{\mRemoteLo}{13.7}
\newcommand{\mRemoteHi}{17.2}

\newcommand{\mGainRemoteLo}{2.2}
\newcommand{\mGainRemoteHi}{2.7}

\newcommand{\ctlOne}{46.1}

\newcommand{\ctlLoss}{6}

\newcommand{\loadRemoteMin}{31}

\newcommand{\itlThree}{267}

\newcommand{\sumPred}{261}

\newcommand{\lawRealPct}{5}

\newcommand{\spreadMaxPct}{4}

\newcommand{\spreadCells}{30}

\newcommand{\cGainThree}{1.6}

\newcommand{\cpuLayers}{10}

\newcommand{\fleetNodes}{6}
\newcommand{\fleetGpus}{10}

\newcommand{\pfSeven}{6.88}
\newcommand{\pfThree}{3.44}
\newcommand{\pfTwo}{1.72}
\newcommand{\pfOne}{0.84}
\newcommand{\pfHalf}{0.38}
\newcommand{\pfQuarter}{0.24}
\newcommand{\pvKwp}{30}
\newcommand{\storageKwh}{30}

\newcommand{\capMbit}{42}

\newcommand{\whDecodeOut}{20}

\newcommand{\ramBw}{76.8}

\newcommand{\cpuWeightsGb}{2.8}

\newcommand{\cpuStageLo}{53}
\newcommand{\cpuStageHi}{59}

\newcommand{\itlOne}{77}

\newcommand{\actKb}{20.5}

\newcommand{\capMib}{5}

\newcommand{\rtoMs}{316}

\newcommand{\idleConcOff}{14.4}

\newcommand{\idleConcGain}{3.8}

\newcommand{\idleHeadLo}{8.5}
\newcommand{\idleHeadHi}{10.2}

\newcommand{\gOne}{67.5}
\newcommand{\gTwo}{72.2}

\newcommand{\gpuHeldGb}{16.5}

\newcommand{\wallGOne}{470}
\newcommand{\wallGTwo}{604}

\newcommand{\pwCtlWall}{467}

\newcommand{\pwCtlJ}{356{,}000}

\newcommand{\pwCgOverCtl}{2.3}

\newcommand{\pwLanJ}{200{,}000}

\newcommand{\pwWanJ}{73{,}000}

\newcommand{\pwConcGainLo}{2.6}
\newcommand{\pwConcGainHi}{2.9}

\newcommand{\pwReadings}{5{,}273}
\newcommand{\pwCheckPct}{0.4}
\newcommand{\capDef}{320}
\newcommand{\capKnee}{200}

\newcommand{\capWallDef}{467}
\newcommand{\capWallKnee}{373}

\newcommand{\capLostPct}{5}

\newcommand{\capTokGainPct}{19}

\newcommand{\capRestW}{170}

\newcommand{\plqWarmPct}{6}

\newcommand{\plrSpeedLostPct}{3}

\newcommand{\plrTokGainPct}{21}
\newcommand{\stepWallLo}{1.2}
\newcommand{\stepWallHi}{2.4}

\newcommand{\flKwh}{3{,}230}
\newcommand{\flDaysMax}{84}
\newcommand{\flDaysMin}{48}
\newcommand{\flIdleLo}{36}
\newcommand{\flIdleHi}{201}
\newcommand{\flBusyLo}{249}
\newcommand{\flBusyHi}{1{,}455}
\newcommand{\flShareLo}{51}
\newcommand{\flShareHi}{74}
\newcommand{\flFloorLo}{22}
\newcommand{\flFloorHi}{53}
\newcommand{\flOverSmallLo}{1.42}
\newcommand{\flOverSmallHi}{1.96}
\newcommand{\flOverBigLo}{1.35}
\newcommand{\flOverBigHi}{1.74}
\newcommand{\flFloorOthersHi}{38}
\newcommand{\flWpfBigLo}{208}
\newcommand{\flWpfBigHi}{235}
\newcommand{\flWpfSmallLo}{532}
\newcommand{\flWpfSmallHi}{1{,}829}

\newcommand{\flSiteMean}{1{,}479}
\newcommand{\flSiteMax}{3{,}656}
\newcommand{\flSiteHours}{2{,}122}
\newcommand{\flSixMean}{1{,}919}

\newcommand{\flHourSpread}{5}
\newcommand{\flRegBefore}{107}
\newcommand{\flRegAfter}{168}

\newcommand{\solYear}{2023}
\newcommand{\solDirect}{39}
\newcommand{\solBatt}{86}

\newcommand{\solHeatPct}{60}

\newcommand{\agSessions}{32}
\newcommand{\agTurns}{10}
\newcommand{\agLlReqLo}{12}
\newcommand{\agLlReqHi}{17}
\newcommand{\agLlReadLo}{48}
\newcommand{\agLlReadHi}{52}

\newcommand{\agPinRemote}{6}

\newcommand{\agPinCardMax}{12}

\newcommand{\agEvalTimes}{3.2}
\newcommand{\agFirstLlLo}{189}
\newcommand{\agFirstLlHi}{230}
\newcommand{\agFirstPinLo}{90}
\newcommand{\agFirstPinHi}{92}
\newcommand{\agTpsGainHi}{19}
\newcommand{\tsPrompt}{512}
\newcommand{\tsLayers}{28}
\newcommand{\tsWholeMs}{12.1}

\newcommand{\tsLayersLanMs}{19.5}
\newcommand{\tsLayersSitesMs}{134}

\newcommand{\tsLanMs}{44.1}

\newcommand{\tsOptMs}{166}

\newcommand{\tsSitesTwoS}{3.2}

\newcommand{\tsShareLo}{66}
\newcommand{\tsShareHi}{67}

\newcommand{\tsTokens}{64}
\newcommand{\tsLanOverWhole}{3.6}
\newcommand{\tsOptOver}{20}
\newcommand{\svInkB}{26}
\newcommand{\svInkGb}{19.6}
\newcommand{\svInkOne}{165}

\newcommand{\svInkLan}{11.4}

\newcommand{\svIkOne}{36.6}
\newcommand{\svIkCpu}{55.3}
\newcommand{\svIkCpuGb}{3.0}
\newcommand{\svIkTwo}{16.5}
\newcommand{\svIkLan}{2.1}
\newcommand{\svIkWan}{0.02}
\newcommand{\svGlmB}{753}
\newcommand{\svGlmGb}{464}
\newcommand{\svGlmOne}{26.3}
\newcommand{\svGlmLoad}{255}
\newcommand{\svGlmLoadN}{64}
\newcommand{\svGlmWallLoad}{2{,}072}

\newcommand{\svGlmFirstMillion}{6.4\,min}

\newcommand{\egOnePct}{3}
\newcommand{\egLoadLo}{1.5}
\newcommand{\egLoadHi}{2.4}
\newcommand{\egFirstLo}{1.5}
\newcommand{\egFirstHi}{3.8}
\newcommand{\egBytesLo}{2.3}
\newcommand{\egBytesHi}{2.5}
\newcommand{\egWattLo}{180}
\newcommand{\egWattHi}{290}

\newcommand{\egBigCardG}{26.8}
\newcommand{\egBigCardL}{27.7}
\newcommand{\egBigCardV}{25.8}
\newcommand{\egBigRelayG}{6.8}

\newcommand{\egBigRelayV}{4.4}
\newcommand{\egBigVTrips}{1.7}
\newcommand{\egBigVLoad}{414}
\newcommand{\egBigVKwh}{2.5}
\newcommand{\egBigKwhLo}{1.2}
\newcommand{\egBigKwhHi}{1.5}
\newcommand{\ftAdapterMb}{62.5}

\newcommand{\ftRateL}{1{,}785}

\newcommand{\ftKwhZ}{17}
\newcommand{\ftSweepOver}{7}
\newcommand{\ftRound}{60}
\newcommand{\ftThreePct}{93}
\newcommand{\ftStepPct}{12}
\newcommand{\ftLossGap}{0.012}

\newcommand{\ftRateBigHi}{6{,}744}

\newcommand{\ftKwhBigHi}{61}

\newcommand{\ftRateA}{2{,}024}
\newcommand{\ftRateADef}{560}
\newcommand{\ftRateNSub}{3{,}108}
\newcommand{\ftSolvePct}{85}
\newcommand{\ftBothRate}{5{,}591}
\newcommand{\ftBothWall}{754}
\newcommand{\rlPoolTps}{7{,}121}
\newcommand{\rlPoolPct}{98.4}
\newcommand{\rlStepWorst}{2.1}
\newcommand{\rlPoolCells}{12.55}
\newcommand{\rlEqualPct}{13}

\newcommand{\rlCellLo}{447}
\newcommand{\rlCellHi}{1{,}586}

\newcommand{\rlUone}{57.9}
\newcommand{\rlUtwo}{8.0}

\newcommand{\rlFormMax}{3}

\newcommand{\rlBudgetDirect}{7}
\newcommand{\rlBudgetOneMs}{15}
\newcommand{\rlMonth}{1{,}500}
\newcommand{\rlMonthLo}{2.6}
\newcommand{\rlMonthHi}{10.3}
\newcommand{\rlScale}{500}
\newcommand{\rlScaleSeven}{73}
\newcommand{\rlScaleQuarter}{2{,}084}
\newcommand{\rlScaleTpsSeven}{0.27}
\newcommand{\rlScaleTpsQuarter}{0.79}
\newcommand{\rlScaleMwhSeven}{2.5}
\newcommand{\rlScaleMwhQuarter}{20}
\newcommand{\rlScaleTimes}{40}

\newcommand{\rlSevenKw}{1.5}
\newcommand{\rlKwhLo}{4.9}
\newcommand{\rlKwhHi}{41}

\newcommand{\rlLargeHeldLo}{6}
\newcommand{\rlLargeHeldHi}{8}

\newcommand{\pmTwoPct}{89}

\newcommand{\pmTwoUse}{44}

\newcommand{\pmTwoSmall}{31}

\newcommand{\pmTwsPct}{99}
\newcommand{\pmTwsSmall}{10}

\newcommand{\pmNineSmall}{23}
\newcommand{\pmTwsUse}{88}
\newcommand{\pmGoGb}{63}
\newcommand{\pmGoB}{117}
\newcommand{\pmGoOne}{196}
\newcommand{\pmGoCard}{721}
\newcommand{\pmGoCardN}{128}
\newcommand{\pmGoUse}{78}

\newcommand{\pmGoSixPct}{93}

\newcommand{\pmGoSmall}{2.0}

\newcommand{\pmNineUse}{68}
\newcommand{\pmNineTwoPct}{37}

\newcommand{\pmTwoThreeTimes}{2.4}

\newcommand{\pmGoGib}{59}

\newcommand{\qfFileGb}{33}
\newcommand{\qfCardGb}{21}
\newcommand{\qfTablesGb}{12}
\newcommand{\qfOneMs}{5.7}
\newcommand{\qfOneTps}{175}
\newcommand{\qfTwoMs}{5.9}

\newcommand{\qfJoinMs}{10.3}

\newcommand{\qfJoinRt}{2.1}
\newcommand{\qfRelayTps}{4.2}
\newcommand{\qfCard}{810}

\newcommand{\qfSevenTps}{3{,}032}
\newcommand{\qfThreeTps}{1{,}494}
\newcommand{\qfSevenPct}{94}
\newcommand{\qfThreePct}{92}
\newcommand{\qfUse}{65}

\newcommand{\qfSevenWait}{254}
\newcommand{\qfSevenCardW}{302}

\newcommand{\qfHoldCardW}{10}

\newcommand{\qfSevenKwh}{7.5}
\newcommand{\qfSevenKwhOne}{5.2}
\newcommand{\qfCardsOnlyKwh}{9.6}

\newcommand{\qfExWhole}{73}
\newcommand{\qfExPart}{291}
\newcommand{\qfExMwhWhole}{2.6}
\newcommand{\qfExMwhPart}{3.9}

\newcommand{\qfExTps}{0.22}
\newcommand{\qfExTpsPart}{0.24}

\newcommand{\qfLoadMid}{32}

\newcommand{\qfLoadMidOwn}{24}
\newcommand{\qfLoadTopOwn}{6.4}

\newcommand{\qfRelayMs}{235}
\newcommand{\qfRelayRt}{108}
\newcommand{\qfJoinTrips}{two}
\newcommand{\qfJoinSlope}{2.0}
\newcommand{\qfJoinBase}{6.7}

\newcommand{\qfRefTrips}{one}
\newcommand{\qfRelayLoadN}{four}
\newcommand{\qfRelayLoad}{5}
\newcommand{\qfSoneTps}{84}

\newcommand{\qfSeTps}{83}

\newcommand{\qfSlMs}{234}
\newcommand{\qfSoneLoadN}{four}
\newcommand{\qfSoneLoad}{92}
\newcommand{\qfSoneW}{305}
\newcommand{\qfSoneKwh}{1.1}

\newcommand{\qfSrvTwo}{1{,}014}

\newcommand{\qfFilledSeven}{3{,}964}
\newcommand{\qfFilledThree}{1{,}970}

\newcommand{\qfFilledPct}{30}
\newcommand{\qfPromptRate}{7{,}300}
\newcommand{\qfGenRate}{1{,}400}
\newcommand{\qfMixErr}{0.6}
\newcommand{\qfLineErr}{0.5}
\newcommand{\qfLongS}{29}

\newcommand{\pxGoBothOne}{51}
\newcommand{\pxGoBothLoad}{75}
\newcommand{\pxGoBothMem}{15}
\newcommand{\pxGoBothLanOne}{58}
\newcommand{\pxGoBothLanLoad}{83}
\newcommand{\pxGoBothLanTook}{7}
\newcommand{\pxGoBothFarOne}{8.3}
\newcommand{\pxGoBothFarLoad}{24}
\newcommand{\pxGoBothFarTook}{12}
\newcommand{\pxGoAutoOne}{2.2}
\newcommand{\pxTwsOne}{12}
\newcommand{\pxTwsLoad}{49}
\newcommand{\pxTwsLanOne}{35}
\newcommand{\pxTwsLanLoad}{102}
\newcommand{\pxGlmFiveOne}{26.2}
\newcommand{\pxGlmFiveLoad}{296}
\newcommand{\pxGlmSixLoad}{383}
\newcommand{\pxGlmPairOne}{40.7}
\newcommand{\pxGlmPairPct}{55}
\newcommand{\pxGlmPairLoad}{393}

\newcommand{\pxGlmSevenOne}{4.7}
\newcommand{\pxGlmSevenLoad}{116}
\newcommand{\pxGlmSevenN}{256}
\newcommand{\pxGlmSevenTrips}{13}

\newcommand{\pvmDays}{21}

\newcommand{\pvmLoadKwh}{911}
\newcommand{\pvmDirectPct}{19}
\newcommand{\pvmBattPct}{17}
\newcommand{\pvmGridPct}{64}
\newcommand{\pvmBattFromGridPct}{38}
\newcommand{\pvmLastDay}{2~December}

\newcommand{\pvmNodesPct}{53}
\newcommand{\pvmNodesDirectPct}{20}
\newcommand{\pvmNodesBattPct}{15}
\newcommand{\pvmNodesGridPct}{65}
\newcommand{\ttcHoursLo}{0.7}
\newcommand{\ttcHoursHi}{4.9}
\newcommand{\ttcMinLo}{41}
\newcommand{\ttcMinHi}{50}
\newcommand{\ttcBoughtLo}{17}
\newcommand{\ttcBoughtHi}{28}

\newcommand{\ttcHostPassMin}{4}

\newcommand{\plGG}{GPU~+~GPU}
\newcommand{\plCG}{CPU~+~GPU}

\newcommand{\plMix}{inter-~+~intra-network}
\newcommand{\plTwo}{inter-network~$\times$\,2}
\newcommand{\mkGpu}{\plmark[2.3pt]{diamond*}{}}
\newcommand{\mkCpu}{\plmark[2.3pt]{diamond*}{fill=sg_paper}}
\newcommand{\mkLan}{\plmark[1.7pt]{*}{}}
\newcommand{\mkWan}{\plmark[1.8pt]{square*}{}}
\newcommand{\mkMix}{\plmark[2.2pt]{triangle*}{}}
\newcommand{\mkTwo}{\plmark[2.2pt]{triangle*}{rotate=180}}
\newcommand{\mkGG}{\twmark}
\newcommand{\optName}{direct}

\newcommand{\poolMemN}{16}
\newcommand{\poolMemA}{32}

\newcommand{\amdOne}{29.7}

\newcommand{\bigGb}{54.7}

\newcommand{\bigShortGb}{3.2}

\newcommand{\bigAloneCpu}{26}

\newcommand{\bK}{32}

\newcommand{\bWanMax}{17.9}

\newcommand{\bWanFourGain}{2.5}

\newcommand{\mdFiles}{19}
\newcommand{\mdRuns}{56}

\newcommand{\mdTopTps}{255}
\newcommand{\mdCardLowTps}{19.9}

\newcommand{\mdFitN}{15}
\newcommand{\mdFixMs}{2.7}
\newcommand{\mdFitGbs}{570}
\newcommand{\mdFitPct}{89}
\newcommand{\mdFitRes}{12}

\newcommand{\mdLanLossHi}{14}

\newcommand{\mdWanLo}{6.1}
\newcommand{\mdWanHi}{8.1}

\newcommand{\mdSevGb}{41.9}

\newcommand{\mdSevCpuGb}{13.5}
\newcommand{\mdSevOne}{3.41}
\newcommand{\mdSevLan}{5.88}

\newcommand{\mdSevLanOver}{1.7}
\newcommand{\mdSevWan}{4.55}

\newcommand{\mdSevAll}{4.86}

\newcommand{\mdSixOne}{2.31}
\newcommand{\mdSixLan}{3.46}

\newcommand{\mdSixAll}{4.52}

\newcommand{\mdCpuLo}{52}
\newcommand{\mdCpuHi}{56}
\newcommand{\mdCpuPctLo}{68}
\newcommand{\mdCpuPctHi}{73}
\newcommand{\mdCpuRuns}{4}
\newcommand{\mdCardOverCpu}{10}
\newcommand{\mdBreakGb}{6.2}
\newcommand{\mdBreakMs}{115}
\newcommand{\mdBreakWonLo}{11.4}

\newcommand{\mdBreakLost}{5.9}

\newcommand{\mdZLo}{102}
\newcommand{\mdZHi}{408}
\newcommand{\mdZOverLo}{1.2}
\newcommand{\mdZOverHi}{1.6}

\newcommand{\srLanMs}{0.7}

\newcommand{\cdFiles}{12}

\newcommand{\cdRatioLo}{1.22}
\newcommand{\cdRatioHi}{2.00}

\newcommand{\cdKwhLo}{1.3}
\newcommand{\cdKwhHi}{2.4}

\newcommand{\cdWallN}{403}
\newcommand{\cdWallA}{484}

\newcommand{\twPf}{1.61}
\newcommand{\twMemGb}{48}

\newcommand{\twHeldN}{15}
\newcommand{\twGainLo}{1.02}
\newcommand{\twGainHi}{1.13}

\newcommand{\twSevTps}{14.4}
\newcommand{\twSevOver}{4.2}

\newcommand{\twSixTps}{5.67}
\newcommand{\twSixCpuGb}{5.3}
\newcommand{\twSixOver}{2.5}
\newcommand{\twSixLan}{11.8}

\newcommand{\twWallLo}{428}
\newcommand{\twWallHi}{554}

\newcommand{\twRpcMs}{0.12}

\newcommand{\dpRtt}{4.9}

\newcommand{\dpRttOver}{23}
\newcommand{\dpLegA}{58}
\newcommand{\dpLegB}{57}

\newcommand{\dpOptTps}{22.9}
\newcommand{\dpOptHeadLo}{42}
\newcommand{\dpOptHeadHi}{51}

\newcommand{\dpFirstLongCap}{17.9}

\newcommand{\dpFirstLongOpen}{2.0}

\newcommand{\dpKwh}{200{,}000}

\newcommand{\frRttLo}{0.4}
\newcommand{\frRttHi}{116}
\newcommand{\frCells}{13}
\newcommand{\frErrMax}{6}

\newcommand{\frLimOne}{22}
\newcommand{\frLimThree}{79}

\newcommand{\rpFileGb}{6.2}

\newcommand{\rpAmost}{322}
\newcommand{\rpZmost}{364}

\newcommand{\rpAllSixteen}{1{,}365}
\newcommand{\rpAllSixteenPct}{4}
\newcommand{\rpAllMost}{1{,}386}
\newcommand{\rpAllSum}{1{,}655}

\newcommand{\rpFirstExtra}{231}

\newcommand{\rpSpreadMax}{33}

\newcommand{\stNone}{846{,}000}
\newcommand{\stNmost}{5.78~million}
\newcommand{\stNat}{32}
\newcommand{\stNover}{6.8}

\newcommand{\lyEngine}{31.3}
\newcommand{\lyBest}{34.6}
\newcommand{\lyBestPct}{11}
\newcommand{\lyBestShare}{78}
\newcommand{\lyEngineShare}{35}

\newcommand{\dpLimOne}{12}
\newcommand{\dpLimHead}{71}

\newcommand{\lgFiles}{19}

\newcommand{\lgKwhLo}{0.9}
\newcommand{\lgKwhHi}{2.5}

\newcommand{\lgTwentySevenTps}{64.7}
\newcommand{\lgSeventyTps}{27.6}
\newcommand{\lgSixteenTps}{28.0}
\newcommand{\lgSixteenSmall}{11.8}
\newcommand{\lgSeventySmall}{14.4}
\newcommand{\lgTwentySevenSmall}{31.2}

\newcommand{\lnUpTenPct}{18}

\newcommand{\lnLossOnePct}{61}

\newcommand{\lnBusyPct}{73}

\newcommand{\lnRepWorst}{6}

\newcommand{\lnRepBusyOne}{13}

\newcommand{\dyCells}{10}
\newcommand{\dyMaxPct}{4.2}

\newcommand{\pgEstPct}{18}

\newcommand{\csTwoLo}{7}
\newcommand{\csTwoHi}{21}

\newcommand{\csKwhLessLo}{6}
\newcommand{\csKwhLessHi}{28}

\newcommand{\lrAddsMax}{10}

\newcommand{\lrSplitLo}{1.2}
\newcommand{\lrSplitHi}{2.4}
\newcommand{\lrOneTwentySeven}{429}
\newcommand{\lrFourTwentySeven}{1{,}677}
\newcommand{\lrOneNine}{976}
\newcommand{\lrFourNine}{3{,}801}

\newcommand{\lrFourSeventy}{646}

\newcommand{\lrFourKwhMost}{3.71}

\newcommand{\lrFourSeventyKwhMost}{1.46}
\newcommand{\lrSatLo}{5.7}
\newcommand{\lrSatHi}{7.7}

\newcommand{\lrFourWall}{1{,}626}
\newcommand{\lrSmallTps}{144}

\newcommand{\lgBigEightGb}{74}
\newcommand{\lgBigSixteenGb}{139}
\newcommand{\lgBigEightTps}{19.1}

\newcommand{\lgBigSixteenTps}{11.3}

\newcommand{\ccFiles}{16}
\newcommand{\ccNotHeld}{three}
\newcommand{\ccLo}{2.2}
\newcommand{\ccHi}{3.0}
\newcommand{\ccMed}{2.5}
\newcommand{\ccKwhLo}{1.6}
\newcommand{\ccKwhHi}{2.3}

\newcommand{\ccOverLo}{3.8}
\newcommand{\ccOverHi}{12}
\newcommand{\lrSmallKwhMost}{1.09}

\newcommand{\cxGwDate}{2025}

\newcommand{\cxUsRelLo}{4.5}
\newcommand{\cxUsRelHi}{20}

\newcommand{\cxEuOverUsGw}{90}

\newcommand{\cxEuAutoGw}{227}
\newcommand{\cxEuAutoPct}{19}
\newcommand{\cxEuAutoGrowth}{2.1}

\newcommand{\cxEsGw}{138}
\newcommand{\cxEsCapPct}{11.5}

\newcommand{\cxEsDcPct}{4.7}

\newcommand{\dvCells}{8}
\newcommand{\dvCardMax}{34}

\newcommand{\dvNodeTwoLo}{42}
\newcommand{\dvNodeTwoHi}{59}
\newcommand{\dvNodeOneLo}{17}
\newcommand{\dvNodeOneHi}{31}
\newcommand{\dvSiteBLo}{17}
\newcommand{\dvSiteBHi}{27}
\newcommand{\dvSiteALo}{73}
\newcommand{\dvSiteAHi}{83}

\newcommand{\eqYearMwh}{16.8}
\newcommand{\eqArrayOver}{2.3}

\newcommand{\eqHouseYear}{4.4}

\newcommand{\eqMtokKwhOne}{2.8}
\newcommand{\eqMtokKwhLoaded}{0.27}

\newcommand{\eqTonnesEs}{1.8}

\newcommand{\eqTonnesEu}{2.7}
\newcommand{\eqKmEu}{25{,}700}

\newcommand{\wkResearch}{66}
\newcommand{\wkTraining}{7}
\newcommand{\wkInference}{27}

\newcommand{\krCredit}{0.04}
\newcommand{\krCreditLo}{0.03}
\newcommand{\krCreditHi}{0.06}
\newcommand{\krPrice}{0.18}
\newcommand{\krLo}{0.28}
\newcommand{\krHi}{9.2}
\newcommand{\krFleet}{4.5}
\newcommand{\krSmallLo}{0.28}
\newcommand{\krSmallHi}{0.57}
\newcommand{\krLargeLo}{2.7}
\newcommand{\krLargeHi}{9.2}
\newcommand{\krXLo}{7}
\newcommand{\krXHi}{230}
\newcommand{\krXFleet}{112}

\newcommand{\krCellLo}{0.20}
\newcommand{\krCellHi}{0.79}

\newcommand{\krCellSpread}{4}
\newcommand{\krDaysLo}{45}
\newcommand{\krDaysHi}{83}
\newcommand{\krKwh}{3{,}151}

\newcommand{\krTo}{13~November}
\newcommand{\krWpfSpread}{16}
\newcommand{\krWpfLo}{86}
\newcommand{\krWpfHi}{1{,}348}

\newcommand{\krSgThree}{9.2}
\newcommand{\krSgSeven}{7.7}
\newcommand{\krHourLo}{0.08}
\newcommand{\krHourHi}{5.1}

\newcommand{\krSurHourLo}{0.006}
\newcommand{\krSurHourHi}{0.026}
\newcommand{\krLargeSharePct}{96}
\newcommand{\krBuyXLo}{1.5}
\newcommand{\krBuyXHi}{50}
\newcommand{\krBuyOverLo}{3}
\newcommand{\krBuyOverHi}{6}
\newcommand{\dcCloudRev}{167.7}
\newcommand{\dcCloudGrowth}{55}
\newcommand{\dcCloudA}{26}
\newcommand{\dcCloudB}{19}
\newcommand{\dcCloudC}{16}
\newcommand{\dcAwsInc}{17.8}
\newcommand{\dcAwsRev}{46.0}
\newcommand{\dcAwsMargin}{39}
\newcommand{\dcAwsFcf}{42.4}
\newcommand{\dcAwsCapex}{220}
\newcommand{\dcGcInc}{11.1}
\newcommand{\dcGcRev}{30.7}
\newcommand{\dcGcMargin}{36}
\newcommand{\dcNvDc}{193.7}
\newcommand{\dcNvGm}{71.1}
\newcommand{\dcNvReturned}{41.1}
\newcommand{\dcNvHoldLo}{7}
\newcommand{\dcNvInsiders}{3.9}
\newcommand{\dcCapex}{725}
\newcommand{\dcCapexGrowth}{77}
\newcommand{\dcHourUsd}{2.35}
\newcommand{\dcOwnUsd}{1.17}
\newcommand{\dcKw}{1.37}
\newcommand{\dcEurKwh}{0.13}
\newcommand{\dcUsdEur}{1.16}
\newcommand{\dcHourEur}{2.03}
\newcommand{\dcElecEur}{0.18}
\newcommand{\dcMarginPct}{50}
\newcommand{\dcOwnPct}{41}
\newcommand{\dcElecPct}{9}
\newcommand{\dcKwhEur}{1.48}
\newcommand{\dcKwhMargin}{0.75}
\newcommand{\dcSmallOwnUsd}{1.525}
\newcommand{\dcSmallDebt}{13}
\newcommand{\dcSmallBelowPct}{35}
\newcommand{\dcBomGpus}{24{,}576}
\newcommand{\dcBomOwn}{1.494}
\newcommand{\dcBomMaker}{0.918}
\newcommand{\dcBomElec}{0.159}
\newcommand{\dcBomMakerProfit}{0.65}
\newcommand{\dcMakeCost}{3{,}320}
\newcommand{\dcTopOne}{50.9}
\newcommand{\dcNextNine}{37.2}
\newcommand{\dcNextForty}{11.4}
\newcommand{\dcBottomHalf}{0.6}
\newcommand{\dcTopTenth}{88}
\newcommand{\dcArInvPru}{36.8}
\newcommand{\dcArInvMax}{47.5}
\newcommand{\dcArInvNew}{33.4}
\newcommand{\dcArAnnounced}{70}
\newcommand{\dcArMwPru}{1{,}948}
\newcommand{\dcArMwMax}{2{,}548}
\newcommand{\dcArMwNew}{1{,}695}

\newcommand{\dcArBuildLo}{17{,}600}
\newcommand{\dcArBuildHi}{21{,}600}
\newcommand{\dcArBuildVaLo}{8.0}
\newcommand{\dcArBuildVaHi}{10.8}
\newcommand{\dcArBuildYears}{143{,}500}
\newcommand{\dcArBuildPeak}{37{,}600}
\newcommand{\dcArDirLo}{3{,}100}
\newcommand{\dcArDirHi}{4{,}500}
\newcommand{\dcArJobsLo}{6{,}200}
\newcommand{\dcArJobsHi}{8{,}900}
\newcommand{\dcArDirNewLo}{2{,}000}
\newcommand{\dcArDirNewHi}{3{,}400}
\newcommand{\dcArJobsNewLo}{3{,}700}
\newcommand{\dcArJobsNewHi}{6{,}400}
\newcommand{\dcMeurJobLo}{5.3}
\newcommand{\dcMeurJobHi}{9.0}
\newcommand{\dcMeurJobLoR}{5}
\newcommand{\dcMeurJobHiR}{9}
\newcommand{\dcMeurDirLo}{11}
\newcommand{\dcMeurDirHi}{17}
\newcommand{\dcJobsMwLo}{2.2}
\newcommand{\dcJobsMwHi}{3.5}
\newcommand{\dcDirMwLo}{1.2}
\newcommand{\dcDirMwHi}{1.8}
\newcommand{\dcGwhPerMw}{11}
\newcommand{\dcJobsGwhLo}{0.2}
\newcommand{\dcJobsGwhHi}{0.3}
\newcommand{\dcJobsGwhServers}{0.40}
\newcommand{\dcDirGwhLo}{0.11}
\newcommand{\dcDirGwhHi}{0.16}
\newcommand{\dcArTaxLo}{255}
\newcommand{\dcArTaxHi}{372}
\newcommand{\dcArRelief}{95}
\newcommand{\dcTaxGwhLo}{12}
\newcommand{\dcTaxGwhHi}{13}
\newcommand{\dcWageGwhLo}{8}
\newcommand{\dcWageGwhHi}{9}

\newcommand{\dcMwhEur}{1{,}480}
\newcommand{\dcIndGwhLo}{5}
\newcommand{\dcIndGwhHi}{6}
\newcommand{\dcStayGwhLo}{26}
\newcommand{\dcStayGwhHi}{28}
\newcommand{\dcStaySharePct}{1.8}

\newcommand{\dcLabourCost}{37{,}200}
\newcommand{\krSgThreeMwh}{9{,}200}
\newcommand{\krLoMwh}{280}
\newcommand{\krHiMwh}{9{,}200}
\newcommand{\krFleetMwh}{4{,}500}
\newcommand{\dcArTwhLo}{21.3}
\newcommand{\dcArTwhHi}{27.9}
\newcommand{\dcArTwhXLo}{2.0}
\newcommand{\dcArTwhXHi}{2.6}
\newcommand{\dcArDemand}{10.7}
\newcommand{\dcArFilings}{15.6}
\newcommand{\dcArWaterLo}{4.3}
\newcommand{\dcArWaterHi}{14.1}
\newcommand{\dcArWaterPctLo}{3}
\newcommand{\dcArWaterPctHi}{11}

\newcommand{\dcArMultiplier}{1.35}
\newcommand{\dcCampusPeople}{30}
\newcommand{\dcCampusBuildings}{six}
\newcommand{\dcPromInv}{33.7}
\newcommand{\dcPromJobs}{29{,}900}
\newcommand{\dcPromRev}{12.5}
\newcommand{\dcPromProfit}{294}
\newcommand{\dcPromTax}{85}
\newcommand{\dcPromEntities}{sixteen}
\newcommand{\dcVaJobs}{8{,}000}
\newcommand{\dcVaMw}{5{,}050}
\newcommand{\dcVaJobsMw}{1.6}
\newcommand{\dcVaForgone}{4.1}
\newcommand{\dcVaShare}{60}
\newcommand{\dcVaCents}{22}
\newcommand{\dcGridMw}{6{,}329}
\newcommand{\dcGridPct}{34.2}
\newcommand{\dcGridAll}{15}
\newcommand{\dcGridStratLo}{3.5}
\newcommand{\dcGridStratHi}{4}
\newcommand{\dcGridDenied}{32}
\newcommand{\dcGridProcess}{27}
\newcommand{\dcEsSites}{84}
\newcommand{\dcEsPlanned}{24}
\newcommand{\dcEsTwhNow}{3.1}
\newcommand{\dcEsTwhAll}{18.4}
\newcommand{\dcEsTwhX}{six}
\newcommand{\dcPjmBn}{29.4}
\newcommand{\dcPjmWith}{111.61}
\newcommand{\dcPjmWithout}{101.66}
\newcommand{\dcPjmPct}{9.8}
\newcommand{\dcIePct}{23}
\newcommand{\dcSgThreeMwh}{2.6}
\newcommand{\dcSgThreeNodes}{390}
\newcommand{\dcSplitTotal}{5.2}
\newcommand{\dcSplitChips}{60}
\newcommand{\dcSplitPower}{25}
\newcommand{\dcSplitLand}{15}

\newcommand{\tlRtt}{1.7}

\newcommand{\tlOne}{67.2}
\newcommand{\tlTwo}{71.7}
\newcommand{\tlLan}{63.2}
\newcommand{\tlLanSaid}{63.8}

\newcommand{\tlJoinMs}{1.9}
\newcommand{\tlJoinPct}{12}

\newcommand{\tlKwhOne}{403}

\newcommand{\tlKwhLan}{266}

\newcommand{\lpMaskBytes}{2.1}

\newcommand{\lpBigGb}{53}
\newcommand{\lpBigDur}{2\,h 54\,min}

\newcommand{\lpBigLawPct}{4}
\newcommand{\lpLanBig}{8.1\,min}

\newcommand{\lpCardBig}{2.6\,min}

\newcommand{\lpContext}{204{,}800}
\newcommand{\opRtt}{111}

\newcommand{\opStreamOverDirPct}{21}

\newcommand{\opTps}{6.5}

\newcommand{\opFirstLong}{10.2}

\newcommand{\opBigDur}{50\,min}
\newcommand{\opBigTimes}{3.5}

\newcommand{\opDirBigDur}{9.9\,min}

\newcommand{\opFlRelay}{36.2}
\newcommand{\opFlDirect}{119}

\newcommand{\opRttLonger}{4}
\newcommand{\opLoadMin}{8.0}

\newcommand{\opTunBigDur}{34\,min}

\newcommand{\opTunFl}{41.6}

\newcommand{\opBestBigDur}{34\,min}
\newcommand{\opBestBigTimes}{5.1}

\newcommand{\mdFarLossLo}{79}
\newcommand{\mdFarLossHi}{97}

\newcommand{\sfRuns}{130}
\newcommand{\sfModels}{13}
\newcommand{\sfFiles}{26}
\newcommand{\sfMed}{3.1}
\newcommand{\sfMax}{17}
\newcommand{\sfWithin}{127}
\newcommand{\sfLooMed}{4.0}
\newcommand{\sfLooMax}{25}
\newcommand{\sfShareLo}{83}
\newcommand{\sfShareHi}{97}
\newcommand{\sfCpuPct}{70}
\newcommand{\sfPWait}{186}
\newcommand{\sfDPCard}{279}
\newcommand{\sfDPCpu}{45}
\newcommand{\sfWaitPct}{40}
\newcommand{\sfWattRuns}{46}
\newcommand{\sfWattMed}{1.1}
\newcommand{\sfWattMax}{13}
\newcommand{\sfKwhMed}{3.4}
\newcommand{\sfKwhMax}{21}
\newcommand{\sfHalfLo}{1.2}
\newcommand{\sfHalfHi}{4.2}
\newcommand{\sfLooJoinLo}{3.5}
\newcommand{\sfLooJoinHi}{4.8}
\newcommand{\sfLooJoinMax}{11}
\newcommand{\sfWattLooMed}{1.6}

\newcommand{\blNodes}{2{,}649}
\newcommand{\blGraphMs}{3.7}
\newcommand{\blCardGb}{28.5}
\newcommand{\blCardMsGb}{1.63}
\newcommand{\blCardMs}{46.3}
\newcommand{\blLendGb}{7.5}

\newcommand{\blLendMs}{11.2}
\newcommand{\blCpuGb}{5.9}
\newcommand{\blCpuMs}{111}
\newcommand{\blTripMs}{0.8}
\newcommand{\blT}{173}
\newcommand{\blTMeasured}{170}
\newcommand{\blWaitJ}{32.2}
\newcommand{\blCardJ}{13.8}
\newcommand{\blCpuJ}{5.0}
\newcommand{\blE}{51.0}
\newcommand{\blKwh}{70.6}
\newcommand{\blKwhMeasured}{69.4}
\newcommand{\blThreeT}{196}
\newcommand{\blThreeTMeasured}{206}
\newcommand{\shOneLo}{33}
\newcommand{\shOneHi}{65}
\newcommand{\shOneMed}{44}

\newcommand{\shAmdLo}{33}
\newcommand{\shAmdHi}{46}
\newcommand{\shZebraLo}{49}
\newcommand{\shZebraHi}{65}
\newcommand{\shTwoLo}{38}
\newcommand{\shTwoHi}{52}
\newcommand{\shTwoMed}{45}
\newcommand{\shLanLo}{32}
\newcommand{\shLanHi}{52}
\newcommand{\shLanMed}{38}
\newcommand{\shLanCpuLo}{12}
\newcommand{\shLanCpuHi}{21}

\newcommand{\shKwhLo}{40}
\newcommand{\shKwhHi}{112}
\newcommand{\shKwhMed}{79}
\newcommand{\shKwhAhead}{2}
\newcommand{\shFiles}{17}

\newcommand{\shRelayFitLo}{1.3}
\newcommand{\shRelayFitHi}{10}
\newcommand{\shRelayBigLo}{11}
\newcommand{\shRelayBigHi}{18}
\newcommand{\shDirect}{35}
\newcommand{\shRepOverOne}{1.4}
\newcommand{\shRepOfFour}{36}
\newcommand{\shLoadOne}{34}
\newcommand{\shLoadKwh}{42}
\newcommand{\pcAloneMs}{293}
\newcommand{\pcLanMs}{170}
\newcommand{\pcWanMs}{220}
\newcommand{\pcAllMs}{206}
\newcommand{\pcCardGb}{28.5}
\newcommand{\pcWanCpuGb}{0.5}
\newcommand{\pcMsPerGb}{18.7}
\newcommand{\pcSavedMs}{111}

\newcommand{\krKwhOver}{33}

\pagecolor{sg_paper}                          %
\color{sg_ink}

\newcommand{\paperhead}{Private Solar AI Micro-Nodes}

\usepackage{hyperref}
\hypersetup{
    pdftitle={SolarGPU: Towards Sustainable Compute as a Universal Basic Income Generator},
    pdfauthor={Victor Mayoral-Vilches, Enrique Tomás Martínez Beltrán, Daniel Gonzalez-Lanza, Ortzi Akizu-Gardoki},
    pdfsubject={Solar GPU Micro-Nodes as a sustainable, private and wealth-spreading alternative to macro data centres for Artificial Intelligence},
    colorlinks=true, urlcolor=sg_solar_deep, linkcolor=sg_green, filecolor=sg_green, citecolor=sg_green,
}
\makeatletter
\g@addto@macro{\UrlBreaks}{\do\/\do\-\do\_\do\.\do\=\do\?\do\&}
\makeatother

\usepackage{tikz}
\usetikzlibrary{arrows.meta,positioning,calc,fit,backgrounds,patterns,shapes.geometric}
\usepackage{pgfplots}
\pgfplotsset{compat=1.16}
\pgfplotsset{sgaxis/.style={
    axis lines=left, axis line style={sg_line2, line width=0.5pt}, tick style={sg_line2, line width=0.4pt},
    grid=major, major grid style={sg_line, line width=0.3pt},
    tick label style={font=\sffamily\scriptsize, text=sg_mute},
    xlabel near ticks, ylabel near ticks,
    xlabel style={font=\sffamily\scriptsize, text=sg_body}, ylabel style={font=\sffamily\scriptsize, text=sg_body},
    clip=false, tick align=outside, enlargelimits=false}}
\tikzset{sglabel/.style={font=\sffamily\scriptsize, text=sg_body, inner sep=1.5pt}}

\newcommand{\sgtable}{\small\sffamily\setlength{\tabcolsep}{5pt}\renewcommand{\arraystretch}{1.22}\arrayrulecolor{sg_line2}}
\newcommand{\tabhead}{\rowcolor{sg_solar_lt!55}}
\newcommand{\thb}{\cellcolor{sg_solar_lt}}
\newcommand{\tabalt}{\rowcolor{sg_paper2}}
\newcommand{\tabgroup}{\rowcolor{sg_paper2}}       %

\newcommand{\termbox}[2]{{\setlength{\fboxsep}{1.5pt}\colorbox{#1}{#2}}}
\newcommand{\tgraph}[1]{\termbox{term_graph!20!sg_paper}{#1}}
\newcommand{\tbytes}[1]{\termbox{term_bytes!17!sg_paper}{#1}}
\newcommand{\ttrip}[1]{\termbox{term_trip!24!sg_paper}{#1}}
\newcommand{\twait}[1]{\termbox{term_wait!55!sg_paper}{#1}}
\newcommand{\twork}[1]{{\setlength{\fboxsep}{1.1pt}\setlength{\fboxrule}{0.5pt}\fcolorbox{fig_node}{sg_paper}{#1}}}
\newcommand{\termchip}[1]{\tikz[baseline=0pt]\fill[#1, rounded corners=0.3pt] (0,0.04ex) rectangle (1.5ex,1.5ex);}
\newcommand{\termchiph}[1]{\tikz[baseline=0pt]{\fill[#1, rounded corners=0.3pt] (0,0.04ex) rectangle (1.5ex,1.5ex);\fill[pattern=north east lines, pattern color=sg_paper] (0,0.04ex) rectangle (1.5ex,1.5ex);}}   %
\newcommand{\termchipo}{\tikz[baseline=0pt]\path[draw=fig_node, line width=0.5pt, fill=sg_paper, rounded corners=0.3pt] (0.03ex,0.07ex) rectangle (1.47ex,1.47ex);}   %
\newcommand{\sg}[1]{\mbox{SG#1}}                 %
\newcommand{\sgx}{\mbox{SG$\langle X\rangle$}}
\newcommand{\sgsub}[2]{\mbox{$\text{#1}_{\text{#2}}$}}   %
\newcommand{\sgn}{\sgsub{SG1}{NVIDIA}}            %
\newcommand{\mdchip}[1]{\tikz[baseline=0pt]\fill[#1, rounded corners=0.3pt] (0,0.04ex) rectangle (1.9ex,1.1ex);}   %
\newcommand{\mdmark}[2][2.0pt]{\tikz[baseline=-0.62ex]\draw[sg_mute, line width=0.85pt] plot[only marks, mark=#2, mark size=#1, mark options={fill=sg_mute}] coordinates {(0,0)};}   %
\DeclareRobustCommand{\plmark}[3][2.0pt]{\tikz[baseline=-0.62ex]\draw[sg_mute, line width=0.85pt] plot[only marks, mark=#2, mark size=#1, mark options={fill=sg_mute, #3}] coordinates {(0,0)};}
\pgfdeclareplotmark{sgstar*}{%
  \pgfpathmoveto{\pgfqpointpolar{90}{1.35\pgfplotmarksize}}%
  \pgfpathlineto{\pgfqpointpolar{126}{0.54\pgfplotmarksize}}\pgfpathlineto{\pgfqpointpolar{162}{1.35\pgfplotmarksize}}%
  \pgfpathlineto{\pgfqpointpolar{198}{0.54\pgfplotmarksize}}\pgfpathlineto{\pgfqpointpolar{234}{1.35\pgfplotmarksize}}%
  \pgfpathlineto{\pgfqpointpolar{270}{0.54\pgfplotmarksize}}\pgfpathlineto{\pgfqpointpolar{306}{1.35\pgfplotmarksize}}%
  \pgfpathlineto{\pgfqpointpolar{342}{0.54\pgfplotmarksize}}\pgfpathlineto{\pgfqpointpolar{18}{1.35\pgfplotmarksize}}%
  \pgfpathlineto{\pgfqpointpolar{54}{0.54\pgfplotmarksize}}\pgfpathclose\pgfusepathqfillstroke}
\newcommand{\sga}{\sgsub{SG1}{AMD}}               %
\DeclareRobustCommand{\twmark}{\tikz[baseline=-0.62ex]\draw[sg_mute, line width=0.4pt] plot[only marks, mark=halfcircle*, mark size=2.3pt, mark options={fill=sg_mute, rotate=90}, mark color=sg_mute!30] coordinates {(0,0)};}   %
\newcommand{\sgb}{\sgsub{SG2}{NVIDIA+AMD}}        %

\newcommand{\nom}[2]{\par\noindent\hangindent=0.9em\hangafter=1\textbf{\textcolor{sg_ink}{#1}}\enspace #2\par\vspace{2.2pt}}

\usepackage{geometry}
\renewcommand{\headrulewidth}{0.4pt}
\renewcommand{\footrulewidth}{0.4pt}
\renewcommand{\headrule}{\hbox to\headwidth{\color{sg_solar}\leaders\hrule height \headrulewidth\hfill}}
\renewcommand{\footrule}{\hbox to\headwidth{\color{sg_line2}\leaders\hrule height \footrulewidth\hfill}}
\usepackage{caption}
\usepackage{titlesec}
\titleformat{\section}{\normalfont\Large\bfseries\color{sg_ink}}{\textcolor{sg_solar}{\thesection}}{0.8em}{}[{\color{sg_line2}\titlerule}]
\titleformat{\subsection}{\normalfont\large\bfseries\color{sg_green_deep}}{\thesubsection}{0.8em}{}
\titleformat{\subsubsection}[runin]{\normalfont\normalsize\bfseries\color{sg_ink}}{}{0em}{}[.]
\titlespacing*{\section}{0pt}{1.6ex plus .6ex minus .2ex}{1.0ex plus .2ex}
\titlespacing*{\subsection}{0pt}{1.3ex plus .5ex minus .2ex}{0.6ex plus .2ex}

\usepackage{authblk}

\renewcommand\Affilfont{\small\normalfont\color{sg_body}}
\makeatletter
\renewcommand\AB@affilsepx{\hspace{1.4em}\protect\Affilfont}   %
\let\orig@maketitle\maketitle
\renewcommand{\maketitle}{%
  \noindent\includegraphics[height=16pt]{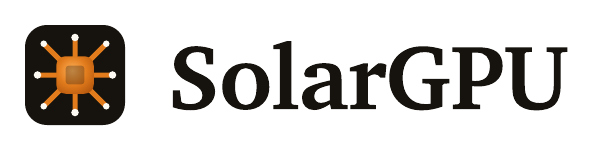}\hfill
  {\small\sffamily\textcolor{sg_mute}{SolarGPU research}}\par\vspace{0.6em}%
  {\color{sg_solar}\hrule height 1.2pt}\vspace{-1.2em}%
  \begingroup\let\newpage\relax\orig@maketitle\endgroup   %
  \vspace{-1.6em}%
  {\color{sg_line2}\hrule height 0.5pt}%
  \vspace{0.9em}%
}
\renewenvironment{abstract}{\small\noindent\ignorespaces}{\par}
\makeatother

\newtcolorbox{findings}{enhanced, breakable, colback=sg_solar_lt!38, colframe=sg_solar_lt!38, boxrule=0pt, arc=2pt,
  borderline west={2pt}{0pt}{sg_solar}, left=8pt, right=6pt, top=4pt, bottom=4pt, fontupper=\small}

\newcommand{\rqn}[1]{\mbox{\textsf{\textbf{\textcolor{sg_green_deep}{RQ#1}}}}}
\newcommand{\rqchip}[2][sg_green_deep]{\tikz[baseline=(c.base)]\node[fill=#1, text=white, rounded corners=1.5pt, inner xsep=2.6pt, inner ysep=1.5pt, font=\sffamily\scriptsize\bfseries] (c) {#2};}
\newcommand{\rqitem}[2]{\par\vspace{2pt}\noindent\hangindent=2.9em\hangafter=1\makebox[2.9em][l]{\rqchip{RQ#1}}#2\par}
\newcommand{\rqans}[1]{\par\nobreak\vspace{1.5pt}\begin{tcolorbox}[enhanced, breakable, enlarge left by=2.9em, width=\dimexpr\linewidth-2.9em\relax, colback=sg_solar_lt!38, colframe=sg_solar_lt!38, boxrule=0pt, arc=1.5pt,
  borderline west={1.5pt}{0pt}{sg_solar}, left=5pt, right=4pt, top=1.5pt, bottom=1.5pt, before skip=0pt, after skip=3.5pt, fontupper=\sffamily\footnotesize\color{sg_ink}]#1\end{tcolorbox}}
\makeatletter
\newenvironment{appwide}{\begingroup\captionsetup{hypcap=false}%
  \renewenvironment{table*}[1][]{\par\noindent\begin{minipage}{\textwidth}\captionsetup{type=table}}{\end{minipage}\par\vspace{7pt}}%
  \renewenvironment{figure*}[1][]{\par\noindent\begin{minipage}{\textwidth}\captionsetup{type=figure}}{\end{minipage}\par\vspace{7pt}}}{\endgroup}
\makeatother
\newcommand{\appRepro}{Appendix~A}\newcommand{\appMakers}{Appendix~B}\newcommand{\appEngine}{Appendix~C}\newcommand{\appModels}{Appendix~D}
\newcommand{\appfloats}[1]{\setcounter{table}{0}\setcounter{figure}{0}%
  \renewcommand{\thetable}{#1\arabic{table}}\renewcommand{\thefigure}{#1\arabic{figure}}%
  \renewcommand{\theHtable}{#1\arabic{table}}\renewcommand{\theHfigure}{#1\arabic{figure}}}

\newenvironment{answer}[1]{\begin{findings}{\sffamily\small\bfseries\color{sg_ink}Answer to RQ#1.}\enspace\ignorespaces}{\end{findings}}

\IfFileExists{tex/newfiles.tex}{\newcommand{\newfilesText}{We then asked the relation for seven files that no run of the fit had used, and served each afterwards on one 96\,GB card of the \sg{3}, one request (Figure~\ref{fig:rules}d, Table~\ref{tab:newfiles}). Four files of the fit ran first on that card, which is not the one whose runs the fit used: they stood 2.3 to 13.6\,\% from the relation. Five are dense models of the fit at precisions we had never served, 2 and 3 bits (1.0 to 34\,GB on the card): the relation gave their time within 9.3\,\% in the median and 14.5\,\% at most. Each ran slower than it gives, by 4.2 to 14.5\,\%, the largest files the most, as the largest models of the fit do on such a card: from 3.5\,GB up the card worked at its 300\,W limit, its clock falling from 2{,}268\,MHz with the smallest file to 1{,}470\,MHz with the largest, where the relation takes one reading rate. Two are mixtures of experts, which the fit had left out because a token does not read all their weights. Counted by every byte held, the relation would have given them 9.7 and 3.1 times the measured time; with $W_d$ as the bytes that a token \emph{reads}, those of the experts that it is routed to, it gave gpt-oss-120b (4 of its 128 experts a token: 3.6 of the 63\,GB on the card) within 11.8\,\% and Qwen4-35B-A3B~\cite{qwen4moe} (which we add here, and which only a later build of the engine reads; 8 of its 256 experts a token: 3.3 of the 21\,GB on the card) within 8.0\,\%: the same term holds for them once it counts what a token reads. On another day we asked the same of a small card, of a join and of the main node's draw (Table~\ref{tab:newfiles}). Seven files on the \sg{0.5}'s card stood 1.8\,\% from the relation in the median and 3.8\,\% at most; four split between the \sga's card and the \sg{0.5}'s through the relay ran 4.1 to 7.5\,\% slower than it gives, as two splits of the fit did that day; and with three of those files whole on the \sga's card the node drew 483 to 490\,W at its plug where the energy relation gives 465\,W, as it did with a file of the fit, though the files of 2 and 3 bits ran 10.4 to 13.0\,\% slower on that card than the time relation gives.}

\newcommand{\nfAnswer}{Asked for seven files that the fit never used and then timed on one 96\,GB card, it gave the five dense ones within 9.3\,\% in the median and 14.5\,\% at most, and two mixtures of experts within 11.8 and 8.0\,\% once their bytes are those that a token reads. On another day, seven more on a 16\,GB card stood within 3.8\,\%, four split across two sites through the relay within 7.5\,\%, and the main node's draw with three of them within 5.1\,\%.}

\newcommand{\njSmallMed}{1.8}

}{\providecommand{\newfilesText}{(The runs of 4 December are in progress.)}\providecommand{\nfAnswer}{(pending)}}
\providecommand{\njSmallMed}{(pending)}   %
\begin{document}

\title{\LARGE\textbf{SolarGPU: Towards Sustainable Compute as a Universal Basic Income Generator}\\[0.3em]
\large\textcolor{sg_body}{Solar GPU Micro-Nodes as a sustainable, private and wealth-spreading\\[0.05em] alternative to macro data centres for Artificial Intelligence}}

\author[1,$\dagger$]{V\'ictor Mayoral-Vilches}
\author[1,2]{Enrique Tom\'as Mart\'inez Beltr\'an}
\author[1]{Daniel Gonzalez-Lanza}
\author[3]{Ortzi Akizu-Gardoki}
\affil[1]{\small SolarGPU, Spain}
\affil[2]{\small Universidad de Murcia, Spain}
\affil[3]{\small University of the Basque Country (UPV/EHU), Spain}

\date{}
\maketitle
\vspace{0.2em}

\begin{abstract}
\textbf{Abstract.} Energy demand, data and wealth concentrate within large data centres. SolarGPU takes another path: \emph{private Micro-Nodes}, small GPU machines that people, companies or public bodies keep where they produce their own electricity, joined in one pool. \emph{Can such a pool do the training and inference that AI needs, and be more sustainable, more private and fairer with what it earns?} We built one, \fleetNodes{} nodes with \fleetGpus{} GPUs at two solar sites, and measured it serving models and fine-tuning one. \emph{Small machines add up}: for one model, ten unequal cards on five nodes delivered \rlPoolPct\,\% of the sum of what each serves alone. Two nodes also served a model too large for either. This capacity gives solar surplus greater value. In 2025 Spain's small self-consumers fed the grid 40\,\% of their output, at about \krCredit\,\texteuro{} a kWh. The marketplace credited a rented node \krLo{} to \krHi\,\texteuro{} per kWh before hardware costs: \krXLo{} to \krXHi{} times as much. Using that capacity well matters. A node spends \flFloorLo{} to \flFloorHi\,\% of its energy just keeping itself running. Under load, a kWh buys up to \stNover{} times the tokens of one request. \emph{Spreading out favours privacy}: a host's own work never leaves its building, and no node read over \dvNodeTwoHi\,\% of a shared workload. Large data centres leave some employment; Micro-Nodes leave direct contractual income for each host, offering a path towards sustainable, private compute that spreads its returns.

\end{abstract}
\vspace{0.6em}

\noindent\begin{tcolorbox}[enhanced, colback=sg_paper2, colframe=sg_line2, boxrule=0.4pt, arc=2pt, left=8pt, right=8pt, top=4pt, bottom=3pt,
  borderline west={2pt}{0pt}{sg_solar}, fontupper=\footnotesize\sffamily\color{sg_body}]
{\small\bfseries\color{sg_ink}Nomenclature}\par\vspace{3pt}
\begin{minipage}[t]{0.485\linewidth}
\nom{Micro-Node, node}{A small GPU (graphics processing unit) machine for AI at a site meant to consume its own electricity. \emph{Host}: the third party that houses it. \emph{Tenant}: an external user whose workloads run on it. \emph{Site}: one building, one router.}
\nom{PFLOPS}{$10^{15}$ floating-point operations per second; here a nominal figure for tensor arithmetic with sparsity at FP8 (8-bit floating-point) precision (sparse FP8), taken from the GPU maker's catalogue (Table~\ref{tab:fleet}). A label of capacity, not a measured speed.}
\nom{\sgx}{A node's class, which we use as its name. $X$ is its catalogue PFLOPS, per GPU times GPUs, rounded: to the unit below 10 (\pfOne\,$\rightarrow$\,\sg{1}, \pfTwo\,$\rightarrow$\,\sg{2}, \pfThree\,$\rightarrow$\,\sg{3}, \pfSeven\,$\rightarrow$\,\sg{7}), to the ten from 10 (72\,$\rightarrow$\,\sg{70}) and to the nearest quarter below one half (\pfHalf\,$\rightarrow$\,\sg{0.5}, \pfQuarter\,$\rightarrow$\,\sg{0.25}). We measured one node with two cards and carries its card's maker: \sgn{} and \sga.}
\nom{Token}{The unit of text that a language model reads and writes: a word or a part of one.}
\nom{Pool, cell}{The fleet seen as compute. One cell is 1~PFLOPS; an \sgx{} fills $X$ cells.}
\end{minipage}\hfill
\begin{minipage}[t]{0.485\linewidth}
\nom{Stage}{A contiguous block of a model's layers held by one device. The \emph{main node} holds the last stage, samples and serves; a \emph{lending node} lends its GPU for an earlier one.}
\nom{GPU, CPU, SSD}{Each layer runs where its weights sit: in GPU memory, or in system memory (RAM), and then the processor (CPU, central processing unit) computes it. The SSD (solid-state drive) only stores models; the node reads it when one loads.}
\nom{Placement}{Where a model's stages sit, named by what joins them, each with its mark (Figure~\ref{fig:links}): \mkGpu~\emph{GPU-only}, one GPU holds every layer; \emph{intra-bus}, two devices of one node over PCIe (PCI Express) (\mkGG~\plGG{} or \mkCpu~\plCG); \mkLan~\emph{intra-network}, nodes of one site, over its LAN (local area network); \mkWan~\emph{inter-network}, nodes at two sites, through the relay (\emph{direct path}: no relay or cap); joins add up (\mkMix~\plMix, \mkTwo~\plTwo).}
\nom{RTT, TTFT}{Round-trip time between two stages; time to a request's first token. \emph{Tokens/s per request}: generation speed after it; \emph{total}: summed over the requests in flight.}
\end{minipage}
\end{tcolorbox}

\vspace{0.5em}

\noindent\begin{minipage}{\textwidth}
\input{tex/fig_hero.tex}
\vspace{0.4em}
\captionsetup{hypcap=false}
\captionof{figure}{\textbf{The marketplace credited a rented Micro-Node \krXLo{} to \krXHi{} times as much per kilowatt-hour as the grid pays for the same solar energy.} (a)~The platform's four layers, from solar-powered sites to AI agents (future work); ASIC and NPU are other chips for AI (application-specific integrated circuits, neural processing units). (b)~Speed of one AI model (Qwen3.8-27B at 4 bits) on different node combinations. (c)~What the marketplace credited a node per hour and per kilowatt-hour, by node type, before hardware costs.}\label{fig:teaser}
\end{minipage}
\renewcommand{\thefootnote}{}
\footnotetext{\hspace{-1.2em}$^{\dagger}$Correspondence: \texttt{hola@solargpu.es}. This work is licensed under \href{https://creativecommons.org/licenses/by/4.0/}{CC BY 4.0}.}
\renewcommand{\thefootnote}{\arabic{footnote}}
\setcounter{footnote}{0}

\twocolumn[
\centering
\begin{tikzpicture}[x=1cm, y=1cm, font=\sffamily\scriptsize, line join=round,
  ghost/.style={draw=sg_line2, line width=0.4pt, dash pattern=on 1.6pt off 1.2pt, rounded corners=1pt},
  piece/.style={draw=sg_ink, line width=0.7pt, fill=white, rounded corners=1.5pt},
  cls/.style={font=\sffamily\small\bfseries, text=sg_ink, inner sep=0pt},
  sub/.style={text=sg_body, inner sep=0pt}, tag/.style={text=sg_mute, inner sep=0pt},
  halo/.style={fill=sg_paper, inner sep=1.5pt, text=sg_body}, dens/.style={font=\sffamily\tiny\bfseries, text=sg_ink, inner sep=0pt},
  lead/.style={draw=sg_ink, line width=0.4pt}]
\path[ghost] (0.07,0.07) rectangle (0.87,0.87);
\path[ghost] (1.01,0.07) rectangle (1.81,0.87);
\path[ghost] (1.95,0.07) rectangle (2.75,0.87);
\path[ghost] (2.89,0.07) rectangle (3.69,0.87);
\path[ghost] (3.83,0.07) rectangle (4.63,0.87);
\path[ghost, pattern=north east lines, pattern color=sg_line2] (4.77,0.07) rectangle (5.57,0.87);
\path[ghost, pattern=north east lines, pattern color=sg_line2] (5.71,0.07) rectangle (6.51,0.87);
\path[ghost, pattern=north east lines, pattern color=sg_line2] (6.65,0.07) rectangle (7.45,0.87);
\path[ghost, pattern=north east lines, pattern color=sg_line2] (7.59,0.07) rectangle (8.39,0.87);
\path[ghost, pattern=north east lines, pattern color=sg_line2] (8.53,0.07) rectangle (9.33,0.87);
\path[ghost, pattern=dots, pattern color=sg_mute!70] (9.47,0.07) rectangle (10.27,0.87);
\path[ghost, pattern=dots, pattern color=sg_mute!70] (10.41,0.07) rectangle (11.21,0.87);
\path[ghost, pattern=dots, pattern color=sg_mute!70] (11.35,0.07) rectangle (12.15,0.87);
\path[ghost, pattern=dots, pattern color=sg_mute!70] (12.29,0.07) rectangle (13.09,0.87);
\path[ghost] (0.07,1.01) rectangle (0.87,1.81);
\path[ghost] (1.01,1.01) rectangle (1.81,1.81);
\path[ghost] (1.95,1.01) rectangle (2.75,1.81);
\path[ghost] (2.89,1.01) rectangle (3.69,1.81);
\path[ghost] (3.83,1.01) rectangle (4.63,1.81);
\path[ghost, pattern=north east lines, pattern color=sg_line2] (4.77,1.01) rectangle (5.57,1.81);
\path[ghost, pattern=north east lines, pattern color=sg_line2] (5.71,1.01) rectangle (6.51,1.81);
\path[ghost, pattern=north east lines, pattern color=sg_line2] (6.65,1.01) rectangle (7.45,1.81);
\path[ghost, pattern=north east lines, pattern color=sg_line2] (7.59,1.01) rectangle (8.39,1.81);
\path[ghost, pattern=north east lines, pattern color=sg_line2] (8.53,1.01) rectangle (9.33,1.81);
\path[ghost, pattern=dots, pattern color=sg_mute!70] (9.47,1.01) rectangle (10.27,1.81);
\path[ghost, pattern=dots, pattern color=sg_mute!70] (10.41,1.01) rectangle (11.21,1.81);
\path[ghost, pattern=dots, pattern color=sg_mute!70] (11.35,1.01) rectangle (12.15,1.81);
\path[ghost, pattern=dots, pattern color=sg_mute!70] (12.29,1.01) rectangle (13.09,1.81);
\node[halo] at (2.35,0.94) {more nodes like these};
\node[halo] at (7.05,0.94) {other makers' GPUs};
\node[halo] at (11.28,0.94) {ASIC\,·\,NPU};
\path[piece, fill=sg_solar!62!white] (0.05,1.93) rectangle (6.53,2.77);
\draw[sg_ink, line width=0.4pt] (0.94,1.93) -- (0.94,1.99) (0.94,2.77) -- (0.94,2.71);
\draw[sg_ink, line width=0.4pt] (1.88,1.93) -- (1.88,1.99) (1.88,2.77) -- (1.88,2.71);
\draw[sg_ink, line width=0.4pt] (2.82,1.93) -- (2.82,1.99) (2.82,2.77) -- (2.82,2.71);
\draw[sg_ink, line width=0.4pt] (3.76,1.93) -- (3.76,1.99) (3.76,2.77) -- (3.76,2.71);
\draw[sg_ink, line width=0.4pt] (4.70,1.93) -- (4.70,1.99) (4.70,2.77) -- (4.70,2.71);
\draw[sg_ink, line width=0.4pt] (5.64,1.93) -- (5.64,1.99) (5.64,2.77) -- (5.64,2.71);
\node[cls] at (3.29,2.57) {SG7};
\node[sub] at (3.29,2.29) {4\,$\times$\,RTX PRO 6000 Max-Q};
\node[sub] at (3.29,2.07) {6.88 PFLOPS};
\node[dens, anchor=north east] at (6.47,2.72) {384};
\path[piece, fill=sg_solar!52!white] (6.63,1.93) rectangle (9.35,2.77);
\draw[sg_ink, line width=0.4pt] (7.52,1.93) -- (7.52,1.99) (7.52,2.77) -- (7.52,2.71);
\draw[sg_ink, line width=0.4pt] (8.46,1.93) -- (8.46,1.99) (8.46,2.77) -- (8.46,2.71);
\node[cls] at (7.99,2.57) {SG3};
\node[sub] at (7.99,2.29) {2\,$\times$\,PRO 6000};
\node[sub] at (7.99,2.07) {3.44 PFLOPS};
\node[dens, anchor=north east] at (9.29,2.72) {192};
\node[tag, anchor=south] at (7.99,2.92) {its PCIe, \S\ref{sec:links}};
\path[piece, fill=sg_solar!41!white] (9.45,1.93) rectangle (11.23,2.77);
\draw[sg_ink, line width=0.4pt] (10.34,1.93) -- (10.34,1.99) (10.34,2.77) -- (10.34,2.71);
\node[cls] at (10.34,2.57) {SG2};
\node[sub] at (10.34,2.29) {1\,$\times$\,PRO 6000};
\node[sub] at (10.34,2.07) {1.72 PFLOPS};
\node[dens, anchor=north east] at (11.17,2.72) {96};
\node[tag, anchor=south] at (10.34,2.92) {large nodes, \S\ref{sec:large}};
\path[piece, fill=sg_solar!15!white] (11.33,1.93) rectangle (12.17,2.77);
\node[cls] at (11.75,2.35) {SG1};
\node[dens, anchor=north east] at (12.11,2.72) {16};
\path[piece, fill=sg_solar!15!white] (12.27,1.93) rectangle (12.66,2.77);
\node[dens, anchor=north] at (12.46,2.72) {16};
\path[piece, fill=sg_solar!8!white] (12.72,2.38) rectangle (13.11,2.77);
\node[dens, anchor=north] at (12.92,2.72) {10};
\draw[lead] (11.75,1.93) -- (11.75,1.52) -- (13.34,1.52);
\node[sub, anchor=west, align=left] at (13.40,1.52) {1\,$\times$\,RTX 4080 SUPER, 0.84, 16\,GB};
\node[sub, anchor=west, align=left] at (13.40,1.22) {or 1\,$\times$\,Radeon AI PRO R9700, 0.77, 32\,GB};
\draw[lead] (12.66,2.16) -- (13.34,2.16);
\node[sub, anchor=west, align=left] at (13.40,2.16) {\textbf{SG0.5}\enspace 1\,$\times$\,RTX 5060 Ti, 0.38, 16\,GB, site~B};
\draw[lead] (13.11,2.59) -- (13.34,2.59);
\node[sub, anchor=west, align=left] at (13.40,2.59) {\textbf{SG0.25}\enspace 1\,$\times$\,RTX 3080, 0.24, 10\,GB};
\node[tag, anchor=south] at (12.22,2.92) {the split, \S\ref{sec:split}};
\node[anchor=south west, inner sep=0pt, text=sg_ink] at (0.02,2.92) {\textbf{THIS STUDY}\enspace\textcolor{sg_body}{6 nodes\,·\,10 GPUs\,·\,13.5 catalogue PFLOPS}};
\draw[lead] (0.07,-0.22) -- (0.87,-0.22) (0.07,-0.3) -- (0.07,-0.14) (0.87,-0.3) -- (0.87,-0.14);
\node[sub, anchor=west] at (1.04,-0.22) {one cell: 1 PFLOPS of sparse FP8 tensor arithmetic, by the GPU maker's catalogue};
\node[tag, anchor=east] at (13.16,-0.22) {dashed: not in the fleet};
\node[sub, anchor=west] at (0.07,-0.56) {the number on a piece, and its fill: its GB of GPU memory};
\shade[left color=sg_solar!8!white, right color=sg_solar!62!white] (5.62,-0.63) rectangle (10.02,-0.49);
\draw[sg_ink, line width=0.4pt] (5.62,-0.63) rectangle (10.02,-0.49);
\draw[sg_ink, line width=0.4pt] (5.62,-0.63) -- (5.62,-0.69);
\node[sub, anchor=north, font=\sffamily\tiny\bfseries, text=sg_ink] at (5.62,-0.72) {10};
\draw[sg_ink, line width=0.4pt] (6.19,-0.63) -- (6.19,-0.69);
\node[sub, anchor=north, font=\sffamily\tiny\bfseries, text=sg_ink] at (6.19,-0.72) {16};
\draw[sg_ink, line width=0.4pt] (8.35,-0.63) -- (8.35,-0.69);
\node[sub, anchor=north, font=\sffamily\tiny\bfseries, text=sg_ink] at (8.35,-0.72) {96};
\draw[sg_ink, line width=0.4pt] (9.18,-0.63) -- (9.18,-0.69);
\node[sub, anchor=north, font=\sffamily\tiny\bfseries, text=sg_ink] at (9.18,-0.72) {192};
\draw[sg_ink, line width=0.4pt] (10.02,-0.63) -- (10.02,-0.69);
\node[sub, anchor=north, font=\sffamily\tiny\bfseries, text=sg_ink] at (10.02,-0.72) {384};
\node[sub, anchor=west] at (10.14,-0.56) {GB};
\end{tikzpicture}
\captionsetup{hypcap=false}
\captionof{figure}{\textbf{The pool, in cells of one PFLOPS.} Top row: the six nodes of the fleet, each a piece of as many cells as its class (\sg{7}: seven cells), with its GPUs and its catalogue PFLOPS; the \sg{0.5} and the \sg{0.25} share the last cell. A piece's number and its fill, darker the more, are its GB of GPU memory; every PRO~6000 is an RTX~PRO~6000 Max-Q. We measured the \sg{1} with either of two cards (\poolMemN\,GB as drawn, \poolMemA{} with the other), and with both. Lower rows: hardware that the same unit could count.}\label{fig:pool}
\vspace{1.2em}
]

\section{Introduction}\label{sec:introduction}
Data centres consumed about 485\,TWh of electricity in 2025, 17\,\% more than a year earlier, and the International Energy Agency projects about 950\,TWh in 2030, around 3\,\% of the world's electricity demand~\cite{iea2026key}. Today the industry adds compute for AI mostly by concentrating it in large data centres, and concentration brings three problems.

The first is \emph{energy}. A large site needs a grid connection that is slow to obtain: in Europe a new data centre takes about four years to build and, in the main hubs, waits seven to ten for its connection~\cite{ember2025grids}. Size repays the wait in overhead. Measured as PUE (power usage effectiveness: the energy a facility draws over the energy that reaches its computers), the European Union's first reporting gives 1.63 for data centres of 100 to 500\,kW and 1.21 above 10\,MW~\cite{ec2025datacentres}. We call the sites of that last size \emph{macro data centres}. Efficiency is not sustainability. EU data centres reuse only about 2\,\% of their waste heat~\cite{ec2025datacentres}.

The second is \emph{privacy}. Machines that somebody else runs compute a request to a concentrated service in the clear~\cite{apple2024pcc}. In Europe that somebody is mostly from outside: three providers from outside the Union hold about 70\,\% of its cloud market~\cite{synergy2025european}, the Commission counts the exposure to other countries' laws among the critical risks of that dependence~\cite{ec2025digitaldecade}, and concern for data protection is a reason given by half of the EU enterprises that considered AI and did not adopt it~\cite{eurostat2025ai}.

\nocite{altman2021moore,zhu2023case}%
\begin{figure}[b]
\centering
\begin{tikzpicture}[x=1cm, y=1cm, font=\sffamily\scriptsize, line cap=butt]
\node[anchor=west, inner sep=0pt, text=sg_mute] at (1.92,0.40) {AI compute per installed GW (EU = 1)};
\node[anchor=east, inner sep=0pt, text=sg_mute] at (6.05,0.40) {share};
\node[anchor=east, inner sep=0pt, text=sg_mute] at (7.10,0.40) {ZFLOPS};
\node[anchor=east, inner sep=0pt, text=sg_mute] at (8.30,0.40) {installed};
\draw[sg_line2, line width=0.4pt] (0.00,0.22) -- (8.30,0.22);
\node[anchor=west, inner sep=0pt, text=sg_ink] at (0.00,0.00) {\textbf{United States}};
\node[anchor=east, inner sep=0pt, text=sg_body] at (6.05,0.00) {68.6\,\%};
\node[anchor=east, inner sep=0pt, text=sg_body] at (7.10,0.00) {47};
\node[anchor=east, inner sep=0pt, text=sg_body] at (8.30,0.00) {1{,}333\,GW};
\fill[fig_node] (1.92,-0.120) rectangle (4.220,0.120);
\node[anchor=west, inner sep=0pt, text=sg_ink] at (4.310,0.00) {\textbf{11.6}$\times$};
\node[anchor=west, inner sep=0pt, text=sg_ink] at (0.00,-0.42) {\textbf{European Union}};
\node[anchor=east, inner sep=0pt, text=sg_body] at (6.05,-0.42) {5.3\,\%};
\node[anchor=east, inner sep=0pt, text=sg_body] at (7.10,-0.42) {3.7};
\node[anchor=east, inner sep=0pt, text=sg_body] at (8.30,-0.42) {1{,}200\,GW};
\fill[fig_node] (1.92,-0.540) rectangle (2.119,-0.300);
\node[anchor=west, inner sep=0pt, text=sg_ink] at (2.209,-0.42) {\textbf{1}$\times$};
\node[anchor=west, inner sep=0pt, text=sg_ink] at (0.00,-0.84) {\textbf{China}};
\node[anchor=east, inner sep=0pt, text=sg_body] at (6.05,-0.84) {12.0\,\%};
\node[anchor=east, inner sep=0pt, text=sg_body] at (7.10,-0.84) {8.3};
\node[anchor=east, inner sep=0pt, text=sg_body] at (8.30,-0.84) {3{,}727\,GW};
\fill[fig_node] (1.92,-0.960) rectangle (2.064,-0.720);
\node[anchor=west, inner sep=0pt, text=sg_ink] at (2.154,-0.84) {\textbf{0.7}$\times$};
\node[anchor=west, inner sep=0pt, text=sg_mute] at (0.00,-1.36) {Within the Union: no estimate; what is published (EU = 1)};
\node[anchor=east, inner sep=0pt, text=sg_mute] at (7.10,-1.36) {ZFLOPS};
\node[anchor=east, inner sep=0pt, text=sg_mute] at (8.30,-1.36) {installed};
\draw[sg_line2, line width=0.4pt] (0.00,-1.54) -- (8.30,-1.54);
\node[anchor=west, inner sep=0pt, text=sg_ink] at (0.00,-1.76) {\textbf{Spain}};
\node[anchor=east, inner sep=0pt, text=sg_body] at (7.10,-1.76) {$\geq$\,0.06};
\node[anchor=east, inner sep=0pt, text=sg_body] at (8.30,-1.76) {138\,GW};
\fill[fig_node] (1.92,-1.880) rectangle (1.950,-1.640);
\node[anchor=west, inner sep=0pt, text=sg_ink] at (2.040,-1.76) {\textbf{0.14}$\times$\textcolor{sg_mute}{\ accelerators counted: a floor}};
\end{tikzpicture}
\caption{\textbf{AI compute per installed gigawatt, relative to the European Union.} Sources:~\cite{melito2026imports,nvidia2026h100,ember2026yearly,res2026marenostrum,coreweave2025barcelona}.}\label{fig:gw}
\end{figure}

\begin{figure}[t]
\vspace*{7pt}%
\centering
\begin{tikzpicture}[x=1cm, y=1cm, font=\sffamily\scriptsize, line cap=butt]
\node[anchor=west, inner sep=0pt, text=sg_ink] at (0.00,0.00) {\textbf{Research and experiments}};
\fill[fig_node] (3.00,-0.120) rectangle (7.200,0.120);
\node[anchor=west, inner sep=0pt, text=sg_ink] at (7.290,0.00) {\textbf{66}\,\%};
\node[anchor=west, inner sep=0pt, text=sg_ink] at (0.00,-0.42) {\textbf{Final training runs}};
\fill[fig_node] (3.00,-0.540) rectangle (3.448,-0.300);
\node[anchor=west, inner sep=0pt, text=sg_ink] at (3.538,-0.42) {\textbf{7}\,\%};
\node[anchor=west, inner sep=0pt, text=sg_ink] at (0.00,-0.84) {\textbf{Inference}};
\fill[fig_node] (3.00,-0.960) rectangle (4.680,-0.720);
\node[anchor=west, inner sep=0pt, text=sg_ink] at (4.770,-0.84) {\textbf{27}\,\%};
\end{tikzpicture}
\caption{\textbf{What compute is asked for is not one job.} Share of one laboratory's compute spending in 2024, by what it was for: OpenAI, in an outside estimate~\cite{you2025openai,denain2026final}.}\label{fig:work}
\end{figure}

\input{tex/fig_links.tex}
\begin{table*}[tp]
\centering\sgtable\footnotesize\setlength{\tabcolsep}{3.4pt}
\caption{\textbf{The fleet, by class} (6 nodes, 10 GPUs, 13.5 catalogue PFLOPS), \textbf{and what a token's data meets inside each node.}
\emph{PFLOPS}: sparse FP8, per GPU times GPUs, from each maker's catalogue. \emph{GPU memory} and \emph{system memory}: their size and the rate that their specification gives. \emph{Card to host}: the PCI Express link that each card trains, generation\,$\times$\,lanes, and what it carries each way. Site~A is a residential installation and site~B an industrial one.
$^{\dagger}$Modules not read: the node was unavailable. $^{\star}$, $^{\ddagger}$\,The \sg{1} with an AMD card in place of its NVIDIA one, and with both: two more configurations of one node, compared in \appMakers{} and not counted in the totals. \appRepro{} says how we read each value.}\label{tab:fleet}
\begin{tabularx}{\textwidth}{@{}l l r l r l r Y l r c@{}}
\toprule
\tabhead & & & \multicolumn{2}{l}{GPU memory, each card} & \multicolumn{2}{l}{Card to host} & & \multicolumn{2}{l}{System memory} & \\
\tabhead Class & GPUs & PFLOPS & \thb size, type & \thb GB/s & \thb PCIe & \thb GB/s & Processor (cores) & \thb size, type, channels\,$\times$\,rate & \thb GB/s & Site \\
\midrule
SG7 & 4\,$\times$\,RTX PRO 6000 Max-Q & 6.88 & 96\,GB GDDR7 & 1{,}792 & 5.0\,$\times$\,16 & 63.0 & Threadripper PRO 9965WX (24) & 256\,GB DDR5, 8\,$\times$\,5{,}600\,MT/s & 358.4 & A \\
\tabalt SG3 & 2\,$\times$\,RTX PRO 6000 Max-Q & 3.44 & 96\,GB GDDR7 & 1{,}792 & 5.0\,$\times$\,8 & 31.5 & Ryzen 9 9950X (16) & 128\,GB DDR5, 2\,$\times$\,4{,}800\,MT/s & 76.8 & A \\
SG2 & 1\,$\times$\,RTX PRO 6000 Max-Q & 1.72 & 96\,GB GDDR7 & 1{,}792 & 5.0\,$\times$\,16 & 63.0 & Ryzen 7 9700X (8) & 96\,GB DDR5$^{\dagger}$ & -- & A \\
\tabalt \sgsub{SG1}{NVIDIA} & 1\,$\times$\,RTX 4080 SUPER & 0.84 & 16\,GB GDDR6X & 736 & 4.0\,$\times$\,16 & 31.5 & Ryzen 9 9950X (16) & 64\,GB DDR5, 2\,$\times$\,4{,}800\,MT/s & 76.8 & A \\
\sgsub{SG1}{AMD}$^{\star}$ & 1\,$\times$\,Radeon AI PRO R9700 & 0.77 & 32\,GB GDDR6 & 640 & 5.0\,$\times$\,8 & 31.5 & Ryzen 9 9950X (16) & 64\,GB DDR5, 2\,$\times$\,4{,}800\,MT/s & 76.8 & A \\
\tabalt \sgsub{SG2}{NVIDIA+AMD}$^{\ddagger}$ & both of the two rows above & 1.61 & 16 + 32\,GB & 736, 640 & 4.0\,$\times$\,8, 5.0\,$\times$\,8 & 15.8, 31.5 & Ryzen 9 9950X (16) & 64\,GB DDR5, 2\,$\times$\,4{,}800\,MT/s & 76.8 & A \\
SG0.5 & 1\,$\times$\,RTX 5060 Ti & 0.38 & 16\,GB GDDR7 & 448 & 5.0\,$\times$\,8 & 31.5 & Core i5-13600K (14) & 32\,GB DDR4, 2\,$\times$\,2{,}400\,MT/s & 38.4 & B \\
\tabalt SG0.25 & 1\,$\times$\,RTX 3080 & 0.24 & 10\,GB GDDR6X & 760 & 4.0\,$\times$\,16 & 31.5 & Ryzen 7 3700X (8) & 16\,GB DDR4, 2\,$\times$\,2{,}400\,MT/s & 38.4 & A \\
\bottomrule
\end{tabularx}
\end{table*}

The third is \emph{wealth}. Revenue from computing goes to a few providers and to whoever can finance a large site. About half of what a tenant pays there for an hour of an accelerator is its operator's margin (Section~\ref{sec:dcrevenue}). Proposals to share AI's returns start from the centre: a fund paid to every adult citizen from a levy on companies and land~\cite{altman2021moore}, or free access for all to a set amount of computing power~\cite{zhu2023case}.

Neither proposal moves the compute itself. Whether we can move it depends on what users ask of it, and that is not one job (Figure~\ref{fig:work}). At OpenAI, by an outside estimate of its spending in 2024, \wkResearch\,\% of the compute went to research and experiments, \wkTraining\,\% to the final training runs of the models it released and \wkInference\,\% to inference~\cite{you2025openai,denain2026final}. In four production clusters more than half of the jobs asked for a single GPU, while the few that asked for eight or more took about 60\,\% of the resources~\cite{hu2021characterization}. Much of that work runs on rented hardware, which is short: after falling through 2025, the price of a one-year rental of a 2022 accelerator rose almost 40\,\% by March 2026~\cite{semianalysis2026shortage}, and holders of GPUs have begun to rent them out~\cite{spacex2026anthropic}.

Electricity is not what Europe lacks. The Union has \cxEuOverUsGw\,\% of the installed generating capacity of the United States, and by the end of \cxGwDate{} it had received a thirteenth as much AI compute: per installed gigawatt the United States had received about twelve times as much (Figure~\ref{fig:gw}; \cxUsRelLo{} to \cxUsRelHi{} times at the ends of the estimate's own ranges). Spain, where this pool stands, has \cxEsCapPct\,\% of the Union's generating capacity and \cxEsDcPct\,\% of its commercial data-centre capacity~\cite{eudca2026state}. Nearly half of the Union's electricity came from renewable sources in 2025~\cite{ember2026review}, and a growing part of its capacity stands behind the meter of whoever consumes it: \cxEuAutoGw\,GW, \cxEuAutoPct\,\% of the total and \cxEuAutoGrowth{} times that of 2021, belongs to producers that generate at least in part for their own use~\cite{eurostat2026epc}; in Spain, by the system operator's count, which adds self-consumption to the \cxEsGw\,GW of Figure~\ref{fig:gw}, 8.9 of the 150.8\,GW installed at the end of 2025 are photovoltaic self-consumption~\cite{ree2026ise}.

\emph{We question whether, for supplies of that kind, macro data centres are the right fit, or whether a distributed alternative is: small GPU machines placed where electricity is already produced and consumed, which we call AI Micro-Nodes.} The idea is older than the GPUs we now propose it for: servers in homes, for the network's sake or for their heat~\cite{valancius2009nano,liu2011datafurnace}; compute placed where renewable energy would otherwise go unused~\cite{akoush2011freelunch,chien2015zccloud,martinez2022exploiting}; a metered solar micro data centre~\cite{goiri2013parasol}; and, in 2026, GPU nodes announced for homes with panels and batteries~\cite{sunrun2026pilot,span2026xfra}. We measure such a pool at work.

SolarGPU pools such nodes. A \emph{Micro-Node} is a small GPU machine, one to eight cards, housed by a third party (an individual, a family, a company, a public administration) and operated remotely by the platform, at a site meant to consume its own electricity. It is \emph{private} in a plain sense: it stands behind a private party's meter and router, and what it computes whole it computes there. Most of the time a node runs the workloads of external tenants, who rent it by the hour through an online marketplace, and the platform uses what the tenants leave idle. The goal is one pool of compute, counted in one unit whatever the chip, its maker or its connection, with an inference layer on top of it and, as future work, agents that automate industrial and professional processes (Figure~\ref{fig:teaser}a). The pool we used is \fleetNodes{} nodes and \fleetGpus{} GPUs at two sites, a residential installation and an industrial one, each node at a site with its own photovoltaic installation (Figure~\ref{fig:pool}, Table~\ref{tab:fleet}). Our ultimate goal is to evaluate \emph{wealth-spreading}: whether whoever houses a node on a site's own electricity takes part in what compute returns (Figure~\ref{fig:teaser}c).

Such a pool has conditions of its own: its nodes live behind routers that the platform does not control, its GPUs are unequal, the links between sites are home or professional connections, and the code that runs on a node most of the time belongs to strangers. Others have met each before, separately: volunteer computing and measurement platforms operate machines in other people's homes~\cite{anderson2020boinc,sundaresan2014bismark}; volunteers who each hold some of its layers have served one model across the internet~\cite{borzunov2023petals,borzunov2023distributed,chen2026bloombee}, and across the devices of one owner or of a trusted group~\cite{exo,li2026prima,rangwala2026kafila}. Here we meet them together, with a third party on every machine and a meter on every plug.

The question we work towards is whether \emph{private Micro-Nodes, distributed and pooled, can compete with data centres for the training and inference that AI needs, while addressing sustainability, wealth-spreading and data privacy}. We break it into eight research questions, each answered by measurement on that pool and given here with its answer:

\vspace{3pt}
\rqitem{1}{\emph{The pool} (\S\ref{sec:measure}). Which models does a Micro-Node serve by itself, what can several serve that one cannot, and what does each join cost? \rqans{Whole on one 32\,GB card a model runs at \mdCardLowTps{} to \mdTopTps{} tokens/s, by its bytes. Splitting one that a card holds costs the models in the model set a round trip per token: at most \mdLanLossHi\,\% of a request's speed on a LAN, \mdFarLossLo{} to \mdFarLossHi\,\% through the relay; one that no card holds runs faster joined (the 70B: \mdSevOne{} to \mdSevLan{} tokens/s on a LAN).}}
\rqitem{2}{\emph{The path} (\S\ref{sec:levers}). How much of the cost between sites belongs to the path? \rqans{Most of it: through the relay the sites are \rttWan\,ms apart and a split gives \dRemote{} tokens/s; on a direct path, \dpRtt\,ms and \dpOptTps.}}
\rqitem{3}{\emph{Throughput} (\S\ref{sec:replicas}). As replicas, do unequal nodes give the sum of their cards? \rqans{Yes, when the router holds each replica at its own number of requests: ten cards on five nodes and two sites give \rlPoolPct\,\% of their sum.}}
\rqitem{4}{\emph{Energy and sustainability} (\S\ref{sec:power}). What does a node draw at the wall, what does a kWh buy, and how much power can a node give back? \rqans{A node's idle floor is \flFloorLo{} to \flFloorHi\,\% of its energy, so load is what a kWh rewards, with up to \stNover{} times the tokens of one request (a 9B). A lower power limit buys about a fifth more tokens per kWh on a small node's cards, and none on a 96\,GB card.}}
\rqitem{5}{\emph{Planning} (\S\ref{sec:scaling}). Can the time and the energy of an inference placement be known before it runs? \rqans{Yes. Three constants per GPU and the round trips of each network link predict a token's time within \sfLooMed\,\% (median) for models left out of the fit. They predict the node's power draw within \sfWattLooMed\,\%. Table~\ref{tab:loo} gives the details.}}
\rqitem{6}{\emph{Concentration} (\S\ref{sec:large}). How do small nodes, alone and joined, compare with a large one? \rqans{Per request a small card gives \shOneLo{} to \shOneHi\,\% of one 96\,GB card, two small nodes on a LAN \shLanLo{} to \shLanHi\,\%, the relay \shRelayFitLo{} to \shRelayFitHi\,\%; loaded as replicas, four of them serve \shRepOverOne{} times one large card.}}
\rqitem{7}{\emph{Data privacy} (\S\ref{sec:privacy}). Who reads what each placement computes? \rqans{The node that runs a request can see its data. A model held whole never leaves its node; the router divides a workload served as replicas, and no node read more than \dvNodeTwoHi\,\% of it, nor any host more than \dvSiteAHi\,\%.}}
\rqitem{8}{\emph{Wealth-spreading} (\S\ref{sec:wealth}). What does a kWh return when a rented node draws it, and to whom? \rqans{\krLo{} to \krHi\,\texteuro, \krXLo{} to \krXHi{} times its credit as surplus before hardware, earned at the site that houses the node.}}
\vspace{3pt}

\noindent Section~\ref{sec:discussion} puts the answers together, Section~\ref{sec:related} sets them against prior work, which gives the mechanisms that this pool combines, and Section~\ref{sec:limits} states their scope.

\section{Micro-Nodes and the SolarGPU Pool}\label{sec:platform}
\subsection{Micro-Nodes, classes and the pool}

We name a Micro-Node by its compute: its class \sgx{} is its catalogue figure in sparse FP8 tensor arithmetic~\cite{mishra2021sparse}, in PFLOPS, rounded (Table~\ref{tab:fleet}; \appRepro{}), which sizes a node before anything runs on it, as volunteer computing sizes unequal hosts~\cite{anderson2020boinc}.

The fleet is deliberately unequal: three \emph{large} nodes with one, two and four 96\,GB workstation cards (\sg{2}, \sg{3}, \sg{7}) and three \emph{small} ones with consumer cards of 10 and 16\,GB. We measured one of these, the \sg{1}, with an RTX~4080~SUPER of 16\,GB (\sgn), with a Radeon AI~PRO R9700 of 32\,GB in its place (\sga) and with both (\sgb, by its subscript, not the \sg{2}; \appMakers{}). Five nodes share one Ethernet switch at site~A, residential, with \pvKwp\,kWp (kilowatts peak) of photovoltaics, \storageKwh\,kWh of batteries and a grid connection; the \sg{0.5} is at site~B, industrial. \emph{Every node of this pool has photovoltaics at its site}, and hangs from a metered plug that the platform reads and switches (Section~\ref{sec:solar}).

\subsection{Nodes that only dial out}\label{sec:sharing}

A node needs from its site an address and a way out: it opens an encrypted tunnel~\cite{donenfeld2017wireguard} to a \emph{relay}, a server of the platform through which tenants reach the node they rented without learning where it is, as on platforms whose machines sit in other people's buildings~\cite{sundaresan2014bismark,borzunov2023distributed}. The relay forwards nothing between nodes but the experiments' pilot network, below.

\emph{A network that exists only inside the experiment.}\label{sec:overlay} An engine that splits a model across machines opens ports that authenticate nothing~\cite{llamacpp}, so the containers of a split get a network of their own, the \emph{pilot network} (Figure~\ref{fig:overlay}): an encrypted tunnel that only they see. Inside a site it travels over the LAN; between sites it is one flow through the relay, \rttWan\,ms the round trip, which the platform held to \capMbit\,Mbit/s while we took these figures, since the relay also carries every tenant's traffic. \emph{That is our reference path}: every pair of nodes has it, it is the one we tried with tenants on the machines, and we took every figure across sites on it, under that cap, unless its label says otherwise (the cap lifted, or \emph{\optName}: Section~\ref{sec:levers}).

\begin{figure}[t]
\centering
\begin{tikzpicture}[x=1cm, y=1cm, font=\sffamily\scriptsize,
  nodebox/.style={draw=sg_line2, rounded corners=4pt, line width=0.5pt, fill=sg_paper2},
  pilot/.style={draw=fig_local, rounded corners=3pt, line width=0.9pt, fill=white},
  cont/.style={draw=sg_ink, rounded corners=2pt, line width=0.45pt, fill=sg_paper, minimum width=1.3cm, minimum height=0.44cm, inner sep=1pt, text=sg_ink, align=center},
  pcont/.style={cont, draw=fig_local},
  lab/.style={text=sg_mute, inner sep=1pt},
  no/.style={draw=sg_solar_deep, line width=0.6pt}]
  \node[nodebox, minimum width=3.64cm, minimum height=2.45cm, anchor=south west] (A) at (0,0) {};
  \node[lab, anchor=north west] at ($(A.north west)+(0.1,-0.08)$) {A NODE};
  \node[nodebox, minimum width=3.64cm, minimum height=2.45cm, anchor=south west] (B) at (4.7,0) {};
  \node[lab, anchor=north east] at ($(B.north east)+(-0.1,-0.08)$) {ANOTHER NODE};
  \node[cont] (ta) at (0.93,1.02) {tenant};
  \node[pilot, minimum width=1.72cm, minimum height=1.6cm, anchor=south west] (pa) at (1.82,0.22) {};
  \node[pcont] (ea) at ($(pa.center)+(0,0.34)$) {engine};
  \node[pcont] (ca) at ($(pa.center)+(0,-0.34)$) {client};
  \node[pilot, minimum width=1.72cm, minimum height=1.6cm, anchor=south west] (pb) at (4.84,0.22) {};
  \node[pcont] (eb) at (pb.center) {engine};
  \node[cont] (tb) at (7.45,1.02) {tenant};
  \draw[fig_local, line width=1.6pt] (pa.east) -- (pb.west);
  \node[lab, text=fig_local, anchor=south, font=\sffamily\scriptsize\bfseries] at ($(pa.east)!0.5!(pb.west)+(0,0.1)$) {tunnel};
  \node[lab, text=fig_local, anchor=north, font=\sffamily\tiny] at ($(pa.east)!0.5!(pb.west)+(0,-0.08)$) {LAN: \rttLan\,ms};
  \node[lab, text=fig_remote, anchor=north, font=\sffamily\tiny\bfseries, align=center] at ($(pa.east)!0.5!(pb.west)+(0,-0.3)$) {relay: \rttWan\,ms\\[-1pt]$\leq$\,\capMbit\,Mbit/s};
  \draw[no] (ta.east) -- (pa.west |- ta.east);
  \node[text=sg_solar_deep, font=\sffamily\bfseries\footnotesize, fill=sg_paper2, inner sep=0.5pt] at ($(ta.east)!0.5!(pa.west |- ta.east)$) {$\times$};
  \draw[no] (tb.west) -- (pb.east |- tb.west);
  \node[text=sg_solar_deep, font=\sffamily\bfseries\footnotesize, fill=sg_paper2, inner sep=0.5pt] at ($(tb.west)!0.5!(pb.east |- tb.west)$) {$\times$};
  \draw[fig_local, line width=0.9pt, rounded corners=1.5pt] (0.02,-0.36) rectangle (0.32,-0.16);
  \node[lab, text=sg_body, anchor=west] at (0.4,-0.26) {pilot network: the split's containers see each other, and nothing else};
  \draw[fig_local, line width=1.6pt] (0.02,-0.6) -- (0.32,-0.6);
  \node[lab, text=sg_body, anchor=west] at (0.4,-0.6) {one encrypted flow: over the LAN, or through the relay; a round trip, and the relay's cap, on the line};
\end{tikzpicture}
\caption{\textbf{The pilot network.} The containers of a split (engine, client) join an encrypted tunnel of their own and reach each other through it, over the LAN or through the relay; a tenant's container, the node itself and the internet stay outside it.}\label{fig:overlay}
\end{figure}

\subsection{What can join two stages}\label{sec:links}

We place a model as \emph{stages}, contiguous blocks of layers each held by one device, and name a placement by the widest boundary that a token's activations cross (Figure~\ref{fig:links}). \emph{GPU-only}: one GPU holds every layer. \emph{Intra-bus}: two devices of one node, joined by PCI Express (PCIe~5.0, eight lanes each, between the \sg{3}'s cards); when the second is the processor, as in the \sgn, the processor computes the layers past the card from system memory (DDR5, fifth-generation double data rate memory). \emph{Intra-network}: nodes of one site on its LAN (1000BASE-T Ethernet), a round trip of \rttLan\,ms. \emph{Inter-network}: nodes at different sites, through the relay, \rttWan\,ms apart. We name several joins together, the widest first (\plMix, \plTwo); the last three are data-centre networking's scale-up, scale-out and scale-across~\cite{nvidia2025spectrumxgs}. What a join costs a token is its round trip (Figure~\ref{fig:trips}).

\begin{figure}[t]
\centering
\begin{tikzpicture}[x=1cm, y=1cm, font=\sffamily\scriptsize, line cap=butt]
\node[anchor=west, inner sep=0pt, text=sg_mute] at (2.55,0.40) {time of one token, ms: compute + round trips};
\draw[sg_line2, line width=0.4pt] (0.00,0.22) -- (8.30,0.22);
\node[anchor=west, inner sep=0pt, text=sg_ink] at (0.00,0.00) {\textbf{GPU-only}\,\textcolor{sg_mute}{(SG3)}};
\fill[fig_node] (2.55,-0.120) rectangle (2.767,0.120);
\node[anchor=west, inner sep=0pt, text=sg_ink] at (2.857,0.00) {\textbf{15}};
\node[anchor=west, inner sep=0pt, text=sg_ink] at (0.00,-0.42) {\textbf{CPU~+~GPU}\,\textcolor{sg_mute}{(\sgsub{SG1}{NVIDIA})}};
\fill[fig_node] (2.55,-0.540) rectangle (3.673,-0.300);
\fill[pattern=north east lines, pattern color=sg_paper] (2.55,-0.540) rectangle (3.673,-0.300);
\node[anchor=west, inner sep=0pt, text=sg_ink] at (3.763,-0.42) {\textbf{77}};
\node[anchor=west, inner sep=0pt, text=sg_ink] at (0.00,-0.84) {\textbf{intra-network}};
\fill[fig_node] (2.55,-0.960) rectangle (2.951,-0.720);
\fill[fig_local] (2.971,-0.960) rectangle (3.001,-0.720);
\node[anchor=west, inner sep=0pt, text=sg_ink] at (3.091,-0.84) {\textbf{28}\textcolor{sg_mute}{\ = 27 + 0.8}};
\node[anchor=west, inner sep=0pt, text=sg_ink] at (0.00,-1.26) {\textbf{inter-network, direct}};
\fill[fig_node] (2.55,-1.380) rectangle (3.114,-1.140);
\filldraw[fill=sg_paper, draw=fig_remote, line width=0.5pt] (3.134,-1.380) rectangle (3.206,-1.140);
\node[anchor=west, inner sep=0pt, text=sg_ink] at (3.296,-1.26) {\textbf{44}\textcolor{sg_mute}{\ = 39 + 4.9}};
\node[anchor=west, inner sep=0pt, text=sg_ink] at (0.00,-1.68) {\textbf{inter-network}\textbf{, relay}};
\fill[fig_node] (2.55,-1.800) rectangle (3.121,-1.560);
\fill[fig_remote] (3.141,-1.800) rectangle (4.801,-1.560);
\node[anchor=west, inner sep=0pt, text=sg_ink] at (4.891,-1.68) {\textbf{154}\textcolor{sg_mute}{\ = 39 + 115}};
\node[anchor=west, inner sep=0pt, text=sg_ink] at (0.00,-2.10) {\textcolor{sg_body}{\quad the same, cap lifted}};
\fill[fig_node] (2.55,-2.220) rectangle (3.123,-1.980);
\filldraw[fill=fig_remote!38!sg_paper, draw=fig_remote, line width=0.5pt] (3.143,-2.220) rectangle (4.763,-1.980);
\node[anchor=west, inner sep=0pt, text=sg_ink] at (4.853,-2.10) {\textbf{150}\textcolor{sg_mute}{\ = 39 + 111}};
\node[anchor=west, inner sep=0pt, text=sg_ink] at (0.00,-2.52) {\textbf{inter-~+~intra-network}};
\fill[fig_node] (2.55,-2.640) rectangle (3.109,-2.400);
\fill[fig_local] (3.129,-2.640) rectangle (3.159,-2.400);
\fill[fig_remote] (3.179,-2.640) rectangle (4.841,-2.400);
\node[anchor=west, inner sep=0pt, text=sg_ink] at (4.931,-2.52) {\textbf{154}\textcolor{sg_mute}{\ = 38 + 0.6 + 115}};
\node[anchor=west, inner sep=0pt, text=sg_ink] at (0.00,-2.94) {\textbf{inter-network~$\times$\,2}};
\fill[fig_node] (2.55,-3.060) rectangle (3.185,-2.820);
\fill[fig_remote] (3.205,-3.060) rectangle (4.774,-2.820);
\fill[fig_remote] (4.794,-3.060) rectangle (6.450,-2.820);
\node[anchor=west, inner sep=0pt, text=sg_ink] at (6.540,-2.94) {\textbf{267}\textcolor{sg_mute}{\ = 43 + 109 + 115}};
\fill[fig_node] (0.00,-3.460) rectangle (0.30,-3.320);
\node[anchor=west, inner sep=0pt, text=sg_body] at (0.38,-3.39) {compute};
\fill[fig_node] (1.45,-3.460) rectangle (1.75,-3.320); \fill[pattern=north east lines, pattern color=sg_paper] (1.45,-3.460) rectangle (1.75,-3.320);
\node[anchor=west, inner sep=0pt, text=sg_body] at (1.83,-3.39) {part of it on a CPU};
\node[anchor=west, inner sep=0pt, text=sg_mute] at (0.00,-3.75) {a round trip on};
\node[anchor=east, inner sep=0pt, text=sg_mute] at (3.72,-3.75) {takes};
\node[anchor=west, inner sep=0pt, text=sg_mute] at (4.05,-3.75) {and a plain stream carries};
\filldraw[fill=fig_local, draw=fig_local, line width=0.5pt] (0.00,-4.090) rectangle (0.30,-3.950);
\node[anchor=west, inner sep=0pt, text=sg_body] at (0.38,-4.02) {the LAN};
\node[anchor=east, inner sep=0pt, text=sg_ink] at (3.72,-4.02) {0.8\,ms};
\node[anchor=west, inner sep=0pt, text=sg_ink] at (4.05,-4.02) {895\,Mbit/s};
\filldraw[fill=sg_paper, draw=fig_remote, line width=0.5pt] (0.00,-4.360) rectangle (0.30,-4.220);
\node[anchor=west, inner sep=0pt, text=sg_body] at (0.38,-4.29) {the \textbf{direct} path};
\node[anchor=east, inner sep=0pt, text=sg_ink] at (3.72,-4.29) {4.9\,ms};
\node[anchor=west, inner sep=0pt, text=sg_ink] at (4.05,-4.29) {860--888\,Mbit/s};
\filldraw[fill=fig_remote, draw=fig_remote, line width=0.5pt] (0.00,-4.630) rectangle (0.30,-4.490);
\node[anchor=west, inner sep=0pt, text=sg_body] at (0.38,-4.56) {the \textbf{relay}};
\node[anchor=east, inner sep=0pt, text=sg_ink] at (3.72,-4.56) {115\,ms};
\node[anchor=west, inner sep=0pt, text=sg_ink] at (4.05,-4.56) {42\,Mbit/s, its cap};
\filldraw[fill=fig_remote!38!sg_paper, draw=fig_remote, line width=0.5pt] (0.00,-4.900) rectangle (0.30,-4.760);
\node[anchor=west, inner sep=0pt, text=sg_body] at (0.38,-4.83) {the relay, cap lifted};
\node[anchor=east, inner sep=0pt, text=sg_ink] at (3.72,-4.83) {111\,ms};
\node[anchor=west, inner sep=0pt, text=sg_ink] at (4.05,-4.83) {129--179\,Mbit/s};
\end{tikzpicture}
\caption{\textbf{The time of one token, placement by placement}: its compute plus one round trip for each lending node, a block each, for the reference model (Qwen3.8-27B at 4 bits) with one request; medians, as under each drawing of Figure~\ref{fig:links}. The key gives each path's round trip and what a plain stream carries on it. Each token waits for the relay's round trip, \rttWan\,ms, but not for its cap: its hand-off is \kbGen\,kB a trip, and with the cap lifted the same pair takes as long (the light block, on a day when the round trip was \opRtt\,ms). The cap delays what a prompt moves (Section~\ref{sec:nocap}). The hollow block is the same pair on a direct path (Section~\ref{sec:direct}).}\label{fig:trips}
\end{figure}

\subsection{How we measured it}\label{sec:method}
\begin{table*}[t]
\centering\sgtable\footnotesize\setlength{\tabcolsep}{3.9pt}
\caption{\textbf{Ten models in four placements, and on the \sg{0.25} alone}, at 4 bits (the 27B also at 8 and 16; every precision is in Figure~\ref{fig:models}). Main node, the \sgsub{SG1}{AMD}; intra-network adds the \sg{0.25} over the LAN, inter-network the \sg{0.5} through the relay. One request, medians. $^{\dagger}$Part in system memory; $^{\ddagger}$a mixture of experts; $^{\S}$the \sg{0.25} alone; italics: estimated from the card's counter; $^{\P}$a later build of the engine; $^{\|}$the large nodes' six cards on a LAN, by stages under the serving engine; inter-network, the relay emulated (Section~\ref{sec:lanlarge}); $^{\ast\ast}$main node, the \sg{1} with both its cards in one process (\appModels{}). The 27B at 16 bits with the \sg{0.5} alone through the relay ran for the relations' fit only (Figure~\ref{fig:past}).}\label{tab:models}
\begin{tabularx}{\textwidth}{@{}Y r r r r r r r r r!{\color{sg_mute!75!sg_paper}\vrule width 0.5pt} r r r r r@{}}
\toprule
\tabhead & & & & & \multicolumn{5}{l!{\color{sg_mute!75!sg_paper}\vrule width 0.5pt}}{Tokens/s per request} & \multicolumn{5}{l}{Thousand tokens per kWh, at the wall} \\
\tabhead & Parameters, & & & & \thb \mdmark[2.4pt]{diamond*} & \thb \mdmark[1.7pt]{*} & \thb \mdmark[1.9pt]{square*} & \thb \mdmark[2.4pt]{triangle*} & \thb \mdmark[2.3pt]{x} & \thb \mdmark[2.4pt]{diamond*} & \thb \mdmark[1.7pt]{*} & \thb \mdmark[1.9pt]{square*} & \thb \mdmark[2.4pt]{triangle*} & \multicolumn{1}{>{\columncolor{sg_solar_lt}[\tabcolsep][0pt]}r@{}}{\mdmark[2.3pt]{x}} \\
\tabhead Model & $10^{9}$ & Layers & Bits & GB & \thb alone & \thb intra-net. & \thb inter-net. & \thb inter-~+~intra- & \thb \sg{0.25}$^{\S}$ & \thb alone & \thb intra-net. & \thb inter-net. & \thb inter-~+~intra- & \multicolumn{1}{>{\columncolor{sg_solar_lt}[\tabcolsep][0pt]}r@{}}{\sg{0.25}$^{\S}$} \\
\tabhead & & & & & \thb {\scriptsize R9700} & \thb {\scriptsize +\,3080} & \thb {\scriptsize +\,5060\,Ti} & \thb {\scriptsize +\,both} & \thb {\scriptsize 3080} & \thb {\scriptsize R9700} & \thb {\scriptsize +\,3080} & \thb {\scriptsize +\,5060\,Ti} & \thb {\scriptsize +\,both} & \multicolumn{1}{>{\columncolor{sg_solar_lt}[\tabcolsep][0pt]}r@{}}{{\scriptsize 3080}} \\
\midrule
\mbox{\mdchip{mdl_q08}~Qwen3.5-0.8B} & 0.77 & 24 & 4 & 0.55 & 255 & 220 & 7.99 & 8.14 & 408 & 2{,}340 & \emph{1{,}500} & \emph{110} & \emph{62} & \emph{3{,}700} \\
\addlinespace[1.5pt]
\tabalt \mbox{\mdchip{mdl_q2}~Qwen3.5-2B} & 1.94 & 24 & 4 & 1.32 & 209 & 189 & 8.04 & 7.83 & 286 & 1{,}670 & \emph{1{,}100} & \emph{100} & \emph{57} & \emph{2{,}100} \\
\addlinespace[1.5pt]
\mbox{\mdchip{mdl_q4}~Qwen3.5-4B} & 4.33 & 32 & 4 & 2.87 & 125 & 118 & 7.26 & 7.52 & 153 & 947 & \emph{630} & \emph{99} & \emph{55} & \emph{1{,}100} \\
\bottomrule
\end{tabularx}
\end{table*}

One engine serves every model on every node: llama.cpp~\cite{llamacpp} in its published builds for each maker's libraries (\appRepro{}); a serving engine, vLLM~\cite{kwon2023vllm}, serves two further models on the large nodes (Section~\ref{sec:large}), and a second engine repeats one split (\appEngine{}). The remote backend of llama.cpp lends the GPU of one node to another: the \emph{main node} holds the last stage, samples and serves, and a \emph{lending node} talks to it only, so a token costs a round trip for each lending node. The \emph{reference model} is Qwen3.8-27B~\cite{qwen38} at four bits, 17.4\,GB, \emph{the 27B} below, which fits none of the 16\,GB cards and any two of them. A size in the text is a model's file; the tables give the weights placed on the devices (\gpuHeldGb\,GB here), without the token embeddings, which stay in system memory. The \emph{model set} is the wider set that we gave the placements, \mdFiles{} models with the reference one, each precision counted as one: Qwen3.5 at 0.8 to 9 billion parameters~\cite{qwen35}, the mixture of experts Qwen3.6-35B-A3B~\cite{qwen36moe} and Llama-3.3-70B~\cite{llama33} (\emph{the 70B}), the files at 3 to 16 bits (Figure~\ref{fig:models}). Requests are completions with greedy decoding and exact prompt lengths (36, 512 and 2{,}048 tokens; 128 generated). \emph{Tokens/s per request} is the generation speed after the first token; with several requests in flight a rate is end to end, except in Table~\ref{tab:split}, Section~\ref{sec:split} and Figure~\ref{fig:plots}b, which sum the rates of up to four. Tables give medians.

We read power at the wall, at each node's metered plug, a consumer smart plug~\cite{shelly2026plug} that we read twice a second during a run, whose energy counter and mean power agree within \pwCheckPct\,\% over the \pwReadings{} readings of one session. We give energy as generated tokens per kWh at the wall, every node of a placement counted; a lending node's draw taken from its card's counter is an estimate, set in italics. Every run used cards that nothing else was using.

\Needspace{8\baselineskip}
\section{RQ1: What Does a Node Serve, and What Does Pooling Add?}\label{sec:measure}
One node runs well any model that fits in its GPU memory. Splitting a model across two nodes on one local network costs at most \mdLanLossHi\,\% of its speed. Two nodes can also run a model that neither holds alone. Across sites, each token waits \rttWan\,ms for the relay, and speed drops to \mdWanLo{} to \mdWanHi{} tokens per second.

This section shows one node alone (Section~\ref{sec:node}), one model shared across nodes (Section~\ref{sec:across}) and models too large for any single node (Section~\ref{sec:big}).

\subsection{One node: what its card holds}\label{sec:models}\label{sec:node}

We served the \emph{model set} of Section~\ref{sec:method}, \mdFiles{} models from 0.8 to 70 billion parameters at 3 to 16 bits, on the \sga{} alone, on the \sg{0.25} alone for the models under its 10\,GB, and in the pool's placements: \mdRuns{} runs, every request served (Table~\ref{tab:models}, Figure~\ref{fig:models}).

\begin{figure*}[t]
\centering
\input{tex/fig_models.tex}
\caption{\textbf{Ten models, all together}, the model set's seven at four precisions, against the gigabytes each placement holds: mark, the placement; colour, the model; hollow, part in system memory; crosses, the \sg{0.25} alone; GLM-5.3 on the large nodes' six cards, under the serving engine; gpt-oss-120b on one card of the \sg{7} and on the small nodes joined (\appModels{}). (a)~Tokens/s of one request: the fit of the text (solid), the card's memory rate (dashed), one relay round trip per token (dotted). (b)~Thousand tokens per kWh at the wall, lending nodes estimated.}\label{fig:models}
\end{figure*}

\emph{Whole on the card, the bytes decide.} A request gets \mdTopTps{} tokens/s with the smallest model and \mdCardLowTps{} with the largest dense one that the card holds: over the \mdFitN{} dense models that fit, the time per token is a fixed \mdFixMs\,ms plus the weights read at \mdFitGbs\,GB/s, to within \mdFitRes\,\%. \emph{A small model runs fastest on the smallest node that holds it whole}: the \sg{0.25} gives \mdZLo{} to \mdZHi{} tokens/s, \mdZOverLo{} to \mdZOverHi{} times the \sga{} with the same models.

\emph{One node serves a looped mixture of experts whole.} Inkling-2-Mini~\cite{inkling2mini} runs its middle layers three times per token, and a later build of the engine reads it (Table~\ref{tab:models}): \svIkOne{} tokens/s whole on the \sga's card and \svIkCpu{} on the \sgn's with \svIkCpuGb\,GB in system memory. Divided, that build runs it without fused attention, megabytes per token between the parts: \svIkTwo{} tokens/s across the node's two cards, \svIkLan{} with the \sg{0.25} over the LAN and \svIkWan{} through the relay.

\emph{Layers that do not fit in GPU memory run on the CPU, about 10 times slower per byte.}\label{sec:cpustage} The processor computes a layer that fits no card where its weights sit, in system memory. Every token reads each layer's weights once, so a layer costs what its memory gives (Figure~\ref{fig:links}c). The card reads its own at \mdFitGbs\,GB/s on a line through its runs, \mdFitPct\,\% of what that memory's standard allows (a fit with the graph's term gives more, Table~\ref{tab:rules}). The processor reads system memory, two channels of DDR5, at \mdCpuLo{} to \mdCpuHi\,GB/s, \mdCpuPctLo{} to \mdCpuPctHi\,\% of their \ramBw\,GB/s (derived from the \mdCpuRuns{} runs that left over 2\,GB there). The same bytes therefore take about \mdCardOverCpu{} times longer off the card. The bus between the two does not limit a token: PCI Express carries only its activations, \actKb\,kB each way, in no time that we could measure. The reference model (Qwen3.8-27B at 4 bits) leaves \cpuLayers{} of its 64 layers, \cpuWeightsGb\,GB, to the \sgn's processor, and they take an estimated \cpuStageLo{} to \cpuStageHi\,ms of each token's \itlOne\,ms: \dOne{} tokens/s, where the same node gives \ctlOne{} at 3 bits, which its card holds. Llama-3.3-70B at 4 bits (\mdSevGb\,GB) gives \mdSevOne{} on the \sga. A node that almost holds a model is the worst case measured, and the one that a second card or a pool is for.

\subsection{One model across nodes}\label{sec:across}\label{sec:amd}\label{sec:split}

We split the reference model (Qwen3.8-27B at 4 bits, 17.4\,GB) by layers across nodes, with the engine's remote backend, the placement of pipeline parallelism~\cite{huang2019gpipe}: what travels between stages is a token's activations, \actKb\,kB over TCP (Transmission Control Protocol). The main node is one machine in its three configurations, each run alone, with the \sg{0.25} over the LAN, with the \sg{0.5} across sites, with both, and across three sites, the third simulated by sending the link between two nodes of site~A through the relay (Figure~\ref{fig:links}, Table~\ref{tab:split}).

\emph{On a LAN the join is nearly free.} Alone, the \sgn{} generates \dOne{} tokens/s; with the \sg{0.25} over the LAN, \dLocal, \gainLocal{} times more, every layer on a GPU, as reported for home clusters~\cite{li2026prima}. With every layer on a GPU in both rows, at 3 bits, the split costs \ctlLoss\,\%.

\emph{Between sites: one round trip per token and lending node.} Others have shown that a layer split pays the network once per stage and token~\cite{borzunov2023distributed,exo2025placement,sun2025optimizing,song2025dsd,chen2026bloombee,cunningham2026split}; we calibrate it for this engine, and a second engine pays the same trip, to within \egOnePct\,\% per request on every path of two pairs (\appEngine{}). To see the round trip alone, with the same compute, we ran the LAN pair again with delay added to its link, at six round-trip times: the LAN's own \rttLan\,ms and five more, with \lawDelays\,ms added, a range that holds the direct path's \dpRtt\,ms and the relay's \rttWan. The medians of those six runs lie on a line,
\begin{equation}
T \;=\; T_c\;+\;\ttrip{$r\cdot\mathrm{RTT}$}, \qquad T_c=\lawC\ \text{ms},\quad r=\lawK ,\label{eq:line}
\end{equation}
where $T$ is the time between two tokens of one request, in ms, so that the request gets $1000/T$ tokens/s; $T_c$ is the time that the two nodes take to compute a token, in ms, which no path changes; $\mathrm{RTT}$ is the round-trip time between the two nodes, in ms, as a ping measures it; and $r$ counts the \ttrip{round trips} that a token makes: one, for this model and for every model in the model set. It is a constant of the model, read once from such a slope as $T_c$ is: a mixture of experts that we add here makes two (\appModels{}). No median is further than \lawResid\,ms from the line. $T$ is the same quantity in every relation we use: Equation~\ref{eq:pass} shares the trip among the tokens of a pass, and Equation~\ref{eq:time} writes $T_c$ out device by device.

The real pair across sites follows it with its own compute: a median of \itlRemote\,ms between tokens, \rttWan{} of them the round trip and the other \computeRemote{} compute, by subtraction (Figure~\ref{fig:trips}; \dRemote{} tokens/s over the run). Round trips add up: across three sites, compute plus two round trips gives \sumPred\,ms between tokens, and we measured \itlThree{} (\dThree{} tokens/s over the run). On real links the line held within \lawRealPct\,\%. Whatever the main node holds, the round trip decides (Table~\ref{tab:split}). The relay's cap of \capMbit\,Mbit/s takes no part in a token's time: a token's hand-off is \kbGen\,kB a trip, \tokMbit\,Mbit/s at this speed, and with the cap lifted the same pair gave \opTps{} tokens/s (Section~\ref{sec:nocap}).

\emph{A prompt travels too, and meets the cap.} Before the first token, every token of the prompt crosses the join: about \kbPrompt\,kB each, both directions counted (its activations, \actKb\,kB each way, plus the protocol's and the tunnel's framing), and the whole prompt at once~\cite{jin2025molink,chen2026bloombee}. A prompt of 2{,}048 tokens is \mbLongPrompt\,MB: under the relay's cap its first token takes \tRemoteLong\,s, and \opFirstLong\,s with the cap lifted (Section~\ref{sec:nocap}). With this engine a long prompt costs more than its length. With each prompt token the main node also sends an attention mask, about \lpMaskBytes\,bytes for every token already in the context, so the bytes grow with the square of the prompt. That account gives the bytes and the wait of a 200{,}000-token prompt within \lpBigLawPct\,\%: \lpBigGb\,GB on the path, \lpBigDur{} under the cap and \opBigDur{} with it lifted, where one 96\,GB card that holds the model answers in \lpCardBig{} (Figure~\ref{fig:plots}a).

\begin{figure*}[t]
\centering
\begin{minipage}[t]{0.47\textwidth}\vspace{0pt}\centering
\begin{tikzpicture}
\begin{axis}[sgaxis, width=\linewidth, height=0.62\linewidth, xmode=log, ymode=log, xmin=1500, xmax=3200000, ymin=0.3, ymax=40000,
  xlabel={prompt length (tokens, log scale)}, ylabel={seconds to first token}, xtick={2048,8192,32768,200000}, xticklabels={{2{,}048},{8{,}192},{32{,}768},{200{,}000}},
  minor tick style={draw=none}, ytick={1,10,100,1000,10000}, yticklabels={1,10,100,{1{,}000},{10{,}000}}, legend to name=legsplit, legend columns=3,
  legend cell align=left, legend style={draw=none, fill=none, font=\sffamily\scriptsize, text=sg_body, /tikz/every even column/.append style={column sep=14pt}}]
\addplot[fig_node, line width=0.9pt, mark=diamond*, mark options={solid}, mark size=2.0pt] coordinates {(2048,0.62) (8192,2.57) (32768,11.49) (65536,27.35) (131072,78.46) (200000,154.30)};
\addlegendentry{one 96\,GB card, the model whole (a)}
\addplot[fig_local, line width=0.9pt, mark=*, mark options={solid}, mark size=1.5pt] coordinates {(2048,1.19) (8192,5.05) (32768,27.42) (65536,74.95) (131072,231.29) (200000,483.97)};
\addlegendentry{two large nodes on a LAN (a)}
\addplot[fig_remote, line width=0.9pt, mark=square*, mark options={solid}, mark size=1.5pt] coordinates {(2048,18.48) (8192,89.23) (32768,551.08) (65536,1525.24) (200000,10460.51)};
\addlegendentry{\sgsub{SG1}{AMD} and \sg{0.5} through the relay, under its cap (a)}
\addplot[fig_remote, line width=0.9pt, dash pattern=on 3pt off 1.6pt, mark=square*, mark options={solid}, mark size=1.5pt] coordinates {(2048,7.63) (8192,34.48) (32768,181.41) (65536,509.12) (131072,1427.97) (200000,2999.76)};
\addlegendentry{the same pair, the cap lifted (a)}
\addplot[fig_remote, line width=0.9pt, densely dotted, mark=square*, mark options={solid}, mark size=1.5pt] coordinates {(2048,1.87) (8192,7.19) (32768,37.00) (65536,97.49) (200000,596.75)};
\addlegendentry{the same pair, direct path (a)}
\node[sglabel, anchor=west, text=sg_ink, fill=sg_paper, inner sep=1pt] at (axis cs:250000.0,10460.5) {2\,h 54\,min};
\node[sglabel, anchor=west, text=sg_ink, fill=sg_paper, inner sep=1pt] at (axis cs:250000.0,2999.8) {50\,min};
\node[sglabel, anchor=west, text=sg_ink, fill=sg_paper, inner sep=1pt] at (axis cs:250000.0,733.3) {9.9\,min};
\node[sglabel, anchor=west, text=sg_ink, fill=sg_paper, inner sep=1pt] at (axis cs:250000.0,393.8) {8.1\,min};
\node[sglabel, anchor=west, text=sg_ink, fill=sg_paper, inner sep=1pt] at (axis cs:250000.0,154.3) {2.6\,min};
\addlegendimage{fig_local, line width=0.9pt, mark=*, mark size=1.6pt}
\addlegendentry{intra-network (b)}
\addlegendimage{fig_remote, line width=0.9pt, mark=square*, mark size=1.7pt}
\addlegendentry{inter-network (b)}
\addlegendimage{fig_remote, line width=0.9pt, densely dotted, mark=triangle*, mark options={solid, rotate=180}, mark size=2.1pt}
\addlegendentry{inter-network~$\times$\,2 (b)}
\addlegendimage{fig_remote, line width=0.7pt, dashed, mark=triangle*, mark options={solid, rotate=180}, mark size=2.1pt}
\addlegendentry{inter-network~$\times$\,2, TCP's idle restart off (b)}
\end{axis}
\end{tikzpicture}\\[-2pt]
{\sffamily\scriptsize\textcolor{sg_mute}{(a) Qwen3.8-27B at 4 bits: first token against prompt length (log scale)}}
\end{minipage}\hfill
\begin{minipage}[t]{0.47\textwidth}\vspace{0pt}\centering
\begin{tikzpicture}
\begin{axis}[sgaxis, width=\linewidth, height=0.56\linewidth, xmode=log, ymode=log, log basis x=2, xmin=0.85, xmax=10.4, ymin=2.5, ymax=150,
  xlabel={requests in flight}, ylabel={tokens/s, all requests}, xtick={1,2,4}, xticklabels={1,2,4},
  ytick={3,10,30,100,300}, yticklabels={3,10,30,100,300}, minor tick style={draw=none}]
\draw[sg_mute, line width=0.5pt, densely dotted] (axis cs:1,41.7) -- node[sglabel, pos=0.5, sloped, above, text=sg_mute, inner sep=1.5pt] {in proportion} (axis cs:2.90,120.9);
\addplot[fig_local, line width=0.9pt, mark=*, mark size=1.6pt] coordinates {(1,35.34) (2,65.46) (4,105.68)};
\addplot[fig_remote, line width=0.9pt, mark=square*, mark size=1.7pt] coordinates {(1,6.31) (2,12.00) (4,23.90)};
\addplot[fig_remote, line width=0.9pt, densely dotted, mark=triangle*, mark options={solid, rotate=180}, mark size=2.1pt] coordinates {(1,3.62) (2,3.98) (4,5.75)};
\addplot[fig_remote, line width=0.7pt, dashed, mark=triangle*, mark options={solid, rotate=180}, mark size=2.1pt] coordinates {(1,3.75) (2,7.25) (4,14.38)};
\node[sglabel, anchor=west, text=sg_ink, fill=sg_paper, inner sep=1pt] at (axis cs:4.3,105.680) {intra-network};
\node[sglabel, anchor=west, text=sg_ink, fill=sg_paper, inner sep=1pt] at (axis cs:4.3,23.900) {inter-network};
\node[sglabel, anchor=west, text=sg_ink, fill=sg_paper, inner sep=1pt] at (axis cs:4.3,14.380) {$\times$\,2, idle restart off};
\node[sglabel, anchor=west, text=sg_ink, fill=sg_paper, inner sep=1pt] at (axis cs:4.3,5.750) {inter-network~$\times$\,2};
\end{axis}
\end{tikzpicture}\\[-2pt]
{\sffamily\scriptsize\textcolor{sg_mute}{(b) Qwen3.8-27B at 4 bits: total generation speed against requests in flight (log scale)}}
\end{minipage}\\[5pt]
\ref{legsplit}
\caption{\textbf{Where distance shows}, for the reference model (Qwen3.8-27B at 4 bits); marks and colours as in Figure~\ref{fig:links}. (a)~The wait for the first token of a prompt of 2{,}048 to 200{,}000 tokens: the model whole on one card, split over a LAN, and split across the two sites through the relay, under its cap, with the cap lifted and on the \optName{} path; at the right, the wait at 200{,}000 tokens. In (a) the main node is the \sga; the text's 2{,}048-token figures are the \sgn's. (b)~The \sgn{} as main node, one to four requests at once: split over a LAN, across two sites and across three, the last also with TCP's restart after idle off; dotted guide, growth in proportion. The other placements are in Table~\ref{tab:split}.}\label{fig:plots}
\end{figure*}

\emph{More than one token per trip.} A round trip can carry more than one token, in two ways. \emph{Several requests share it}: four requests at once give \cRemote{} tokens/s across two sites, \cGainRemote{} times one request (Figure~\ref{fig:plots}b; their rates summed after each first token, and \bWanFourGain{} times end to end with the AMD card as main node). A split across two sites is thus slow for one user and reasonable for a queue~\cite{exo2024benchmarks,wu2025deserve,rangwala2026kafila}. Under the relay's cap the gain stops at \bWanMax{} tokens/s end to end, the AMD card as main node, with \bK{} requests in flight, because their prompts cross the cap too (Section~\ref{sec:nocap}). \emph{One request sends several tokens}: the model has a small head of its own that proposes several tokens at a time (three or eight here)~\cite{gloeckle2024better,deepseek2024v3}, and the engine has the full model check them in one pass, which is speculative decoding~\cite{leviathan2023fast,llamacpp22673}. A trip then yields more than one token: \mGainRemoteLo--\mGainRemoteHi{} times the speed across two sites (\mRemoteLo--\mRemoteHi{} tokens/s), as Song et al.~\cite{song2025dsd} describe.

\emph{Three sites: a default of TCP, and what gives the speed back.}\label{sec:transport} With two lending nodes at two other sites, four requests first gave only \cThree{} tokens/s, \cGainThree{} times one request, where across two sites they gave \cGainRemote{} times. The cause is the transport, not the model. By default Linux treats a connection that has been silent for one retransmission timeout, here \rtoMs\,ms, as a new one, and shrinks what it may send at once~\cite{rfc2861,linuxipsysctl,rfc5681}. In a chain through two remote stages every connection is silent that long at each step, while the token is at the other stage. With that restart switched off, inside the pilot network only, four requests give \idleConcOff{} tokens/s, \idleConcGain{} times one, and the model's head \idleHeadLo--\idleHeadHi{} tokens/s per request; switched back on, the slow regime returns. Others have documented the behaviour for message passing between distant clusters~\cite{matsuda2005tcp}; a later RFC superseded it for request--response traffic~\cite{rfc7661}; and others had suspected it for a model split across sites~\cite{swarmllm}.

\begin{figure}[t]
\centering
\begin{tikzpicture}[x=1cm, y=1cm, font=\sffamily\scriptsize, line cap=butt]
\node[anchor=south east, inner sep=0pt, text=sg_mute, align=right] at (3.52,0.26) {GB on its\\[-2pt]processor};
\node[anchor=south west, inner sep=0pt, text=sg_mute, align=left] at (3.66,0.26) {time of one token:\\[-2pt]where it goes};
\node[anchor=south east, inner sep=0pt, text=sg_mute, align=right] at (7.06,0.26) {ms a\\[-2pt]token};
\node[anchor=south east, inner sep=0pt, text=sg_mute, align=right] at (7.86,0.26) {tokens\\[-2pt]/s};
\draw[sg_line2, line width=0.4pt] (0.00,0.20) -- (7.86,0.20);
\node[anchor=west, inner sep=0pt, text=sg_ink] at (0.00,0.00) {\textbf{Llama-3.3-70B at 4 bits}\textcolor{sg_mute}{, 41.9\,GB}};
\node[anchor=west, inner sep=0pt, text=sg_ink] at (0.00,-0.36) {\sgsub{SG1}{AMD} alone};
\node[anchor=east, inner sep=0pt, text=sg_ink] at (3.52,-0.36) {13.5};
\fill[fig_node] (3.660,-0.470) rectangle (3.969,-0.250);
\fill[fig_node!55!sg_paper] (3.984,-0.470) rectangle (5.543,-0.250);
\fill[pattern=north east lines, pattern color=sg_paper] (3.984,-0.470) rectangle (5.543,-0.250);
\node[anchor=east, inner sep=0pt, text=sg_ink] at (7.06,-0.36) {293};
\node[anchor=east, inner sep=0pt, text=sg_ink] at (7.86,-0.36) {3.41};
\node[anchor=west, inner sep=0pt, text=sg_ink] at (0.00,-0.72) {\quad with the SG0.25, on the LAN};
\node[anchor=east, inner sep=0pt, text=sg_ink] at (3.52,-0.72) {5.9};
\fill[fig_node] (3.660,-0.830) rectangle (4.047,-0.610);
\fill[fig_node!55!sg_paper] (4.062,-0.830) rectangle (4.747,-0.610);
\fill[pattern=north east lines, pattern color=sg_paper] (4.062,-0.830) rectangle (4.747,-0.610);
\fill[fig_local] (4.762,-0.830) rectangle (4.797,-0.610);
\node[anchor=east, inner sep=0pt, text=sg_ink] at (7.06,-0.72) {170};
\node[anchor=east, inner sep=0pt, text=sg_ink] at (7.86,-0.72) {5.88};
\node[anchor=west, inner sep=0pt, text=sg_ink] at (0.00,-1.08) {\quad with the SG0.5, by the relay};
\node[anchor=east, inner sep=0pt, text=sg_ink] at (3.52,-1.08) {0.5};
\fill[fig_node] (3.660,-1.190) rectangle (4.260,-0.970);
\fill[fig_node!55!sg_paper] (4.275,-1.190) rectangle (4.335,-0.970);
\fill[pattern=north east lines, pattern color=sg_paper] (4.275,-1.190) rectangle (4.335,-0.970);
\fill[fig_remote] (4.350,-1.190) rectangle (5.071,-0.970);
\node[anchor=east, inner sep=0pt, text=sg_ink] at (7.06,-1.08) {220};
\node[anchor=east, inner sep=0pt, text=sg_ink] at (7.86,-1.08) {4.55};
\node[anchor=west, inner sep=0pt, text=sg_ink] at (0.00,-1.44) {\quad with both};
\node[anchor=east, inner sep=0pt, text=sg_mute] at (3.52,-1.44) {0};
\fill[fig_node] (3.660,-1.550) rectangle (4.240,-1.330);
\fill[fig_local] (4.255,-1.550) rectangle (4.290,-1.330);
\fill[fig_remote] (4.305,-1.550) rectangle (5.027,-1.330);
\node[anchor=east, inner sep=0pt, text=sg_ink] at (7.06,-1.44) {206};
\node[anchor=east, inner sep=0pt, text=sg_ink] at (7.86,-1.44) {4.86};
\node[anchor=west, inner sep=0pt, text=sg_ink] at (0.00,-1.80) {\sgsub{SG2}{NVIDIA+AMD} alone};
\node[anchor=east, inner sep=0pt, text=sg_mute] at (3.52,-1.80) {0};
\fill[fig_node] (3.660,-1.910) rectangle (4.107,-1.690);
\node[anchor=east, inner sep=0pt, text=sg_ink] at (7.06,-1.80) {70};
\node[anchor=east, inner sep=0pt, text=sg_ink] at (7.86,-1.80) {\textbf{14.4}};
\node[anchor=west, inner sep=0pt, text=sg_ink] at (0.00,-2.26) {\textbf{Qwen3.8-27B at 16 bits}\textcolor{sg_mute}{, 51.3\,GB}};
\node[anchor=west, inner sep=0pt, text=sg_ink] at (0.00,-2.62) {\sgsub{SG1}{AMD} alone};
\node[anchor=east, inner sep=0pt, text=sg_ink] at (3.52,-2.62) {19.8};
\fill[fig_node] (3.660,-2.730) rectangle (4.021,-2.510);
\fill[fig_node!55!sg_paper] (4.036,-2.730) rectangle (6.440,-2.510);
\fill[pattern=north east lines, pattern color=sg_paper] (4.036,-2.730) rectangle (6.440,-2.510);
\node[anchor=east, inner sep=0pt, text=sg_ink] at (7.06,-2.62) {433};
\node[anchor=east, inner sep=0pt, text=sg_ink] at (7.86,-2.62) {2.31};
\node[anchor=west, inner sep=0pt, text=sg_ink] at (0.00,-2.98) {\quad with the SG0.25, on the LAN};
\node[anchor=east, inner sep=0pt, text=sg_ink] at (3.52,-2.98) {11.4};
\fill[fig_node] (3.660,-3.090) rectangle (4.108,-2.870);
\fill[fig_node!55!sg_paper] (4.123,-3.090) rectangle (5.513,-2.870);
\fill[pattern=north east lines, pattern color=sg_paper] (4.123,-3.090) rectangle (5.513,-2.870);
\fill[fig_local] (5.528,-3.090) rectangle (5.563,-2.870);
\node[anchor=east, inner sep=0pt, text=sg_ink] at (7.06,-2.98) {289};
\node[anchor=east, inner sep=0pt, text=sg_ink] at (7.86,-2.98) {3.46};
\node[anchor=west, inner sep=0pt, text=sg_ink] at (0.00,-3.34) {\quad with the SG0.5, by the relay};
\node[anchor=east, inner sep=0pt, text=sg_ink] at (3.52,-3.34) {5.3};
\fill[fig_node] (3.660,-3.450) rectangle (4.317,-3.230);
\fill[fig_node!55!sg_paper] (4.332,-3.450) rectangle (5.034,-3.230);
\fill[pattern=north east lines, pattern color=sg_paper] (4.332,-3.450) rectangle (5.034,-3.230);
\fill[fig_remote] (5.049,-3.450) rectangle (5.772,-3.230);
\node[anchor=east, inner sep=0pt, text=sg_ink] at (7.06,-3.34) {329};
\node[anchor=east, inner sep=0pt, text=sg_ink] at (7.86,-3.34) {3.04};
\node[anchor=west, inner sep=0pt, text=sg_ink] at (0.00,-3.70) {\quad with both};
\node[anchor=east, inner sep=0pt, text=sg_mute] at (3.52,-3.70) {0};
\fill[fig_node] (3.660,-3.810) rectangle (4.340,-3.590);
\fill[fig_local] (4.355,-3.810) rectangle (4.390,-3.590);
\fill[fig_remote] (4.405,-3.810) rectangle (5.126,-3.590);
\node[anchor=east, inner sep=0pt, text=sg_ink] at (7.06,-3.70) {221};
\node[anchor=east, inner sep=0pt, text=sg_ink] at (7.86,-3.70) {4.52};
\node[anchor=west, inner sep=0pt, text=sg_ink] at (0.00,-4.06) {\sgsub{SG2}{NVIDIA+AMD} alone};
\node[anchor=east, inner sep=0pt, text=sg_ink] at (3.52,-4.06) {5.3};
\fill[fig_node] (3.660,-4.170) rectangle (4.153,-3.950);
\fill[fig_node!55!sg_paper] (4.168,-4.170) rectangle (4.793,-3.950);
\fill[pattern=north east lines, pattern color=sg_paper] (4.168,-4.170) rectangle (4.793,-3.950);
\node[anchor=east, inner sep=0pt, text=sg_ink] at (7.06,-4.06) {176};
\node[anchor=east, inner sep=0pt, text=sg_ink] at (7.86,-4.06) {5.67};
\node[anchor=west, inner sep=0pt, text=sg_ink] at (0.00,-4.42) {\quad with the SG0.25, on the LAN};
\node[anchor=east, inner sep=0pt, text=sg_mute] at (3.52,-4.42) {0};
\fill[fig_node] (3.660,-4.530) rectangle (4.201,-4.310);
\fill[fig_local] (4.216,-4.530) rectangle (4.251,-4.310);
\node[anchor=east, inner sep=0pt, text=sg_ink] at (7.06,-4.42) {85};
\node[anchor=east, inner sep=0pt, text=sg_ink] at (7.86,-4.42) {\textbf{11.8}};
\path[fill=fig_node] (0.00,-4.910) rectangle (0.30,-4.770);
\node[anchor=west, inner sep=0pt, text=sg_body] at (0.36,-4.84) {on the cards};
\path[fill=fig_node!55!sg_paper, postaction={pattern=north east lines, pattern color=sg_paper}] (1.88,-4.910) rectangle (2.18,-4.770);
\node[anchor=west, inner sep=0pt, text=sg_body] at (2.24,-4.84) {on the processor};
\path[fill=fig_local] (4.08,-4.910) rectangle (4.38,-4.770);
\node[anchor=west, inner sep=0pt, text=sg_body] at (4.44,-4.84) {a LAN round trip};
\path[fill=fig_remote] (6.02,-4.910) rectangle (6.32,-4.770);
\node[anchor=west, inner sep=0pt, text=sg_body] at (6.38,-4.84) {a relay round trip};
\end{tikzpicture}
\caption{\textbf{Past the card: when a pool is faster.} The two models that no small card holds, placement by placement: the gigabytes left to the main node's processor, the time of one token and where it goes, and the tokens/s of one request (bold: the fastest). We measured the totals and divide each bar as Equation~\ref{eq:time} divides it. A lending node shortens the hatched part and adds its round trip: \mdBreakMs\,ms through the relay, the time in which the processor reads \mdBreakGb\,GB.}\label{fig:past}
\end{figure}

\subsection{What no node holds}\label{sec:big}

The reference model, Qwen3.8-27B, at 16 bits is \bigGb\,GB, \bigShortGb\,GB more than the largest pair of small nodes had free with one card in the main node, by the engine's plan. Three nodes hold it, every layer on a GPU, at \mdSixAll{} tokens/s through the relay: about twice the main node alone (\mdSixOne), which computes \bigAloneCpu{} of its layers on its processor. With both cards in the main node two nodes of one LAN hold it, at \twSixLan{} tokens/s.

\emph{Across the model set a split adds a fixed time} (Table~\ref{tab:models}, Figure~\ref{fig:models}): over the LAN a model loses up to \mdLanLossHi\,\% of its speed, and across sites the models that the card holds give \mdWanLo{} to \mdWanHi{} tokens/s whatever their size.

\emph{Past the card, a pool is faster when it takes enough off the processor} (Figure~\ref{fig:past}). Take the 70B at 4 bits, \mdSevGb\,GB. Alone, the \sga{} holds \pcCardGb\,GB on its card and leaves \mdSevCpuGb\,GB to its processor: \pcAloneMs\,ms a token, \mdSevOne{} tokens/s. With the \sg{0.25} on the LAN, \mdBreakLost\,GB stay on the processor: \pcLanMs\,ms, \mdSevLan{} tokens/s, \mdSevLanOver{} times more. With the \sg{0.5} through the relay instead, \pcWanCpuGb\,GB stay there and every token pays the relay's \mdBreakMs\,ms: \pcWanMs\,ms, \mdSevWan{} tokens/s. With both, no layer stays on the processor, and yet a token takes \pcAllMs\,ms, \mdSevAll{} tokens/s: slower than the LAN pair. The third node took the last \mdBreakLost\,GB off the processor, which saved about \pcSavedMs\,ms, and added a round trip of \mdBreakMs\,ms.

The rule is in those two figures: the processor reads a GB in \pcMsPerGb\,ms, so a relay round trip is worth \mdBreakGb\,GB at least: the layers that move also take the lending card's time. A node at another site pays off when it takes more than that off a processor and costs when it takes less; it is for what a LAN pair cannot hold. With the 27B at 16 bits it took \mdBreakWonLo\,GB off, and the speed went from \mdSixLan{} to \mdSixAll{} tokens/s. A second card moves the line: with both its cards the same node holds the 70B whole, \twSevTps{} tokens/s with no pool.

\needspace{12\baselineskip}
\begin{answer}{1}
A node serves what its cards hold: \mdTopTps{} to \mdCardLowTps{} tokens/s per request on one 32\,GB card. Layers that fit no card fall to the processor and to system memory, about \mdCardOverCpu{} times slower per byte. Pooling adds memory at the cost of round trips. On a LAN two small nodes serve at \dLocal{} tokens/s a model that neither holds. Through the relay each token pays one round trip per lending node, \rttWan\,ms: \mdWanLo{} to \mdWanHi{} tokens/s for anything a card holds. The relay's cap of \capMbit\,Mbit/s adds nothing to a token (\opTps{} tokens/s with it lifted, \dRemote{} under it) and delays a prompt (\tRemoteLong\,s to the first token of 2{,}048, \opFirstLong\,s without it). Requests in flight and the model's head give back \cGainRemote{} and \mGainRemoteLo--\mGainRemoteHi{} times. A node at another site pays off only when it takes more than about \mdBreakGb\,GB of a model off a processor, what a processor reads in those \mdBreakMs\,ms.
\end{answer}

\Needspace{8\baselineskip}
\section{RQ2: How Much of It Is the Path?}\label{sec:levers}
Every figure across sites above crossed the relay: a round trip of \rttWan\,ms and a cap of \capMbit\,Mbit/s. Neither belongs to the sites. The round trip is a detour: the relay is a server in another country, \dpLegA{} and \dpLegB\,ms from each site, and what two nodes exchange travels both legs. The cap was the platform's own rule while we took these figures, \capMib\,MiB/s over every pair of nodes together. This section lifts each in turn, as tests of sensitivity around the relay, which stays the pool's reference (Table~\ref{tab:direct}).

\subsection{The relay's limits, lifted in turn}\label{sec:nocap}

With the line holders' consent, we lifted \emph{the cap} for one morning. Generation runs the same without it: \opTps{} tokens/s where it gave \dRemote{} on a day when the round trip was \opRttLonger\,ms longer. What a prompt moves gains: the first token of a 2{,}048-token prompt takes \opFirstLong\,s against \tRemoteLong, the 200{,}000-token prompt waits \opBigDur{} against \lpBigDur, \opBigTimes{} times less, \bK{} requests in flight give \opFlRelay{} tokens/s where the cap held them at \bWanMax, and a first load takes \opLoadMin\,min against \loadRemoteMin.

\emph{The transport} then holds the path, through two of the kernel's defaults over a round trip of \rttWan\,ms: a plain stream between the two nodes carries \opStreamOverDirPct\,\% of what the two lines carry on the direct path. With the ceiling of TCP's buffers raised and its restart after idle switched off (Section~\ref{sec:transport}), inside the pilot network only, a long prompt waits a third less: 200{,}000 tokens in \opTunBigDur, \opBestBigTimes{} times less than under the cap, and \opTunFl{} tokens/s for \bK{} requests in flight. A cap five times the pilot's, 25\,MiB/s, already gives what no cap gives.

\subsection{The same pair without the relay}\label{sec:direct}

For one night we gave the pilot network another path between the \sgn{} and the \sg{0.5}: the same encrypted port, sent from one site's line to the other's with nothing changed at either router, since two nodes that send to each other's public address at once open the path for each other~\cite{ford2005p2p,rfc4787}. On it the round trip is \dpRtt\,ms, \dpRttOver{} times shorter than through the relay. Uncapped, the figures and tables call it the \emph{direct path}.

The pair that gave \dRemote{} tokens/s through the relay gives \dpOptTps{} (Table~\ref{tab:direct}), \dpOptHeadLo{} to \dpOptHeadHi{} with the model's head. \emph{The first token was the cap}: with it kept at each end, the first token of a 2{,}048-token prompt still takes \dpFirstLongCap\,s, and without it \dpFirstLongOpen\,s. A kWh buys \dpKwh{} tokens across the two sites on it, the \sg{0.5}'s draw estimated, where through the relay it bought about \pwWanJ. Five days later, on the same path with no cap and the \sga{} as main node, the prompt of 200{,}000 tokens waits \opDirBigDur{} and \bK{} requests in flight give \opFlDirect{} tokens/s.

\emph{Which path to plan for.} The relay, which every pair of nodes has and which keeps every node dialling out only (Section~\ref{sec:overlay}). The direct path, one pair of sites for about an hour in all, with no tenant on its nodes and beside figures of the relay taken on other days, attributes the \rttWan\,ms: they are two legs to one server, and a relay nearer the sites would move every pair. On the relay as it is, lifting the cap and tuning the pilot network's transport took the longest prompt from \lpBigDur{} to \opBestBigDur; the round trip stays.

\subsection{Where a split stays interactive, and a worse path}\label{sec:frontier}\label{sec:poorline}

\begin{figure*}[t]
\centering
\begin{tikzpicture}
\begin{axis}[sgaxis, name=frax, width=0.62\textwidth, height=0.34\textwidth, xmin=0, xmax=125, ymin=0, ymax=70,
  xlabel={round trip between the two nodes (ms)}, ylabel={tokens/s, one request},
  xtick={0,20,...,120}, ytick={0,10,...,70},
  legend pos=north east, legend cell align=left, legend style={draw=sg_line2, line width=0.4pt, fill=sg_paper, font=\sffamily\scriptsize, text=sg_body, inner sep=2pt, row sep=-1.5pt, /tikz/every even column/.append style={column sep=8pt}}]
\draw[fig_remote, line width=0.6pt] (axis cs:4.92,0) -- (axis cs:4.92,70);
\draw[fig_remote, line width=0.6pt] (axis cs:114.9,0) -- (axis cs:114.9,23);
\node[sglabel, anchor=south west, text=fig_remote, inner sep=1.5pt] at (axis cs:5.9,1) {direct path};
\node[sglabel, anchor=south, text=fig_remote, inner sep=1.5pt, align=center] at (axis cs:114.9,23) {through\\[-2pt]the relay};
\draw[sg_mute, line width=0.5pt, densely dashed] (axis cs:0,20) -- (axis cs:125,20);
\node[sglabel, anchor=north west, text=sg_mute, inner sep=1.5pt] at (axis cs:50,20) {20 tokens/s: interactive};
\addplot[fig_local, line width=0.7pt, solid, domain=0:125, samples=80, forget plot] {1000*1.0/(27.78+x)};
\addplot[fig_local, line width=0.7pt, densely dashed, domain=0:125, samples=80, forget plot] {1000*2.37/(39.24+x)};
\addplot[fig_local, line width=0.7pt, densely dotted, domain=0:125, samples=80, forget plot] {1000*2.844/(68.62+x)};
\addplot[only marks, forget plot, mark=*, mark options={draw=fig_local, line width=0.5pt, fill=fig_local}, mark size=1.9pt, fig_local] coordinates {(0.4,35.27) (21.2,20.54) (40.9,14.52) (116.2,6.87)};
\addlegendimage{fig_local, line width=0.7pt, solid, mark=*, mark options={solid, draw=fig_local, line width=0.5pt, fill=fig_local}, mark size=1.9pt}
\addlegendentry{no drafting}
\addplot[only marks, forget plot, mark=*, mark options={draw=fig_local, line width=0.5pt, fill=fig_local!62!sg_paper}, mark size=1.9pt, fig_local] coordinates {(0.8,59.33) (5.5,52.59) (21.2,39.36) (41.1,29.36) (80.9,19.56) (115.9,15.14)};
\addlegendimage{fig_local, line width=0.7pt, densely dashed, mark=*, mark options={solid, draw=fig_local, line width=0.5pt, fill=fig_local!62!sg_paper}, mark size=1.9pt}
\addlegendentry{the model's head, 3 proposed}
\addplot[only marks, forget plot, mark=*, mark options={draw=fig_local, line width=0.5pt, fill=fig_local!34!sg_paper}, mark size=1.9pt, fig_local] coordinates {(0.6,41.36) (6.3,38.51) (21.1,32.17) (41.2,25.71) (81.1,18.29) (115.8,14.56)};
\addlegendimage{fig_local, line width=0.7pt, densely dotted, mark=*, mark options={solid, draw=fig_local, line width=0.5pt, fill=fig_local!34!sg_paper}, mark size=1.9pt}
\addlegendentry{the model's head, 8 proposed}
\end{axis}
\node[anchor=north west, inner sep=7pt, text width=0.262\textwidth, align=left, font=\sffamily\scriptsize, text=sg_body, fill=sg_paper2, rounded corners=2pt] at ([xshift=12pt, yshift=2pt]frax.north east) {%
{\footnotesize\bfseries\color{sg_ink}The curves are Equation~\ref{eq:pass}}\\[5pt]
{\footnotesize\color{sg_ink}$\displaystyle\text{tokens/s}\;=\;\frac{1000\,k}{T_k+\ttrip{$\mathrm{RTT}$}}$}\\[7pt]
\begin{tabular}{@{}l@{\enspace}p{\dimexpr\linewidth-2.9em\relax}@{}}
$k$ & tokens that a pass of the model yields\\[1pt]
$T_k$ & what the two nodes take to compute a pass, in ms\\[1pt]
\ttrip{RTT} & the pass's one round trip, in ms: the horizontal axis\\
\end{tabular}\\[6pt]
{\color{sg_mute}Each series' two constants, read at its shortest round trip:}\\[2pt]
\begin{tabular}{@{}l@{\enspace}r@{\enspace}r@{}}
 & $k$ & $T_k$\\
no drafting & 1.00 & 27.8\,ms\\
the model's head, 3 proposed & 2.37 & 39.2\,ms\\
the model's head, 8 proposed & 2.84 & 68.6\,ms\\
\end{tabular}\\[6pt]
With $k=1$ it is the line of Equation~\ref{eq:line} with one trip a token ($r=1$), $T=T_c+\ttrip{RTT}$: every pass pays one trip, and a pass that yields more tokens shares it among them.};
\end{tikzpicture}
\caption{\textbf{Where a split stays interactive.} The intra-network pair (\sg{0.25}\,$\rightarrow$\,\sgsub{SG1}{NVIDIA}, Qwen3.8-27B at four bits) with a delay injected at both ends: tokens/s of one request against the round trip. Marks: measured. Curves: Equation~\ref{eq:pass}, as the panel at the right spells out. Vertical rules: the two paths between the pool's sites.}\label{fig:frontier}
\end{figure*}

We ran the LAN pair with a delay injected at both ends, for round trips of \frRttLo{} to \frRttHi\,ms, without drafting and with the head proposing 3 and 8 tokens a pass (Figure~\ref{fig:frontier}). A pass of the whole model takes a compute time $T_k$ and one round trip, both in ms, and yields $k$ tokens. The time between two tokens is therefore Equation~\ref{eq:line} with the pass shared among them,
\begin{equation}
T \;=\; \frac{T_k+\ttrip{$\mathrm{RTT}$}}{k},\label{eq:pass}
\end{equation}
and the request gets $1000/T$ tokens/s: the amortisation that Song et al.~\cite{song2025dsd} describe. Without drafting $k=1$, and $T_1$ is the $T_c$ of Equation~\ref{eq:line}. With its constants read at the shortest round trip it gives the other \frCells{} cells within \frErrMax\,\%. Taking 20~tokens/s per request as interactive, this pair stays so up to a round trip of \frLimOne\,ms without drafting and \frLimThree\,ms with the head proposing 3; for the pair across the two sites, derived from its two measured round trips, about \dpLimOne{} and \dpLimHead\,ms.

\emph{A worse path.} Both sites' lines are symmetric fibre, and a host's line may be anything. With a condition put on what each end sends through the relay, a slower uplink costs the split every token (\lnUpTenPct\,\% at 10\,Mbit/s), one packet in a hundred lost costs \lnLossOnePct\,\%, and a relay busy with a download of about 100\,MB/s, \lnBusyPct\,\%. A replica sends text: with one request, the 9B served whole from the other site keeps its tokens/s within \lnRepWorst\,\% under every other condition set, and \lnRepBusyOne\,\% with the relay busy.

\begin{answer}{2}
Most of it. On a direct path of \dpRtt\,ms the split that gave \dRemote{} tokens/s through the relay gives \dpOptTps, \dpOptHeadLo{} to \dpOptHeadHi{} with the model's head. The cap set a long prompt's first token: 200{,}000 tokens wait \opBigDur{} with it lifted instead of \lpBigDur, \opBestBigDur{} with the transport's defaults changed as well and \opDirBigDur{} on the direct path. A worse line costs a split every token (\lnUpTenPct\,\% at 10\,Mbit/s, \lnLossOnePct\,\% with one packet in a hundred lost) and a replica, with one request, \lnRepBusyOne\,\% at most. The relay stays the path to plan for: every pair of nodes has it.
\end{answer}

\Needspace{8\baselineskip}
\section{RQ3: Does Capacity Add Up?}\label{sec:replicas}
A model that a node holds needs no split: the pool's other use is a copy of it on every card and a router in front, so that a request crosses the network as text and each token runs where its request went: the placement that schedulers choose across sites~\cite{jiang2024hexgen,parra2026inferslice}. Table~\ref{tab:replicas} gives it for the 9B model at four bits (\rpFileGb\,GB), which all four cards of the three small nodes hold, under a closed loop that keeps a number of requests in flight (512~tokens in, 128~out).

\begin{table*}[t]
\centering\sgtable\footnotesize
\caption{\textbf{Replicas, loaded to the slots we gave each.} One model on every card that holds it, a router that sends each request to the replica with fewest in flight, and a closed loop that keeps the given number in flight. Beyond its slots a replica queues; with twice the slots the NVIDIA card gave no more. \emph{W}, tokens per kWh: the main node's plug, at the lowest load and the most. $^{\dagger}$Every node counted, the lending nodes estimated.}\label{tab:replicas}
\begin{tabularx}{\textwidth}{@{}l Y r r r r r r r r r r r@{}}
\toprule
\tabhead & & \multicolumn{6}{c}{Tokens/s with requests in flight} & W at the & \multicolumn{2}{c}{Thousand tokens per kWh} & \multicolumn{2}{c}{First token (s)} \\
\tabhead Model & Served by & \thb 1 & \thb 4 & \thb 16 & \thb 32 & \thb 64 & \thb 96 & plug & \thb lowest & \thb at the most & \thb lowest & \multicolumn{1}{>{\columncolor{sg_solar_lt}[\tabcolsep][0pt]}r@{}}{at the most} \\
\midrule
\textbf{9B, 4 bits} & the \sgsub{SG1}{NVIDIA}'s card (NVIDIA), 32 slots & 103 & 260 & 458 & 642 & -- & -- & 438--400 & 846 & 5{,}780 & 0.07 & 0.31 \\
\tabalt  & the \sgsub{SG1}{AMD}'s card (AMD), 32 slots & 78 & 173 & 274 & 322 & -- & -- & 487--446 & 573 & 2{,}600 & 0.14 & 0.65 \\
 & the \sg{0.25}, on the LAN, 16 slots & 94 & 192 & 364 & 362 & -- & -- & -- & -- & -- & 0.12 & 0.40 \\
\tabalt  & the \sg{0.5}, at the other site, 16 slots & 58 & 171 & 320 & 326 & -- & -- & -- & -- & -- & 0.38 & 7.15 \\
 & four replicas: the three nodes & 103 & 333 & 719 & -- & 1{,}365 & 1{,}386 & 463--724 & 560$^{\dagger}$ & 3{,}500$^{\dagger}$ & 0.07 & 1.33 \\
\tabalt  & \quad the same, round-robin & -- & 292 & 588 & -- & 1{,}091 & -- & 680--727 & 763$^{\dagger}$ & 2{,}730$^{\dagger}$ & 0.12 & 0.23 \\
\bottomrule
\end{tabularx}
\end{table*}

\emph{Throughput adds, with a router that counts capacity.} The four replicas with 16 requests on each give \rpAllSixteen{} tokens/s, \rpAllSixteenPct\,\% under the four alone with 16 each. With more in flight, a router that sends each request to the replica with fewest in flight hands every replica the same number and leaves the fastest card short: the four give \rpAllMost{} tokens/s where their own bests add to \rpAllSum; with each replica held at its own number, ten cards on five nodes give \rlPoolPct\,\% of their sum (Section~\ref{sec:relations}). \emph{Distance costs a request its round trips once}: a request to the replica at the other site gets its first token \rpFirstExtra\,ms later, two round trips, and then its tokens at the replica's own rate. \emph{Each node reads only its share}: no card served more than \dvCardMax\,\% of the tokens and no node more than \dvNodeTwoHi\,\% (\rqn{7}).

\emph{Loaded, a kWh buys more.}\label{sec:saturation} A node pays its standing watts whatever it serves: for the 9B a kWh at the plug buys \stNone{} tokens with one request on the NVIDIA card and \stNmost{} with \stNat{} in flight, \stNover{} times as many at about the same watts. This engine rebuilds its graph when requests arrive unevenly, so the same load on a replica gave up to \rpSpreadMax\,\% less in one group of cells of Table~\ref{tab:replicas} than in another.

\emph{Fine-tuning adds up as well.}\label{sec:finetune} In runs of minutes, a \ftAdapterMb\,MB low-rank adapter~\cite{hu2021lora} for the 2B model trains at \ftRateL{} to \ftRateBigHi{} tokens/s on one card of each NVIDIA model, \ftKwhZ{} to \ftKwhBigHi{} million tokens per kWh with a node's cards all at work (Table~\ref{tab:wall}), and twelve jobs shared among the small nodes finished within \ftSweepOver\,\% of their summed rates. As one job across the three nodes and both sites, each on its own shard for \ftRound\,s before we average the adapters~\cite{mcmahan2017communication}, it trains at \ftThreePct\,\% of the three alone and ends within \ftLossGap{} nats of one node's held-out loss for as many tokens; averaged at every step, the pair across sites gives \ftStepPct\,\%: a split pays its trip per token, such a job per round.

\begin{answer}{3}
Yes, as replicas. Four unequal cards on three nodes and two sites give \rpAllSixteen{} tokens/s of a 9B model with 16 requests on each, \rpAllSixteenPct\,\% under the four alone; identical cards in one node give within \lrAddsMax\,\% of as many times one. The router must count each card's capacity: one that counts requests gives \rpAllMost{} of the \rpAllSum{} tokens/s that the four cards' bests add to, and one that holds each replica at its own number gave \rlPoolPct\,\% of the sum of ten cards on five nodes. Loaded, a kWh buys up to \stNover{} times the tokens of one request. Fine-tuning adds up too, for an adapter of a 2B model in runs of minutes: one job across three nodes and two sites trains it at \ftThreePct\,\% of the three alone, exchanging it every \ftRound\,s.
\end{answer}

\Needspace{8\baselineskip}
\section{RQ4: Energy and Sustainability: What Does It Draw?}\label{sec:power}
Every node hangs from a metered plug (Section~\ref{sec:method}), logged for weeks of production and, for the runs below, read twice a second.

\subsection{At the wall: a node, a token, a limit}\label{sec:fleetpower}\label{sec:tokenpower}\label{sec:cap}

\emph{A node.} Over \flDaysMin{} to \flDaysMax{} days and \flKwh\,kWh (Table~\ref{tab:wall}) a node draws \flIdleLo{} to \flIdleHi\,W idle and \flBusyLo{} to \flBusyHi\,W with its GPUs busy. Their counters see \flShareLo{} to \flShareHi\,\% of that busy draw, and the idle floor is \flFloorLo{} to \flFloorOthersHi\,\% of a node's energy in five nodes and \flFloorHi\,\% in the \sg{1}, whose idle level rose from \flRegBefore{} to \flRegAfter\,W. Busy, one catalogue PFLOPS takes \flWpfBigLo{} to \flWpfBigHi\,W in the three nodes built on 300\,W workstation cards and \flWpfSmallLo{} to \flWpfSmallHi\,W in the three small ones. Above its floor a node draws so much a card at work: the \sg{7} serving Qwen4-35B-A3B waited at \qfSevenWait\,W and added \qfSevenCardW\,W for each card, within \qfLineErr\,\% for one to four cards (\appModels{}), so we know what a card will draw before a tenant takes it.

\emph{A token.} With every layer of the 3-bit control on its GPU the \sgn{} draws \pwCtlWall\,W and a kWh buys \pwCtlJ{} tokens of one request; with \cpuLayers{} layers of the reference model (Qwen3.8-27B at 4 bits) on its processor, \pwCgOverCtl{} times fewer (Table~\ref{tab:power}). A second node on the LAN lends the missing memory at about \pwLanJ{} tokens per kWh, both nodes counted and the lending node's draw estimated from its GPU's counter; a node at another site at about \pwWanJ, since an inter-network token pays the standing power of two machines for the \itlRemote\,ms it takes. Four requests in flight multiply the tokens per kWh by \pwConcGainLo{} to \pwConcGainHi{} in every placement.

\begin{figure*}[t]
\centering
\begin{minipage}[t]{0.57\textwidth}\vspace{0pt}\centering
\begin{tikzpicture}
\begin{axis}[sgaxis, scale only axis, width=0.68\linewidth, height=0.35\linewidth, xmode=log, ymode=log, xmin=300, xmax=660, ymin=25, ymax=90,
  xlabel={the node at the wall (W, log scale)}, ylabel={tokens/s, one request (log scale)}, xtick={300,350,400,450,500,550,600,650}, xticklabels={300,350,400,450,500,550,600,650},
  ytick={25,30,40,50,60,70,80,90}, yticklabels={25,30,40,50,60,70,80,90}, minor tick style={draw=none}]
\draw[sg_line2, line width=0.5pt] (axis cs:375.0,25.00) -- (axis cs:660.0,44.00) node[sglabel, pos=1, anchor=west, text=sg_mute, inner sep=1.5pt] {240{,}000};
\draw[sg_line2, line width=0.5pt] (axis cs:300.0,25.00) -- (axis cs:660.0,55.00) node[sglabel, pos=1, anchor=west, text=sg_mute, inner sep=1.5pt] {300{,}000};
\draw[sg_line2, line width=0.5pt] (axis cs:300.0,30.00) -- (axis cs:660.0,66.00) node[sglabel, pos=1, anchor=west, text=sg_mute, inner sep=1.5pt] {360{,}000};
\draw[sg_line2, line width=0.5pt] (axis cs:300.0,35.00) -- (axis cs:660.0,77.00) node[sglabel, pos=1, anchor=west, text=sg_mute, inner sep=1.5pt] {420{,}000};
\draw[sg_line2, line width=0.5pt] (axis cs:300.0,40.00) -- (axis cs:660.0,88.00) node[sglabel, pos=1, anchor=west, text=sg_mute, inner sep=1.5pt] {480{,}000 tokens per kWh};
\addplot[fig_node, line width=0.9pt, mark=pentagon*, mark size=2.1pt] coordinates {(467.0,46.24) (454.7,46.17) (393.0,45.56) (372.5,43.93) (352.7,38.35) (330.8,32.14) (319.6,29.52)};
\addplot[fig_node, line width=0.9pt, mark=diamond*, mark size=2.3pt] coordinates {(479.4,35.83) (453.7,35.62) (431.3,35.43) (405.2,35.12) (382.8,34.71)};
\addplot[fig_node, line width=0.9pt, mark=sgstar*, mark size=2.6pt] coordinates {(608.0,78.57) (580.2,75.52) (563.2,72.27) (557.0,70.10) (541.9,66.37)};
\node[sglabel, anchor=south, text=sg_ink, inner sep=1pt, xshift=0pt, yshift=4pt] at (axis cs:454.7,46.17) {\textbf{\sgsub{SG1}{NVIDIA}}: RTX~4080~SUPER};
\node[sglabel, anchor=west, text=sg_ink, inner sep=1pt, xshift=4pt, yshift=0pt] at (axis cs:467.0,46.24) {320\,W};
\node[sglabel, anchor=south east, text=sg_ink, inner sep=1pt, xshift=-1pt, yshift=2pt] at (axis cs:372.5,43.93) {200};
\node[sglabel, anchor=north west, text=sg_ink, inner sep=1pt, xshift=2pt, yshift=-2pt] at (axis cs:319.6,29.52) {150\,W};
\node[sglabel, anchor=north, text=sg_ink, inner sep=1pt, xshift=0pt, yshift=-5pt] at (axis cs:431.3,35.43) {\textbf{\sgsub{SG1}{AMD}}: Radeon AI~PRO R9700};
\node[sglabel, anchor=west, text=sg_ink, inner sep=1pt, xshift=4pt, yshift=0pt] at (axis cs:479.4,35.83) {300\,W};
\node[sglabel, anchor=east, text=sg_ink, inner sep=1pt, xshift=-4pt, yshift=0pt] at (axis cs:382.8,34.71) {210\,W};
\node[sglabel, anchor=south east, text=sg_ink, inner sep=1pt, xshift=-3pt, yshift=9pt] at (axis cs:541.9,66.37) {\textbf{\sg{7}}, one RTX~PRO~6000 Max-Q};
\node[sglabel, anchor=north west, text=sg_ink, inner sep=1pt, xshift=2pt, yshift=-3pt] at (axis cs:608.0,78.57) {325\,W};
\node[sglabel, anchor=north west, text=sg_ink, inner sep=1pt, xshift=2pt, yshift=-3pt] at (axis cs:541.9,66.37) {250\,W};
\end{axis}
\end{tikzpicture}\\[-2pt]
{\sffamily\scriptsize\textcolor{sg_mute}{(a) three cards: speed against wall power as each card's limit comes down}}
\end{minipage}\hfill
\begin{minipage}[t]{0.40\textwidth}\vspace{0pt}\centering
\begin{tikzpicture}
\begin{axis}[sgaxis, scale only axis, width=0.80\linewidth, height=0.50\linewidth, xmin=-24, xmax=112, ymin=100, ymax=540,
  xlabel={seconds from the first change of limit}, ylabel={watts}, xtick={0,30,60,90}, ytick={100,200,300,400,500}]
\draw[sg_mute, line width=0.4pt, densely dotted] (axis cs:0.0,100) -- (axis cs:0.0,540);
\draw[sg_mute, line width=0.4pt, densely dotted] (axis cs:30.0,100) -- (axis cs:30.0,540);
\draw[sg_mute, line width=0.4pt, densely dotted] (axis cs:60.0,100) -- (axis cs:60.0,540);
\draw[sg_mute, line width=0.4pt, densely dotted] (axis cs:90.1,100) -- (axis cs:90.1,540);
\node[sglabel, anchor=south, text=sg_mute, inner sep=1pt] at (axis cs:-12.0,508) {320\,W};
\node[sglabel, anchor=south, text=sg_mute, inner sep=1pt] at (axis cs:15.0,508) {160\,W};
\node[sglabel, anchor=south, text=sg_mute, inner sep=1pt] at (axis cs:45.0,508) {320\,W};
\node[sglabel, anchor=south, text=sg_mute, inner sep=1pt] at (axis cs:75.1,508) {200\,W};
\node[sglabel, anchor=south, text=sg_mute, inner sep=1pt] at (axis cs:101.0,508) {320\,W};
\addplot[fig_node, line width=0.8pt] coordinates {(-24.0,456) (-23.5,458) (-23.0,458) (-22.5,459) (-22.0,459) (-21.5,460) (-21.0,460) (-20.5,466) (-20.0,466) (-19.5,466) (-19.0,465) (-18.5,465) (-18.0,468) (-17.5,468) (-17.0,464) (-16.5,464) (-16.0,469) (-15.5,469) (-15.0,471) (-14.5,471) (-13.9,478) (-13.4,478) (-12.9,468) (-12.4,468) (-11.9,468) (-11.4,468) (-10.9,470) (-10.4,470) (-9.9,473) (-9.4,473) (-8.9,466) (-8.4,466) (-7.9,464) (-7.4,464) (-6.9,465) (-6.4,465) (-5.9,468) (-5.4,468) (-4.9,466) (-4.4,466) (-3.9,473) (-3.4,473) (-2.9,467) (-2.4,467) (-1.9,466) (-1.4,466) (-0.9,466) (-0.3,466) (0.2,466) (0.7,466) (1.2,340) (1.7,340) (2.2,331) (2.7,331) (3.2,329) (3.7,329) (4.2,329) (4.7,327) (5.2,327) (5.7,336) (6.2,336) (6.7,336) (7.2,336) (7.7,335) (8.2,335) (8.7,334) (9.2,334) (9.7,334) (10.2,334) (10.7,331) (11.2,331) (11.7,332) (12.2,332) (12.7,330) (13.2,330) (13.7,329) (14.3,329) (14.8,330) (15.3,330) (15.8,334) (16.3,334) (16.8,332) (17.3,332) (17.8,328) (18.3,328) (18.8,332) (19.3,332) (19.8,330) (20.3,330) (20.8,334) (21.3,334) (21.8,332) (22.3,332) (22.8,338) (23.3,338) (23.8,334) (24.3,334) (24.8,334) (25.3,334) (25.8,330) (26.3,330) (26.8,327) (27.3,327) (27.8,328) (28.3,328) (28.8,328) (29.4,325) (29.9,325) (30.4,330) (30.9,330) (31.4,374) (31.9,374) (32.4,467) (32.9,467) (33.4,463) (33.9,463) (34.4,464) (34.9,464) (35.4,464) (35.9,464) (36.4,473) (36.9,473) (37.4,473) (37.9,473) (38.4,478) (39.0,478) (39.4,472) (39.9,472) (40.4,472) (40.9,472) (41.4,472) (41.9,472) (42.4,466) (42.9,466) (43.4,461) (44.0,461) (44.5,465) (45.0,465) (45.5,462) (46.0,462) (46.5,461) (47.0,461) (47.5,458) (48.0,458) (48.5,458) (49.0,458) (49.5,466) (50.0,466) (50.5,470) (51.0,470) (51.5,470) (52.0,473) (52.5,473) (53.0,472) (53.5,472) (54.0,469) (54.5,469) (55.0,467) (55.5,467) (56.0,466) (56.5,466) (57.0,469) (57.5,469) (58.0,467) (58.5,467) (59.0,464) (59.5,464) (60.0,469) (60.6,469) (61.1,462) (61.6,462) (62.1,363) (62.6,363) (63.1,364) (63.6,364) (64.1,369) (64.6,369) (65.1,367) (65.6,367) (66.1,372) (66.6,372) (67.1,374) (67.6,374) (68.1,372) (68.6,372) (69.1,371) (69.6,371) (70.1,379) (70.6,379) (71.1,370) (71.6,370) (72.1,375) (72.6,375) (73.1,371) (73.6,371) (74.1,371) (74.6,367) (75.1,367) (75.7,373) (76.2,373) (76.7,375) (77.2,375) (77.7,370) (78.2,370) (78.7,367) (79.2,367) (79.7,375) (80.2,375) (80.7,373) (81.2,373) (81.7,372) (82.2,372) (82.7,376) (83.2,376) (83.7,374) (84.2,374) (84.7,370) (85.2,370) (85.7,378) (86.2,378) (86.7,372) (87.2,372) (87.7,375) (88.2,375) (88.7,377) (89.2,377) (89.7,371) (90.2,371) (90.7,398) (91.2,398) (91.8,474) (92.3,474) (92.8,470) (93.3,470) (93.8,464) (94.3,464) (94.8,464) (95.3,464) (95.8,464) (96.3,464) (96.8,464) (97.3,461) (97.8,461) (98.3,462) (98.8,462) (99.3,458) (99.8,458) (100.3,458) (100.8,458) (101.3,477) (101.8,477) (102.3,480) (102.8,480) (103.3,472) (103.8,472) (104.3,465) (104.8,465) (105.3,465) (105.8,465) (106.3,468) (106.8,468) (107.3,472) (107.8,472) (108.4,458) (108.9,458) (109.4,454) (109.9,454) (110.4,456) (110.9,456) (111.4,472) (111.9,472)};
\addplot[fig_node, line width=0.7pt, dash pattern=on 2.4pt off 1.2pt] coordinates {(-23.6,288) (-23.1,288) (-22.6,289) (-22.1,289) (-21.6,289) (-21.1,290) (-20.6,289) (-20.1,289) (-19.6,290) (-19.1,290) (-18.6,291) (-18.1,291) (-17.6,291) (-17.1,296) (-16.6,296) (-16.1,292) (-15.6,292) (-15.1,292) (-14.6,292) (-14.1,292) (-13.6,292) (-13.1,292) (-12.6,293) (-12.1,293) (-11.6,292) (-11.1,292) (-10.6,293) (-10.1,293) (-9.6,293) (-9.1,292) (-8.6,293) (-8.1,293) (-7.6,293) (-7.1,293) (-6.6,293) (-6.1,298) (-5.6,298) (-5.1,293) (-4.6,293) (-4.1,293) (-3.6,294) (-3.1,294) (-2.6,294) (-2.1,294) (-1.6,293) (-1.1,293) (-0.6,293) (-0.1,293) (0.4,294) (0.9,165) (1.4,161) (1.9,160) (2.4,159) (2.9,160) (3.4,160) (3.9,159) (4.4,160) (4.9,159) (5.4,160) (5.9,159) (6.4,160) (6.9,159) (7.4,160) (7.9,160) (8.4,160) (8.9,160) (9.4,160) (9.9,160) (10.4,160) (10.9,160) (11.4,160) (11.9,160) (12.4,160) (12.9,160) (13.4,160) (13.9,160) (14.4,160) (14.9,160) (15.4,160) (15.9,160) (16.4,160) (16.9,160) (17.4,158) (17.9,160) (18.4,159) (18.9,159) (19.4,159) (19.9,160) (20.4,160) (20.9,160) (21.4,160) (21.9,160) (22.4,160) (22.9,160) (23.4,160) (23.9,160) (24.4,160) (24.9,160) (25.4,160) (25.9,160) (26.4,160) (26.9,160) (27.4,160) (27.9,160) (28.4,160) (28.9,160) (29.4,160) (29.9,160) (30.4,160) (30.9,243) (31.4,279) (31.9,294) (32.4,290) (32.9,290) (33.4,290) (33.9,290) (34.4,291) (34.9,291) (35.4,291) (35.9,291) (36.4,291) (36.9,290) (37.4,290) (37.9,291) (38.4,291) (38.9,291) (39.4,291) (39.9,299) (40.4,299) (40.9,299) (41.4,292) (41.9,292) (42.4,293) (42.9,293) (43.4,293) (43.9,293) (44.4,293) (44.9,293) (45.4,292) (45.9,292) (46.4,293) (46.9,293) (47.4,293) (47.9,293) (48.4,293) (48.9,297) (49.4,297) (49.9,292) (50.4,293) (50.9,293) (51.4,293) (51.9,293) (52.4,293) (52.9,293) (53.4,294) (53.9,293) (54.4,293) (54.9,293) (55.4,293) (55.9,294) (56.4,293) (56.9,293) (57.4,293) (57.9,294) (58.4,294) (58.9,294) (59.4,294) (59.9,298) (60.4,299) (60.9,207) (61.4,204) (61.9,200) (62.4,199) (62.9,200) (63.4,200) (63.9,200) (64.4,200) (64.9,200) (65.4,200) (65.9,200) (66.4,200) (66.9,200) (67.4,200) (67.9,200) (68.4,200) (68.9,200) (69.4,200) (69.9,200) (70.4,200) (70.9,200) (71.4,200) (71.9,200) (72.4,200) (72.9,200) (73.4,200) (73.9,200) (74.4,200) (74.9,200) (75.4,200) (75.9,200) (76.4,200) (76.9,200) (77.4,200) (77.9,200) (78.4,200) (78.9,200) (79.4,200) (79.9,200) (80.4,200) (80.9,200) (81.4,200) (81.9,200) (82.4,199) (82.9,200) (83.4,200) (83.9,200) (84.4,200) (84.9,200) (85.4,200) (85.9,200) (86.4,200) (86.9,200) (87.4,200) (87.9,200) (88.4,200) (88.9,200) (89.4,200) (89.9,200) (90.4,200) (90.9,296) (91.4,298) (91.9,297) (92.4,291) (92.9,291) (93.4,291) (93.9,291) (94.4,292) (94.9,292) (95.4,292) (95.9,292) (96.4,292) (96.9,291) (97.4,291) (97.9,292) (98.4,292) (98.9,292) (99.4,292) (99.9,292) (100.4,292) (100.9,292) (101.4,292) (101.9,298) (102.4,299) (102.9,296) (103.4,293) (103.9,293) (104.4,293) (104.9,293) (105.4,293) (105.9,294) (106.4,294) (106.9,293) (107.4,293) (107.9,293) (108.4,293) (108.9,294) (109.4,294) (109.9,294) (110.4,294) (110.9,293) (111.4,294) (111.9,294)};
\node[sglabel, anchor=north west, text=sg_ink, inner sep=1pt] at (axis cs:2.5,318) {the node,};
\node[sglabel, anchor=north west, text=sg_ink, inner sep=1pt] at (axis cs:2.5,294) {at the wall};
\node[sglabel, anchor=south west, text=sg_ink, inner sep=1pt] at (axis cs:2.5,172) {its GPU};
\end{axis}
\end{tikzpicture}\\[-2pt]
{\sffamily\scriptsize\textcolor{sg_mute}{(b) the \sgn: the wall and its GPU around four changes of the limit}}
\end{minipage}
\caption{\textbf{A node can give power back.} Qwen3.8-27B at 3 bits, every layer on one card, one request at a time. (a)~Three cards (Table~\ref{tab:limit}): each point is one power limit of the card, in watts, against its node's draw at the plug. Grey lines: equal tokens per kWh at the wall; on logarithmic axes, a curve flatter than they are buys tokens per kWh as its limit comes down. (b)~The \sgn: the limit changes every 30\,s (above each interval): solid, the node at its plug; dashed, its GPU.}\label{fig:cap}
\end{figure*}

\begin{table}[t]
\centering\sgtable\footnotesize\setlength{\tabcolsep}{2.7pt}
\caption{\textbf{A lower power limit, card by card.} Qwen3.8-27B at 3 bits, one request at a time; each card from its default limit, the node at its plug.}\label{tab:limit}
\begin{tabularx}{\columnwidth}{@{}Y l c c r r r@{}}
\toprule
\tabhead Card & Node & Limits, W & From\,$\rightarrow$\,to & Wall & Speed & \multicolumn{1}{>{\columncolor{sg_solar_lt}[\tabcolsep][0pt]}r@{}}{Tokens/kWh} \\
\midrule
RTX~4080~SUPER & SG1 & 150--385 & 320\,$\rightarrow$\,200 & $-$20\,\% & $-$5\,\% & \textbf{+19\,\%} \\
\tabalt Radeon AI~PRO R9700 & SG1 & 210--300 & 300\,$\rightarrow$\,210 & $-$20\,\% & $-$3\,\% & \textbf{+21\,\%} \\
RTX~PRO~6000 Max-Q & \sg{7} & 250--325 & 300\,$\rightarrow$\,250 & $-$7\,\% & $-$12\,\% & \textbf{$-$4 to $-$6\,\%} \\
\bottomrule
\end{tabularx}
\end{table}

\emph{A limit: more tokens from each kWh, for little speed, on a card with power to spare} (Table~\ref{tab:limit}, Figure~\ref{fig:cap}a). Lowered by hand from \capDef{} to \capKnee\,W, the limit of the \sgn's card takes the node from \capWallDef{} to \capWallKnee\,W at the wall, at that raised idle level; below \capKnee\,W speed falls faster than power, since \capRestW\,W of the node's draw is not its GPU. The node's AMD card gives as much with the same model, down to the lowest limit its driver takes. A 96\,GB card of the \sg{7} does not: its limit comes down only 50\,W from its default, a sixth of it, and its speed follows it. The 600\,W cards of its family draw about 420\,W with this model and throttle at 300~\cite{luo2026energy}; this one works at its limit from the start (\plqWarmPct\,\% slower warm than from idle: its curve is of a warm card). Timed on the \sgn, the wall settles \stepWallLo{} to \stepWallHi\,s after the command, down and up alike, and every request completes (Figure~\ref{fig:cap}b). An operator can thus keep a node of such cards at a lower limit, for more tokens from the same energy, or tell it to shed power when its site asks, at a small price in throughput: three cards, one model, a request at a time. Others have published such curves for data-centre and 600\,W workstation cards~\cite{mcdonald2022great,patel2023polca,mayr2026benchmarking,luo2026energy}, and 256 data-centre GPUs have held a quarter less power for three hours at a utility's request~\cite{colangelo2025grid}.

\subsection{Counted as photovoltaic}\label{sec:solar}\label{sec:equivalents}

Every node of this pool has photovoltaics at its site, and over a year a model of the array at site~A (PVGIS, the European Commission's Photovoltaic Geographical Information System) gives \eqArrayOver{} times what the pool's six nodes draw. On that annual balance we count \emph{all the energy metered at the plugs as photovoltaic}; hour by hour part of it comes from the grid.
We have read the inverter behind the nodes of site~A since 12~November 2026. In its first \pvmDays{} days, to \pvmLastDay, the site drew \pvmLoadKwh\,kWh: \pvmDirectPct\,\% straight from the array, \pvmBattPct\,\% through the battery and \pvmGridPct\,\% from the grid, which also gave the battery \pvmBattFromGridPct\,\% of its charge. The site's nodes drew \pvmNodesPct\,\% of it, from the same origins (\pvmNodesDirectPct, \pvmNodesBattPct{} and \pvmNodesGridPct\,\%). Since 1~December the node at site~B reads its site's inverter as well; those readings are its host's.
The nodes' draw is flat, within \flHourSpread\,\% of its mean by hour of the day. A model of the array (PVGIS, \pvKwp\,kWp, the weather of \solYear~\cite{jrcpvgis,huld2012pvgis}) with those nodes as its only load supplies \solDirect\,\% of their energy as it is produced, the two fifths that a flat load takes directly however much larger the array~\cite{weniger2013sizing,acun2023carbon}, and \solBatt\,\% with the site's \storageKwh\,kWh of storage.

A year of the six nodes at their metered rate is \eqYearMwh\,MWh: the electricity of \eqHouseYear{} Spanish households~\cite{eurostat2026households}. Bought from the grid it would emit \eqTonnesEs\,t of CO$_2$ more in Spain and \eqTonnesEu\,t on the Union's mix~\cite{ember2026yearly}, the latter \eqKmEu\,km of a new car~\cite{eea2026cars}. A million tokens of the 27B model take \eqMtokKwhOne\,kWh at 3 bits with one request on a small node, and \eqMtokKwhLoaded\,kWh at 4 bits on a loaded large one. The nodes' watts end as heat indoors, on \solHeatPct\,\% of the year's days at or below 15\,$^{\circ}$C.

\begin{answer}{4}
A whole computer around each GPU: \textbf{a node idles at \flIdleLo{} to \flIdleHi\,W, and that floor is \flFloorLo{} to \flFloorOthersHi\,\% of its energy (\flFloorHi\,\% in one node)}. A kWh at the wall buys \pwCtlJ{} tokens of the 27B at 3 bits, one request, on a small node's GPU that holds it, and about \pwWanJ{} across two sites; load raised a 9B's up to \stNover{} times. \textbf{A lower power limit on either card of the \sg{1} buys \capTokGainPct{} to \plrTokGainPct\,\% more tokens per kWh for \plrSpeedLostPct{} to \capLostPct\,\% of the speed}: the node draws a fifth less, within about two seconds where we timed the change, energy saved or power given back to its site; a 96\,GB card, at its limit from the start, has no such margin. We count its energy as photovoltaic on an annual balance, a year of it the electricity of \eqHouseYear{} households; hour by hour a model gives the array \solDirect\,\% of a flat load directly and \solBatt\,\% with storage, and its first \pvmDays{} metered days, to \pvmLastDay, \pvmDirectPct\,\% directly.
\end{answer}

\Needspace{8\baselineskip}
\section{RQ5: Can a Placement Be Planned?}\label{sec:scaling}
Figure~\ref{fig:models} has shapes: on one card a flat part and then a fall, across sites a floor, past the card a step. Prior work has every term of a relation for them (Section~\ref{sec:related}). This section writes two for inference on a pool of unequal nodes, one request at a time: it works one token through them, fits their constants to every run measured here, and then evaluates them with models and precisions that the fit never used.

\subsection{Two relations, fitted to every run}\label{sec:bytes}\label{sec:watts}\label{sec:rulestest}
\emph{A token's time: bytes and trips.} Equation~\ref{eq:line} gave the time between two tokens of one request, $T$, as the nodes' compute plus the round trips. Written out device by device, it is
\begin{equation}
T \;=\; \sum_{d}\Big(\,\tgraph{$\sigma_d\,(\tau_d+g\,t_d)$}\;+\;\tbytes{$\dfrac{W_d}{B_d}$}\,\Big)\;+\;\sum_{\ell}\ttrip{$\mathrm{RTT}_{\ell}$}\,,\label{eq:time}
\end{equation}
in ms, with three things that take the time, each in one colour here, in Table~\ref{tab:rules} and in Figure~\ref{fig:bill}. \tgraph{The graph:} a device $d$, a card or the main node's processor for the layers that fit no card, takes a fixed time per token, $\tau_d$ (ms), and a time $t_d$ (ms) for each of the $g$ nodes of the model's compute graph, for the share $\sigma_d$ of the model that it holds. \tbytes{The bytes:} it reads the $W_d$ gigabytes of weights that it holds once per token (for a mixture of experts, those of the experts that a token is routed to), at its memory's rate $B_d$ (GB/s; the table gives its inverse, the ms that a GB takes). \ttrip{The trips:} each lending node $\ell$ adds one round trip, $\mathrm{RTT}_{\ell}$ (ms). The terms add, since one device works at a time~\cite{stengel2015ecm}, where a roofline takes a maximum~\cite{williams2009roofline}. On one card it is Hockney's line~\cite{hockney1982characterization,hockney1993parkbench}: on the \sga's card, below a half-size of \sfHalfLo{} to \sfHalfHi\,GB the graph decides a model's speed, and above it the bytes do (Figure~\ref{fig:rules}a).

\emph{A token's energy: standing watts.} A token's energy at the wall is that time at the waiting power of every node of the placement, plus what each device adds while it works~\cite{fan2007power}:
\begin{equation}
E \;=\; \twait{$T\displaystyle\sum_{n}P^{\mathrm{wait}}_{n}$}\;+\;\twork{$\displaystyle\sum_{d}\Delta P_d\,T_d$}\,,\label{eq:energy}
\end{equation}
in joules, with $T$ and $T_d$ in seconds (the ms of Equation~\ref{eq:time} over 1{,}000). \twait{Waiting:} each node $n$ draws its waiting power $P^{\mathrm{wait}}_{n}$ (W) for the whole of $T$. \twork{Working:} a device adds $\Delta P_d$ (W) during $T_d$, its own two terms of Equation~\ref{eq:time}. These are the two terms of the energy roofline~\cite{choi2013energyroofline,niu2026tokenenergy}, read here at the wall and summed over nodes that wait; a kWh then buys $3.6\times10^{6}/E$ tokens. Waiting, the main node draws \sfWaitPct\,\% of what it draws at work~\cite{barroso2007case}.

\begin{figure*}[t]
\centering
\begin{minipage}[t]{0.485\textwidth}\sffamily\scriptsize\color{sg_body}\raggedright
{\footnotesize\bfseries\color{sg_ink}Llama-3.3-70B at 4 bits: the \sgsub{SG1}{AMD} with the SG0.25, on their LAN}\par\vspace{4pt}
\textcolor{sg_mute}{the time between two tokens, Equation~\ref{eq:time}}\par\vspace{2pt}
\begin{tikzpicture}[x=1cm, y=1cm, line cap=butt]\fill[term_graph] (0.000,0) rectangle (0.149,0.25);\fill[term_bytes] (0.169,0) rectangle (2.251,0.25);\fill[term_bytes] (2.271,0) rectangle (2.760,0.25);\fill[term_bytes!50!sg_paper] (2.780,0) rectangle (7.794,0.25);\fill[pattern=north east lines, pattern color=sg_paper] (2.780,0) rectangle (7.794,0.25);\fill[term_trip] (7.814,0) rectangle (7.839,0.25);\end{tikzpicture}\par\vspace{1pt}
\setlength{\tabcolsep}{2.5pt}\renewcommand{\arraystretch}{1.12}\begin{tabular}{@{}c l p{0.69\linewidth} r@{}}
\termchip{term_graph} & \tgraph{graph} & the graph's 2{,}649 nodes, on the cards by their shares & 3.7\,ms \\
\termchip{term_bytes} & \tbytes{bytes} & 28.5\,GB on the \sgsub{SG1}{AMD}'s card $\times$ 1.63\,ms/GB & 46.3\,ms \\
\termchip{term_bytes} & \tbytes{bytes} & 7.5\,GB on the SG0.25's card $\times$ 1.48\,ms/GB & 11.2\,ms \\
\termchiph{term_bytes!50!sg_paper} & \tbytes{bytes} & 5.9\,GB in system memory $\times$ 18.7\,ms/GB & 111\,ms \\
\termchip{term_trip} & \ttrip{trip} & a round trip on the LAN & 0.8\,ms \\
\cmidrule(l){3-4} & & \textcolor{sg_ink}{\textbf{173\,ms a token by the relation}}; measured, 170\,ms & \\
\end{tabular}\par\vspace{5pt}
\textcolor{sg_mute}{its energy at the main node's plug, Equation~\ref{eq:energy}}\par\vspace{2pt}
\begin{tikzpicture}[x=1cm, y=1cm, line cap=butt]\fill[term_wait] (0.000,0) rectangle (4.934,0.25);\path[draw=fig_node, line width=0.5pt, fill=sg_paper] (4.966,0.012) rectangle (7.068,0.238);\path[draw=fig_node, line width=0.5pt, fill=sg_paper] (7.092,0.012) rectangle (7.838,0.238);\end{tikzpicture}\par\vspace{1pt}
\begin{tabular}{@{}c l p{0.69\linewidth} r@{}}
\termchip{term_wait} & \twait{waiting} & the node, waiting or at work: 0.173\,s $\times$ 186\,W & 32.2\,J \\
\termchipo & \twork{working} & its card at work: 0.050\,s $\times$ 279\,W more & 13.8\,J \\
\termchipo & \twork{working} & its processor at work: 0.111\,s $\times$ 45\,W more & 5.0\,J \\
\cmidrule(l){3-4} & & \textcolor{sg_ink}{\textbf{51.0\,J a token: 70.6 thousand tokens per kWh}}; measured, 69.4 & \\
\end{tabular}
\end{minipage}
\hfill
\begin{minipage}[t]{0.485\textwidth}\sffamily\scriptsize\color{sg_body}\raggedright
{\footnotesize\bfseries\color{sg_ink}The same model with a third node, the SG0.5, through the relay}\par\vspace{4pt}
\textcolor{sg_mute}{the time between two tokens, Equation~\ref{eq:time}}\par\vspace{2pt}
\begin{tikzpicture}[x=1cm, y=1cm, line cap=butt]\fill[term_graph] (0.000,0) rectangle (0.133,0.25);\fill[term_bytes] (0.153,0) rectangle (1.658,0.25);\fill[term_bytes] (1.678,0) rectangle (2.822,0.25);\fill[term_bytes] (2.842,0) rectangle (3.209,0.25);\fill[term_trip] (3.229,0) rectangle (3.254,0.25);\fill[term_trip] (3.274,0) rectangle (7.847,0.25);\end{tikzpicture}\par\vspace{1pt}
\setlength{\tabcolsep}{2.5pt}\renewcommand{\arraystretch}{1.12}\begin{tabular}{@{}c l p{0.69\linewidth} r@{}}
\termchip{term_graph} & \tgraph{graph} & the graph's 2{,}649 nodes, on the cards by their shares & 3.8\,ms \\
\termchip{term_bytes} & \tbytes{bytes} & 23.4\,GB on the \sgsub{SG1}{AMD}'s card $\times$ 1.63\,ms/GB & 38.1\,ms \\
\termchip{term_bytes} & \tbytes{bytes} & 12.0\,GB on the SG0.5's card $\times$ 2.43\,ms/GB & 29.1\,ms \\
\termchip{term_bytes} & \tbytes{bytes} & 6.5\,GB on the SG0.25's card $\times$ 1.48\,ms/GB & 9.7\,ms \\
\termchip{term_trip} & \ttrip{trip} & a round trip on the LAN & 0.7\,ms \\
\termchip{term_trip} & \ttrip{trip} & a round trip through the relay & 115\,ms \\
\cmidrule(l){3-4} & & \textcolor{sg_ink}{\textbf{196\,ms a token by the relation}}; measured, 206\,ms & \\
\end{tabular}\par\vspace{5pt}
\textcolor{sg_mute}{its energy at the main node's plug, Equation~\ref{eq:energy}}\par\vspace{2pt}
\begin{tikzpicture}[x=1cm, y=1cm, line cap=butt]\fill[term_wait] (0.000,0) rectangle (5.967,0.25);\path[draw=fig_node, line width=0.5pt, fill=sg_paper] (5.999,0.012) rectangle (7.838,0.238);\end{tikzpicture}\par\vspace{1pt}
\begin{tabular}{@{}c l p{0.69\linewidth} r@{}}
\termchip{term_wait} & \twait{waiting} & the node, waiting or at work: 0.196\,s $\times$ 186\,W & 36.6\,J \\
\termchipo & \twork{working} & its card at work: 0.041\,s $\times$ 279\,W more & 11.4\,J \\
\cmidrule(l){3-4} & & \textcolor{sg_ink}{\textbf{48.0\,J a token: 75.1 thousand tokens per kWh}}; measured, 72.1 & \\
\end{tabular}
\end{minipage}
\caption{\textbf{One token, term by term.} Two placements of one model worked through Equations~\ref{eq:time} and~\ref{eq:energy} with the constants of Table~\ref{tab:rules}: each strip is a token's time, or its energy at the main node's plug, divided among its terms, and the lines under it add it up. Hatched: bytes that the processor reads from system memory. Beside each total, what we measured.}\label{fig:bill}
\end{figure*}

\begin{figure*}[t]
\centering
\input{tex/fig_rules.tex}
\caption{\textbf{The two relations against what we measured}, with the constants of Table~\ref{tab:rules}. (a)~Each card with the models that it holds whole: tokens/s of one request against the gigabytes of weights; the band is Equation~\ref{eq:time} for that card between the smallest and the largest graph of those models, and the dashed line its half-size, left of which \tgraph{the graph} decides and right of which \tbytes{the bytes} do. (b)~Time between two tokens, every run of the fit, and (c)~the main node's draw at its plug: what the relation gives against what we measured; on the line they agree. (d)~Files that the fit never used, on one 96\,GB card: the tokens/s measured as a share of what the relation gave for each, and the two figures.}\label{fig:rules}
\end{figure*}

\emph{One token, step by step} (Figure~\ref{fig:bill}, left). The 70B at 4 bits runs on the \sga{} with the \sg{0.25} on their LAN. Its graph has \blNodes{} nodes, \blGraphMs\,ms on the two cards. The main card reads its \blCardGb\,GB at \blCardMsGb\,ms a GB, \blCardMs\,ms; the lending card, its \blLendGb\,GB, \blLendMs\,ms; the processor, the \blCpuGb\,GB left in system memory at \pcMsPerGb\,ms a GB, \blCpuMs\,ms; the LAN round trip adds \blTripMs\,ms. That is \blT\,ms a token, where we measured \blTMeasured. For its energy, the main node draws \sfPWait\,W during those \blT\,ms, \blWaitJ\,J; \sfDPCard\,W more while its card works, \blCardJ\,J; and \sfDPCpu\,W more while its processor does, \blCpuJ\,J: \blE\,J a token, \blKwh{} thousand tokens per kWh at its plug, where we measured \blKwhMeasured. With a third node through the relay every layer is on a card and the trip is the largest term: \blThreeT\,ms by the relation, \blThreeTMeasured{} measured.

\begin{table}[t]
\centering\sgtable\footnotesize\setlength{\tabcolsep}{3.0pt}
\caption{\textbf{What a token pays.} The constants of Equations~\ref{eq:time} and~\ref{eq:energy}, fitted to every run (Section~\ref{sec:bytes}), each with its symbol in the colour of its term: what each thing adds to the time between two tokens of one request, what the main node draws at its plug meanwhile, and their product. The draw is $P^{\mathrm{wait}}$, 186\,W, while the node waits, and $P^{\mathrm{wait}}+\Delta P_d$ while its card (465\,W) or its processor (232\,W) works. $^{\dagger}$The main node's share: the lending node's own draw comes on top. The \sgn's and the 96\,GB card's rows carry no draw, since we fitted the energy relation with the \sga's card as main node; the table gives a start $\tau_d$ where the fit found one (it is zero for the other three cards).}\label{tab:rules}
\begin{tabularx}{\columnwidth}{@{}Y l r r r@{}}
\toprule
\tabhead A token that\ldots & Symbol & Time & Draw & Joules \\
\midrule
starts on the \sgsub{SG1}{AMD}'s card & \tgraph{$\tau_d$} & 0.42\,ms & 465\,W & 0.19\,J \\
\tabalt runs a thousand nodes of its graph there & \tgraph{$10^{3}\,t_d$} & 1.66\,ms & 465\,W & 0.77\,J \\
reads a GB there (615\,GB/s, 96\,\% of its specification) & \tbytes{$1/B_d$} & 1.63\,ms & 465\,W & 0.76\,J \\
\tabalt starts on the SG0.25's card & \tgraph{$\tau_d$} & 0.54\,ms & 186\,W & 0.10\,J$^{\dagger}$ \\
runs a thousand nodes there & \tgraph{$10^{3}\,t_d$} & 0.74\,ms & 186\,W & 0.14\,J$^{\dagger}$ \\
\tabalt reads a GB there (674\,GB/s, 89\,\%) & \tbytes{$1/B_d$} & 1.48\,ms & 186\,W & 0.28\,J$^{\dagger}$ \\
runs a thousand nodes on the SG0.5's card & \tgraph{$10^{3}\,t_d$} & 0.98\,ms & 186\,W & 0.18\,J$^{\dagger}$ \\
\tabalt reads a GB there (411\,GB/s, 92\,\%) & \tbytes{$1/B_d$} & 2.43\,ms & 186\,W & 0.45\,J$^{\dagger}$ \\
runs a thousand nodes on the \sgsub{SG1}{NVIDIA}'s card & \tgraph{$10^{3}\,t_d$} & 1.31\,ms & -- & -- \\
\tabalt reads a GB there (712\,GB/s, 97\,\%) & \tbytes{$1/B_d$} & 1.41\,ms & -- & -- \\
runs a thousand nodes on a 96\,GB card of the \sg{7} & \tgraph{$10^{3}\,t_d$} & 0.74\,ms & -- & -- \\
\tabalt reads a GB there (1{,}484\,GB/s, 83\,\%) & \tbytes{$1/B_d$} & 0.67\,ms & -- & -- \\
reads a GB from the \sgsub{SG1}{AMD}'s system memory (54\,GB/s, 70\,\% of its standard) & \tbytes{$1/B_d$} & 18.7\,ms & 232\,W & 4.33\,J \\
\tabalt crosses the LAN to a lending node and back & \ttrip{$\mathrm{RTT}_\ell$} & 0.70\,ms & 186\,W & 0.13\,J$^{\dagger}$ \\
crosses the relay to a lending node and back & \ttrip{$\mathrm{RTT}_\ell$} & 115\,ms & 186\,W & 21.4\,J$^{\dagger}$ \\
\bottomrule
\end{tabularx}
\end{table}

\begin{figure*}[t]
\centering
\input{tex/fig_compose.tex}
\caption{\textbf{Four relations, from what is needed to the Micro-Nodes that give it.} Panels (a) to (c) share one axis, PFLOPS, and carry one example, \rlScale{} PFLOPS, as two pools by the sum: \rlScaleSeven{} \sg{7} or \rlScaleQuarter{} \sg{0.25}. (a)~The nodes of each class that add up to a number of PFLOPS; a fill is the GPU memory of what is drawn, a node or the nodes of a cell. (b)~The 9B served as replicas, each held at its own number of requests in flight: the pool as we built it, with the node that joined at each point, and the pools of one class. Past the pool's \rlPoolCells{} PFLOPS every point is a sum of measured nodes, not a measurement. \appModels{} draws (b) for three more models, and the four relations for a fourth (Figure~\ref{fig:qwen4pool}). (c)~The same for the draw at the wall, a day of it; we estimate the \sg{0.5}'s, and the \sg{2} was off in (b) and (c). (d)~The 27B at 4 bits split across each composition, one request: its compute and a round trip per lending node; left of a dotted line, that many tokens/s or more. A request that fits one node takes that node's time in a pool of any size.}\label{fig:compose}
\end{figure*}

\emph{The fit.} We fitted the constants by least squares to the \sfRuns{} runs of one request that the model set's engine made on the five cards of the fleet: \sfFiles{} model files (\sfModels{} models of 0.8 to 70 billion parameters, at 3 to 16 bits), alone, with a second card, over the LAN, through the relay and both. The time relation takes three constants a card ($\tau_d$, $t_d$ and $B_d$), one for the main node's system memory, and each join's round trip as measured. It gives a run's time within \sfMed\,\% in the median and \sfMax\,\% at most, \sfWithin{} of the \sfRuns{} within a tenth (Figure~\ref{fig:rules}b), and within \sfLooMed\,\% and \sfLooMax\,\% for a model whose runs we left out of the fit: \sfLooJoinLo{} to \sfLooJoinHi\,\% in the median and \sfLooJoinMax\,\% at most for the joins on a LAN, through the relay and both (Table~\ref{tab:loo}). A card reads its weights at \sfShareLo{} to \sfShareHi\,\% of its memory's specified rate, and system memory at \sfCpuPct\,\% of its standard. The energy relation takes three constants of the main node: \sfPWait\,W waiting, \sfDPCard\,W more while its card works and \sfDPCpu\,W more while its processor computes. On the \sfWattRuns{} runs that hold the card at its limit it gives the draw at the plug within \sfWattMed\,\% in the median and \sfWattMax\,\% at most (Figure~\ref{fig:rules}c; \sfWattLooMed\,\% in the median for a model left out), and tokens per kWh within \sfKwhMed\,\% and \sfKwhMax\,\%; two cards in one process draw more than it gives (\appMakers{}).

\emph{Asked for files we did not fit it to.} \newfilesText

\subsection{From a requirement to a composition}\label{sec:follows}\label{sec:relations}
Figure~\ref{fig:compose} goes the other way: from what is needed to the Micro-Nodes that give it. Its four relations are in print as rules~\cite{jiang2025demystifying,griggs2024melange,meshllm,berenbaum2026shards}; measured here are their constants for these cards and how they hold on this pool, of \rlPoolCells{} PFLOPS. Beyond that size the figure is arithmetic on those constants: we tried no router, relay or supply there.

\emph{Three quantities add over a pool's nodes, whatever joins them.} \emph{Its PFLOPS} are the sum of its nodes' classes: \rlScale{} PFLOPS are \rlScaleSeven{} \sg{7} or \rlScaleQuarter{} \sg{0.25}. \emph{Its tokens/s as replicas}: grown node by node to ten cards on five nodes and two sites, each replica held at its own number of requests in flight, the pool served \rlPoolTps{} tokens/s of the 9B, \rlPoolPct\,\% of what its cards gave alone, and no step fell more than \rlStepWorst\,\% below its sum. A router that gives every replica the same number leaves \rlEqualPct\,\% unused, and in the third minute of a hold a 96\,GB card gives \rlLargeHeldLo{} to \rlLargeHeldHi\,\% less than in the first. What a PFLOPS serves depends on its card, \rlCellLo{} to \rlCellHi{} tokens/s of that model, so we sum a pool node by node; and the large nodes' figures are floors, since one server left a 96\,GB card at \pmNineUse\,\% of use and a second on it added \pmNineTwoPct\,\% (\appModels{}). \emph{Its draw at the wall}: with every card at work a PFLOPS takes \rlKwhLo{} to \rlKwhHi\,kWh a day by its class, the large nodes the least.

By these sums, \rlScaleTimes{} times beyond the pool that we built, and untested there, the \rlScaleSeven{} \sg{7} would serve \rlScaleTpsSeven{} million tokens/s of that model on \rlScaleMwhSeven\,MWh a day, and the \rlScaleQuarter{} \sg{0.25}, \rlScaleTpsQuarter{} million on \rlScaleMwhQuarter. What the marketplace credited adds the same way: \rlMonth\,\texteuro{} a month would have taken \rlMonthLo{} to \rlMonthHi{} PFLOPS on offer at those weeks' credits (Section~\ref{sec:kwh}).

\emph{The joins set one: the time of a token.} A request split across nodes follows Equation~\ref{eq:time}, with one round trip for each lending node. A 96\,GB card joined to a small node's card gave \rlUone{} tokens/s over a LAN and \rlUtwo{} through the relay to the other site, within \rlFormMax\,\% of it. Read backwards: a 96\,GB card that holds the 27B takes \rlBudgetOneMs\,ms a token, so 50\,ms a token (20~tokens/s) admits tens of LAN joins, \rlBudgetDirect{} on the direct path and none through the relay; 200\,ms~\cite{berenbaum2026shards}, one. Dashed in the figure, three large nodes joined each way, by these sums.

\emph{The same four relations for a new model, from a day of runs.} Figure~\ref{fig:qwen4pool} (\appModels{}) draws them for Qwen4-35B-A3B, a mixture of experts that we add here, on the two large nodes and the \sg{1}, counting cards so that a tenant can take a node whole or in part: as replicas the \sg{7}'s cards gave \qfSevenPct\,\% of their sum, a node drew a floor and so much a card at work, within \qfLineErr\,\% for one to four cards, and a join cost a token \qfJoinTrips{} round trips ($r$ of Equation~\ref{eq:line}, read from one slope). We plan a model that a node holds card by card.

\emph{Using the relation.}\label{sec:layers} The engine divides a model among cards by their free memory, which in the two-card node puts two thirds of it on the slower card. The division that the time relation picks, \lyBestShare\,\% on the NVIDIA card in place of \lyEngineShare, took a request from \lyEngine{} to \lyBest{} tokens/s, \lyBestPct\,\% more~\cite{mei2025helix,li2026prima,rangwala2026kafila}.

\begin{answer}{5}
Yes, for inference, from constants measured once. A token's time is a start, the nodes of its graph, its bytes over each memory's rate and a trip per lending node: fitted to \sfRuns{} runs on five cards it gives a run within \sfMed\,\% in the median and \sfMax\,\% at most (\sfLooMed\,\% and \sfLooMax\,\% for a model left out of the fit), and a division of layers chosen with it ran \lyBestPct\,\% faster. \nfAnswer{} The watts relation gives the main node's draw within \sfWattMed\,\% in the median and \sfWattMax\,\% at most, and \sfWattLooMed\,\% for a model left out (Table~\ref{tab:loo}). A pool's PFLOPS, its tokens/s as replicas and its draw at the wall add over its nodes (the pool grown to ten cards: within \rlStepWorst\,\% of the sum), and a join adds its round trips (within \rlFormMax\,\%).
\end{answer}

\Needspace{8\baselineskip}
\section{RQ6: How Do Small Nodes Compare with a Large One?}\label{sec:large}
We read what distributing costs against the same work in one place. The model set ran again, with its engine, cells and client, on the fleet's two large nodes: the \sg{7}, four RTX~PRO~6000 Max-Q cards (96\,GB and 300\,W each) on PCIe~5.0 $\times$16 links, and the \sg{3}, two of them on $\times$8 links, each node at its own metered plug. That a 96\,GB card is faster than a card of 10 to 32\,GB is no finding. We put the question from the small nodes' side: how much of what a large card gives do smaller and slower cards give, alone and joined (Figure~\ref{fig:large}; Table~\ref{tab:when} sets them side by side, with published figures for data-centre accelerators)?

\subsection{What small cards give of a large one}\label{sec:largecard}\label{sec:cardsplit}\label{sec:onenode}\label{sec:largerep}\label{sec:capital}

\begin{figure*}[t]
\centering
\begin{tikzpicture}
\begin{axis}[sgaxis, scale only axis, name=shp0, width=0.133\textwidth, height=0.165\textwidth, xmode=log, minor tick style={draw=none}, xmin=0.36, xmax=64, ymin=0, ymax=72, xtick={0.5,2,8,32}, xticklabels={0.5,2,8,32}, ytick={0,20,40,60}, yticklabels={0,20,40,60}, ylabel={\% of one 96\,GB card's tokens/s}, xlabel={weights (GB)}]
\draw[sg_mute, line width=0.4pt, densely dashed] (axis cs:0.36,44.4) -- (axis cs:64,44.4);
\node[sglabel, anchor=west, inner sep=1.5pt, text=sg_mute] at (axis cs:64,44.4) {44\,\%};
\addplot[only marks, forget plot, mark=diamond*, mark size=2.2pt, fig_node, mark options={draw=sg_paper, line width=0.25pt}] coordinates {(0.547,40.39) (0.803,39.38) (1.321,40.65) (1.506,33.11) (2.005,41.28) (2.874,44.4) (3.765,36.95) (4.483,40.44) (5.328,44.53) (8.413,38.48) (8.454,40.82) (12.44,45.99) (15.88,39.21) (16.48,45.87) (27.3,41.36)};
\addplot[only marks, forget plot, mark=diamond*, mark size=2.4pt, fig_node, mark options={fill=sg_paper, line width=0.6pt}] coordinates {(41.92,12.37) (51.25,8.259)};
\addplot[only marks, forget plot, mark=x, mark size=2.1pt, fig_node, mark options={line width=0.9pt}] coordinates {(1.506,50.04) (0.5469,64.59) (0.8026,57.17) (3.765,48.94) (1.321,55.73) (2.005,53.84) (2.874,54.36) (4.483,49.85) (5.328,53.87)};
\addplot[only marks, forget plot, mark=+, mark size=2.3pt, fig_node, mark options={line width=0.9pt}] coordinates {(0.547,54.76) (1.321,45.02) (2.874,39.32) (4.483,34.89) (5.328,36.75)};
\node[sglabel, anchor=south west, font=\sffamily\scriptsize\bfseries, text=sg_body, inner sep=0pt] at (rel axis cs:0,1.045) {(a)\enspace one small card};
\end{axis}
\begin{axis}[sgaxis, scale only axis, name=shp1, at={(shp0.south east)}, xshift=0.047\textwidth, anchor=south west, width=0.133\textwidth, height=0.165\textwidth, xmode=log, minor tick style={draw=none}, xmin=0.36, xmax=64, ymin=0, ymax=72, xtick={0.5,2,8,32}, xticklabels={0.5,2,8,32}, ytick={0,20,40,60}, yticklabels={}, xlabel={weights (GB)}]
\draw[sg_mute, line width=0.4pt, densely dashed] (axis cs:0.36,45) -- (axis cs:64,45);
\node[sglabel, anchor=west, inner sep=1.5pt, text=sg_mute] at (axis cs:64,45) {45\,\%};
\addplot[only marks, forget plot, mark=halfcircle*, mark size=2.0pt, fig_node, mark options={draw=fig_node, line width=0.4pt, rotate=90}, mark color=fig_node!30] coordinates {(41.92,52.12) (1.506,37.57) (0.547,46.33) (0.547,45.37) (0.803,43.97) (12.44,48.8) (16.48,47.64) (16.48,48.12) (27.3,42.93) (3.765,40.25) (1.32,45.21) (2.005,44.88) (8.413,39.27) (2.874,48.21) (4.483,43.62) (15.88,40.66) (5.327,47.66) (8.454,41.57)};
\addplot[only marks, forget plot, mark=halfcircle*, mark size=2.0pt, fig_node, mark options={draw=fig_node, line width=0.4pt, rotate=90, fill=sg_paper}, mark color=sg_paper] coordinates {(51.25,20.27)};
\node[sglabel, anchor=south west, font=\sffamily\scriptsize\bfseries, text=sg_body, inner sep=0pt] at (rel axis cs:0,1.045) {(b)\enspace both cards of one node};
\end{axis}
\begin{axis}[sgaxis, scale only axis, name=shp2, at={(shp1.south east)}, xshift=0.047\textwidth, anchor=south west, width=0.133\textwidth, height=0.165\textwidth, xmode=log, minor tick style={draw=none}, xmin=0.36, xmax=64, ymin=0, ymax=72, xtick={0.5,2,8,32}, xticklabels={0.5,2,8,32}, ytick={0,20,40,60}, yticklabels={}, xlabel={weights (GB)}]
\draw[sg_mute, line width=0.4pt, densely dashed] (axis cs:0.36,38.4) -- (axis cs:64,38.4);
\node[sglabel, anchor=west, inner sep=1.5pt, text=sg_mute] at (axis cs:64,38.4) {38\,\%};
\addplot[only marks, forget plot, mark=*, mark size=1.6pt, fig_local, mark options={draw=sg_paper, line width=0.25pt}] coordinates {(0.547,34.87) (0.803,33.7) (1.321,36.74) (1.505,31.89) (2.005,37.79) (2.873,41.84) (3.764,35.99) (4.483,39.48) (5.328,42.45) (8.414,38.42) (8.454,36.97) (12.44,45.43) (15.88,37.94) (16.48,45.65) (27.3,41.63)};
\addplot[only marks, forget plot, mark=*, mark size=1.6pt, fig_local, mark options={fill=fig_local!35!sg_paper, line width=0.5pt}] coordinates {(41.92,51.98) (0.546,38) (51.25,42.19) (16.48,47.58)};
\addplot[only marks, forget plot, mark=*, mark size=1.7pt, fig_local, mark options={fill=sg_paper, line width=0.6pt}] coordinates {(41.92,21.33) (51.25,12.37)};
\node[sglabel, anchor=south west, font=\sffamily\scriptsize\bfseries, text=sg_body, inner sep=0pt] at (rel axis cs:0,1.045) {(c)\enspace two nodes on one LAN};
\end{axis}
\begin{axis}[sgaxis, scale only axis, name=shp3, at={(shp2.south east)}, xshift=0.047\textwidth, anchor=south west, width=0.133\textwidth, height=0.165\textwidth, xmode=log, minor tick style={draw=none}, xmin=0.36, xmax=64, ymin=0, ymax=72, xtick={0.5,2,8,32}, xticklabels={0.5,2,8,32}, ytick={0,20,40,60}, yticklabels={}, xlabel={weights (GB)}]
\draw[sg_mute, line width=0.4pt, densely dashed] (axis cs:0.36,3.76) -- (axis cs:64,3.76);
\node[sglabel, anchor=west, inner sep=1.5pt, text=sg_mute] at (axis cs:64,3.76) {3.8\,\%};
\addplot[only marks, forget plot, mark=square*, mark size=1.5pt, fig_remote, mark options={draw=sg_paper, line width=0.25pt}] coordinates {(0.547,1.265) (1.32,1.566) (1.506,1.548) (2.874,2.579) (3.765,2.576) (4.483,3.309) (5.327,3.761) (16.48,9.47)};
\addplot[only marks, forget plot, mark=square*, mark size=1.5pt, fig_remote, mark options={fill=fig_remote!35!sg_paper, line width=0.5pt}] coordinates {(41.92,18.06) (0.546,1.313) (51.26,16.45) (16.48,9.733)};
\addplot[only marks, forget plot, mark=triangle*, mark size=1.9pt, fig_remote, mark options={draw=sg_paper, line width=0.25pt}] coordinates {(0.547,1.289) (1.32,1.525) (2.874,2.671) (5.328,3.824) (16.48,9.501) (41.92,17.63) (51.25,16.16)};
\addplot[only marks, forget plot, mark=triangle*, mark size=1.9pt, fig_remote, mark options={fill=fig_remote!35!sg_paper, line width=0.5pt}] coordinates {(41.92,17.95) (0.547,1.303) (51.26,16.48) (16.48,9.81)};
\addplot[only marks, forget plot, mark=square*, mark size=1.6pt, fig_remote, mark options={fill=sg_paper, line width=0.6pt}] coordinates {(41.92,16.5) (51.25,10.87)};
\node[sglabel, anchor=south west, font=\sffamily\scriptsize\bfseries, text=sg_body, inner sep=0pt] at (rel axis cs:0,1.045) {(d)\enspace two sites, through the relay};
\end{axis}
\begin{axis}[sgaxis, scale only axis, at={(shp3.south east)}, xshift=0.090\textwidth, anchor=south west, width=0.133\textwidth, height=0.165\textwidth, xmode=log, minor tick style={draw=none}, xmin=0.36, xmax=64, ymin=0, ymax=125, xtick={0.5,2,8,32}, xticklabels={0.5,2,8,32}, ytick={0,50,100}, yticklabels={0,50,100}, ylabel={\% of that card's tokens per kWh}, xlabel={weights (GB)}]
\draw[sg_mute, line width=0.4pt] (axis cs:0.36,100) -- (axis cs:64,100);
\draw[sg_mute, line width=0.4pt, densely dashed] (axis cs:0.36,78.7) -- (axis cs:64,78.7);
\node[sglabel, anchor=west, inner sep=1.5pt, text=sg_mute] at (axis cs:64,78.7) {79\,\%};
\addplot[only marks, mark=diamond*, mark options={draw=sg_paper, line width=0.25pt}, mark size=2.6pt, fig_node, forget plot] coordinates {(0.547,111.7) (0.803,102.9) (1.506,88.71) (1.321,91.93) (2.005,87.05) (3.765,78.09) (2.874,88.02) (4.483,78.71) (8.413,74.71) (5.328,81.03) (8.454,76.98) (12.439,79.31)};
\addplot[only marks, mark=halfcircle*, mark options={draw=fig_node, line width=0.4pt, rotate=90}, mark size=2.3pt, fig_node, mark color=fig_node!30, forget plot] coordinates {(15.875,56.8) (16.477,73.93) (27.303,64.75) (41.922,63.63)};
\addplot[only marks, mark=*, mark options={draw=sg_paper, line width=0.25pt}, mark size=1.6pt, fig_local, forget plot] coordinates {(51.254,40.46)};
\node[sglabel, anchor=south west, font=\sffamily\scriptsize\bfseries, text=sg_body, inner sep=0pt] at (rel axis cs:0,1.045) {(e)\enspace a kWh, most frugal placement};
\end{axis}
\end{tikzpicture}

\vspace{3pt}
{\sffamily\scriptsize\color{sg_body}\mdmark[2.2pt]{diamond*}\,\,the \sgsub{SG1}{AMD}'s 32\,GB card\quad \mdmark[2.0pt]{x}\,\,the SG0.25's 10\,GB card\quad \mdmark[2.2pt]{+}\,\,the SG0.5's 16\,GB card\quad \twmark\,\,the \sgsub{SG2}{NVIDIA+AMD}: that node with both cards, 16 and 32\,GB\\[1pt]
\tikz[baseline=-0.62ex]\fill[fig_local] (0,0) circle[radius=1.7pt];\,\,the \sgsub{SG1}{AMD} and the SG0.25, on the LAN of site A\quad \tikz[baseline=-0.62ex]\fill[fig_remote] (-1.6pt,-1.6pt) rectangle (1.6pt,1.6pt);\,\,the \sgsub{SG1}{AMD} and the SG0.5 at site B, through the relay\quad \tikz[baseline=-0.62ex]\fill[fig_remote] (0,1.9pt) -- (-1.7pt,-1.1pt) -- (1.7pt,-1.1pt) -- cycle;\,\,the same with the SG0.25 on the LAN too\quad \tikz[baseline=-0.62ex]\draw[fig_local, fill=fig_local!35!sg_paper, line width=0.5pt] (0,0) circle[radius=1.6pt];\,\,lighter: the \sgsub{SG2}{NVIDIA+AMD} as main node\quad \plmark[2.2pt]{diamond*}{fill=sg_paper}\,\,hollow: part of the model on the processor\quad \tikz[baseline=-0.62ex]\draw[sg_mute, line width=0.4pt, densely dashed] (0,0) -- (9pt,0);\,\,the panel's median}
\caption{\textbf{What small cards give of a large one, model by model.} Each mark is a dense model in the model set in one placement of the small nodes, against the gigabytes of its weights: (a) to (d), its tokens/s of one request as a share of what one RTX~PRO~6000 Max-Q (96\,GB, in the \sg{7}) gives for the same model, held whole. (e)~The same for the tokens that a kWh buys at the wall, every node counted, with the small nodes' most frugal placement for each model; above 100\,\% the small nodes buy more.}\label{fig:large}
\end{figure*}

\emph{One request: a third to two thirds on one card, a third to a half joined on a LAN.} Over the \shFiles{} dense model files that ran on the small nodes and on the large card, a small card that holds a model whole gives \shOneLo{} to \shOneHi\,\% of the tokens/s of one 96\,GB card (median \shOneMed\,\%): the \sga's 32\,GB card \shAmdLo{} to \shAmdHi\,\%, and the \sg{0.25}'s 10\,GB card \shZebraLo{} to \shZebraHi\,\% with the small models that it holds (Figure~\ref{fig:large}a). Both cards of one node give \shTwoLo{} to \shTwoHi\,\% (median \shTwoMed\,\%) and hold the 70B, which neither holds alone (b). Two nodes on one LAN give \shLanLo{} to \shLanHi\,\% (median \shLanMed\,\%), and \shLanCpuLo{} to \shLanCpuHi\,\% when part of the model still falls to a processor (c). A mixture of experts reads a share of its weights a token, and a small card serves a much larger one: the \sg{1}'s 16\,GB card gives Qwen4-35B-A3B, of 35 billion parameters, \qfSoneTps{} tokens/s by itself, about half of one 96\,GB card's \qfOneTps{} (\appModels{}).

\emph{Across sites, the network path sets the speed, not the GPUs.} Through the relay a model that a small card holds gives \shRelayFitLo{} to \shRelayFitHi\,\% of the large card, since every token pays the round trip, and the two models of 40 to 50\,GB, \shRelayBigLo{} to \shRelayBigHi\,\% (d). On the direct path the same pair gives \shDirect\,\% with the 27B (Section~\ref{sec:direct}).

\emph{Per kWh the small nodes come closer.} At its node's plug, the card at its 300\,W limit and three cards waiting beside it, a kWh buys the large card \lgKwhLo{} to \lgKwhHi{} times the tokens of the small nodes' most frugal placement. Read from their side, the small nodes buy \shKwhLo{} to \shKwhHi\,\% of the large card's tokens (median \shKwhMed\,\%), and more than it for the \shKwhAhead{} files of the smallest model, the 0.8B at 4 and 8 bits (e).

\emph{Loaded, small cards add up to a large one.} As replicas the four cards of the three small nodes serve \rpAllMost{} tokens/s of the 9B: \shRepOverOne{} times one 96\,GB card (\lrOneNine) and \shRepOfFour\,\% of the large node's four (\lrFourNine; Table~\ref{tab:replicas}, Table~\ref{tab:largerep}). One 32\,GB card at its most gives \lrSmallTps{} tokens/s of the 27B, \shLoadOne\,\% of one large card, and a kWh buys it \shLoadKwh\,\% of the large card's tokens.

\emph{Per unit of capital the ratio of speeds decides.} Whether the large card is the better purchase depends on a price, and prices move; the measurements fix the ratio at which the answer changes. The \ccFiles{} models that both hold whole ran on the \sga's 32\,GB card and on one 96\,GB card: the large card is \ccLo{} to \ccHi{} times faster per request (median \ccMed). \emph{That ratio of speeds is the ratio of prices at which the two cards deliver the same tokens per second per unit of capital}: the small card is ahead while the large one costs more than \ccLo{} to \ccHi{} times as much. Energy moves the threshold up, a kWh buying the large card \ccKwhLo{} to \ccKwhHi{} times the tokens of one request, and the \ccNotHeld{} models that the small card does not hold run \ccOverLo{} to \ccOverHi{} times faster on the large one.

\subsection{What only a large card does}\label{sec:lanlarge}

\emph{It holds whole what small nodes must split.} One card holds each of the model set's \lgFiles{} files, seven models at up to four precisions, the 27B at 16 bits included: \lgSixteenTps{} tokens/s per request, where the small nodes' fastest placement, the \sgb{} and the \sg{0.25} on one LAN, gave \lgSixteenSmall. On the \sg{3} the 70B at 8 bits (\lgBigEightGb\,GB) runs whole on one card at \lgBigEightTps{} tokens/s, and at 16 bits (\lgBigSixteenGb\,GB) across its two at \lgBigSixteenTps.

\emph{One model per card is the frugal use; a second card is for a second copy.} The card's 300\,W are a ceiling on its mean draw. A model whole on one card runs at that limit, with its clock lowered. Split evenly between two cards, each works for its share of every token and waits for the other, at a higher clock: the token arrives a little sooner, and two cards draw. On the \sg{3} the 27B gives \gOne{} tokens/s on one card and \gTwo{} on two, while the node goes from \wallGOne{} to \wallGTwo\,W; on the \sg{7} a second card buys \csTwoLo{} to \csTwoHi\,\% more tokens/s per request, further cards nothing more, and a kWh buys \csKwhLessLo{} to \csKwhLessHi\,\% fewer tokens. So a model that fits one card is cheapest in energy on one card, and the node's other cards serve best as its replicas: every card as a replica gives within \lrAddsMax\,\% of as many times one card (the 27B: \lrOneTwentySeven{} tokens/s on one and \lrFourTwentySeven{} on four), \lrSplitLo{} to \lrSplitHi{} times the tokens/s of the same model divided across the cards at 4 to 64 requests in flight, and loaded a kWh buys \lrSatLo{} to \lrSatHi{} times the tokens of one request (Table~\ref{tab:largerep}).

\emph{Two large nodes join for what one cannot hold.} Split between one card of the \sg{7} and one of the \sg{3} over the LAN of site~A, a round trip of \tlRtt\,ms, the 27B gives \tlLan{} tokens/s per request, against \tlTwo{} with both cards in one node and \tlOne{} on one card in the same session: the join costs \tlJoinMs\,ms a token, \tlJoinPct\,\%, close to what Equation~\ref{eq:time} gives (\tlLanSaid{} tokens/s). A prompt of 200{,}000 tokens waits \lpLanBig{} for its first token against \lpCardBig{} on one card, and a kWh buys \tlKwhLan{} thousand tokens of one request against \tlKwhOne. Under a serving engine, which batches the requests in flight, the two nodes serve GLM-5.3~\cite{glm53}, \svGlmB{} billion parameters in NVFP4, a four-bit floating-point format (\svGlmGb\,GB), by stages on their six cards: \svGlmOne{} tokens/s per request, \svGlmLoad{} with \svGlmLoadN{} in flight at \svGlmWallLoad\,W, and the first token of a prompt of a million tokens in \svGlmFirstMillion{} (Tables~\ref{tab:models} and~\ref{tab:largerep}; \appModels{}). A model that the engine divides by tensors only stops at the network: Inkling-2-Mini, \svInkB{} billion (\svInkGb\,GB), gives \svInkOne{} tokens/s on one card and \svInkLan{} with a card in each node.

\newcommand{\wv}[2]{\textcolor{sg_ink}{\textbf{#1}}\if\relax\detokenize{#2}\relax\else\ \textcolor{sg_mute!70!sg_body}{#2}\fi}
\newcommand{\whA}{0.150\textwidth}\newcommand{\whB}{0.218\textwidth}\newcommand{\whC}{0.218\textwidth}\newcommand{\whD}{0.292\textwidth}
\newcommand{\whboth}[1]{\multicolumn{2}{>{\raggedright\arraybackslash}p{\dimexpr\whB+\whC+2\tabcolsep\relax}}{#1}}
\newcommand{\whd}{\,\textsuperscript{d}}
\begin{table*}[t]
\centering\sgtable\footnotesize
\caption{\textbf{Small nodes, a large node and data-centre accelerators, side by side.} We measured the first two columns on this pool with one engine, or under the serving engine where a cell says so, under the research question of the last column; we read tokens per kWh at each node's plug. The third comes from published figures for H100 and H200 systems, each figure with its own engine, precision and load; \textsuperscript{d}: derived from published figures.}\label{tab:when}
\begin{tabular}{@{}>{\raggedright\arraybackslash}p{\whA} >{\raggedright\arraybackslash}p{\whB} >{\raggedright\arraybackslash}p{\whC} >{\raggedright\arraybackslash}p{\whD} l@{}}
\toprule
\tabhead & \textbf{Small Micro-Nodes}\newline consumer cards, 10 to 32\,GB & \textbf{Large Micro-Node}\newline 96\,GB cards & \textbf{Data-centre accelerators}\newline H100 and H200, as published & RQ \\
\midrule
\multicolumn{5}{@{}l@{}}{\textbf{One request, in tokens per second}} \\[1pt]
27B at 4 bits & \wv{\amdOne}{the \sga's 32\,GB card}\newline \wv{\lgTwentySevenSmall}{the \sgb: that node with both cards, 16 and 32\,GB} & \wv{\lgTwentySevenTps}{one card of the \sg{7}} & \wv{268--281}{a 7B on one H100, this engine}\newline \wv{274--281}{the same on a card of the large node's family}~\cite{llamacpp15013} & 1, 6 \\
\tabalt 70B at 4 bits & \wv{\mdSevOne}{the \sga's card, \mdSevCpuGb\,GB left to its processor}\newline \wv{\lgSeventySmall}{the \sgb, every layer on a card} & \wv{\lgSeventyTps}{one card of the \sg{7}} & \wv{25.0}{one H100, this engine}~\cite{xiongjiedai2024llamacpp}\newline \wv{51.1}{one H200, 8 bits, its maker's engine}~\cite{nvidia2024llama33spec} & 1, 6 \\
27B at 16 bits & \wv{\lgSixteenSmall}{the \sgb{} and the \sg{0.25}, on their LAN}\newline \wv{\mdSixAll}{the \sga, the \sg{0.25} and the \sg{0.5}, through the relay} & \wv{\lgSixteenTps}{one card of the \sg{7}} & \wv{42.7}{each of eight at once, one H100}~\cite{mlenergy2026data}\whd & 1, 6 \\
\tabalt A model that one card holds, split by layers between the two sites & \wv{\mdWanLo--\mdWanHi}{the \sga{} and the \sg{0.5}, through the relay: a round trip of \rttWan\,ms a token; its cap takes no part}\newline \wv{\dpOptTps}{the 27B at 4 bits, the same pair on the direct path} & no split needed & no split needed: 80 to 141\,GB a card~\cite{nvidia2026h100,nvidia2026h200} & 1, 2 \\
\specialrule{0.3pt}{1.5pt}{1.5pt}
\multicolumn{5}{@{}l@{}}{\textbf{Loaded, in tokens per second over all the requests in flight}} \\[1pt]
27B, one card at its most & \wv{\lrSmallTps}{the \sga's 32\,GB card} & \wv{\lrOneTwentySeven}{one card}\newline \wv{\lrFourTwentySeven}{four cards}\newline \wv{\egBigVLoad}{at 16 bits, serving engine, 32 at once} & \wv{1{,}088}{another 27B at 16 bits, that engine, 32 at once, one H100}~\cite{mlenergy2026data} & 3, 6 \\
\tabalt 9B, a replica on every card & \wv{\rpAllMost}{four cards of 10 to 32\,GB on the three small nodes} & \wv{\lrFourNine}{four cards} & \wv{5{,}777}{an 8B at 8 bits, one H100}\newline \wv{66{,}037}{the same on eight H200}~\cite{mlcommons2025v51} & 3, 6 \\
70B at its most & \wv{\twSevTps}{one request, the \sgb} & \wv{\lrFourSeventy}{four cards} & \wv{31{,}307}{at 8 bits, eight H100}\newline \wv{34{,}988}{eight H200; each request at about 7}~\cite{mlcommons2025v50} & 6 \\
\specialrule{0.3pt}{1.5pt}{1.5pt}
\multicolumn{5}{@{}l@{}}{\textbf{Energy}} \\[1pt]
Million tokens per kWh, at its most & \wv{\lrSmallKwhMost}{the 27B, the \sga's 32\,GB card} & \wv{\lrFourKwhMost}{the 27B, four cards}\newline \wv{\lrFourSeventyKwhMost}{the 70B, four cards}\newline \wv{\egBigVKwh}{the 27B at 16 bits, serving engine, one card, 32 at once} & \wv{13.1}{a 70B at 8 bits, plug of eight H100}~\cite{mlcommons2025v50}\whd\newline \wv{6.9}{a 27B at 16 bits, one H100, 32 at once, the cards' own counters}\newline \wv{12.4}{the same on two}~\cite{mlenergy2026data}\whd & 3, 6 \\
\tabalt Watts per catalogue PFLOPS, busy & \wv{\flWpfSmallLo--\flWpfSmallHi}{} & \wv{\flWpfBigLo--\flWpfBigHi}{} & \wv{185}{serving, plug of eight H100}~\cite{mlcommons2025v50}\whd\newline \wv{250}{training}~\cite{latif2024empirical}\whd & 4 \\
Watts at the meter per watt at the accelerators, at work & \wv{\flOverSmallLo--\flOverSmallHi}{plug over the cards' counters} & \wv{\flOverBigLo--\flOverBigHi}{} & \wv{1.43}{at the machines}\whd\newline \wv{1.72}{with idle machines and cooling}~\cite{elsworth2025google}\newline \wv{1.21}{the facility's own factor (PUE) above 10\,MW}\newline \wv{1.63}{from 100 to 500\,kW}~\cite{ec2025datacentres} & 4 \\
\tabalt Heat & \whboth{released indoors, on \wv{\solHeatPct\,\%}{of the year's days at or below 15\,\textdegree C}} & \wv{about 2\,\%}{reused}~\cite{ec2025datacentres} & 4 \\
Renewable supply & \whboth{the site's own array: \wv{\pvmDirectPct\,\%}{of the site's draw directly in its first \pvmDays{} metered days, in November}; over a year a model of it gives \wv{\eqArrayOver{} times}{what the nodes draw}} & the grid's mix: \wv{nearly half}{renewable in the Union in 2025}~\cite{ember2026review} & 4 \\
\specialrule{0.3pt}{1.5pt}{1.5pt}
\multicolumn{5}{@{}l@{}}{\textbf{Where the data is}} \\[1pt]
A model that the node holds whole & \whboth{inside the node: a host's own work stays in its building, and a tenant's is with the host and the platform} & with the operator; enclaves supported on data-centre accelerators~\cite{nvidia2026confidential} & 7 \\
\tabalt A workload served as replicas & divided among hosts: no node served more than \wv{\dvNodeTwoHi\,\%}{of the tokens} and one of two hosts \wv{\dvSiteALo--\dvSiteAHi\,\%}{}; with each session pinned to its replica, the other site read \wv{\agPinRemote{} of \agSessions}{sessions} & one node & all before one operator & 7 \\
\specialrule{0.3pt}{1.5pt}{1.5pt}
\multicolumn{5}{@{}l@{}}{\textbf{What it takes}} \\[1pt]
Supply & \whboth{an existing low-voltage one: six nodes and ten GPUs drew at most \wv{\flSiteMax\,W}{together}} & a grid connection, with \wv{seven to ten years}{of wait in Europe's main hubs}~\cite{ember2025grids} & 8 \\
\tabalt Time to capacity & \whboth{\wv{\ttcHoursLo--\ttcHoursHi\,hours}{from boot to offer}; \wv{\ttcBoughtLo{} and \ttcBoughtHi\,days}{from the start of procurement}} & \wv{about four years}{to build}~\cite{ember2025grids} & 8 \\
Power given back on request & \whboth{\wv{a fifth}{of a node's draw for a twentieth of its speed, in about two seconds, on the \sgn}} & \wv{a quarter}{for three hours, on 256 GPUs}~\cite{colangelo2025grid} & 4 \\
\bottomrule
\end{tabular}
\end{table*}

\begin{answer}{6}
Per request small cards give a third to two thirds of a large one: one card that holds the model, \shOneLo{} to \shOneHi\,\% of a 96\,GB card's tokens/s; both cards of a node, \shTwoLo{} to \shTwoHi\,\%; two nodes on a LAN, \shLanLo{} to \shLanHi\,\%. Across sites the relay's round trip leaves \shRelayFitLo{} to \shRelayFitHi\,\%, and the direct path \shDirect\,\%. A kWh buys the small nodes \shKwhLo{} to \shKwhHi\,\% of the large card's tokens with one request, read at its node's plug with three cards waiting, and \shLoadKwh\,\% loaded; four small cards as replicas serve \shRepOverOne{} times one large card. Per unit of capital a 32\,GB card is ahead while the large one costs more than \ccLo{} to \ccHi{} times as much, for models it holds. What only the large card does is hold: every model in the model set whole, and with its node's other cards a model of \svGlmB{} billion parameters, at \svGlmOne{} tokens/s per request. The Micro-Node that stands beside concentrated hardware is the one with large cards; small ones join it as replicas.
\end{answer}

\Needspace{8\baselineskip}
\section{RQ7: Data Privacy: Who Reads What?}\label{sec:privacy}
Who reads what a pool computes depends on where the model sits. This section follows the data through each placement: where it travels, and how a workload divides among hosts.

\subsection{Whose hands the data is in}\label{sec:custody}

\emph{One node computes a model held whole.} A host that runs its own work on its own node, in its own building, sends its data nowhere: that is the sense in which a Micro-Node is private. In addition, we analyse here the hosted case, in which the platform administers every node remotely and a node runs the work of external tenants: a tenant trusts the host and the platform, as it would the operator of any hosted service. The maker of the fleet's cards supports confidential computing, which keeps a workload's memory from the administrator of its machine, on its data-centre accelerators and on the server edition of the workstation card~\cite{nvidia2026confidential}; on this fleet's cards, privacy comes from where the data goes.

\subsection{Replicas divide a workload among hosts}\label{sec:division}

Served as replicas, each request goes whole to one node, so over a workload a host reads its share. In the runs of Section~\ref{sec:replicas}, between nodes over the pilot's encrypted network, the client did the routing and alone held every request. Over the \dvCells{} cells in which the four replicas worked, no card served more than \dvCardMax\,\% of the tokens: the node with two cards served \dvNodeTwoLo{} to \dvNodeTwoHi\,\%, each of the others \dvNodeOneLo{} to \dvNodeOneHi\,\%, and the node at the other site \dvSiteBLo{} to \dvSiteBHi\,\%. Of the pool's two hosts, one held \dvSiteALo{} to \dvSiteAHi\,\% and the other the rest: the division is as fine as the hosts are many.

\textbf{This is privacy by partition, proposed two decades ago for outsourced databases}, where the owner splits data so that what any one server holds does not breach it~\cite{aggarwal2005two}. Its arithmetic is plain. Let each of $n$ hosts be breached, compelled or curious with probability $p$. The share of a workload that is exposed is on average the same $p$ as with one operator, but all of it is exposed with probability $p^{n}$ in place of $p$; a single failure exposes at most the largest share, and some share with probability $1-(1-p)^{n}$. It holds on three conditions: the router, which sees everything, is the client or a party that it trusts; the hosts keep what they read to themselves; and each session stays on its replica.

\emph{Sessions divide only if they stay put.} An agent's session resends its conversation at every turn, so the replica that serves a late turn reads the session up to it. We ran \agSessions{} sessions of \agTurns{} turns on the four replicas of Section~\ref{sec:replicas}. Routed per request, as there, the node at the other site served \agLlReqLo{} to \agLlReqHi\,\% of the requests and read on average \agLlReadLo{} to \agLlReadHi\,\% of every session. When we pinned a session to its replica, only that replica read it: the node at the other site read \agPinRemote{} of the \agSessions{} sessions and no token of the others, and no card more than \agPinCardMax. Pinning is also the faster routing, since a replica that keeps a session keeps its prompt cache: the servers evaluated \agEvalTimes{} times fewer prompt tokens, a later turn's first token came in \agFirstPinLo{} to \agFirstPinHi\,ms where it had taken \agFirstLlLo{} to \agFirstLlHi, and the run gave up to \agTpsGainHi\,\% more tokens/s.

\subsection{One request across hosts: by layers, and by tokens}\label{sec:shows}

A model split by layers hands each lending node the activations of every token of the prompt and of every token generated, about \kbPrompt\,kB per prompt token on the wire. Between the pilot's containers they travel encrypted, so the relay forwards what it cannot read (Section~\ref{sec:overlay}); inside the lending node they are numbers in memory from which a prompt can be rebuilt: Petals gives it as a limitation that peers serving the first layers can recover the input tokens~\cite{borzunov2023petals}, and later attacks rebuilt prompts from the activations of deeper layers, with 88\,\% of the tokens right in one study and a prompt of 4{,}112 tokens nearly whole in another~\cite{qu2025prompt,dong2025depth}. A split by layers therefore belongs inside a site, where every stage is in the same hands and where it also costs least (\rqn{1}).

Others have published dividing one request so that no host can rebuild it as \emph{sharding by tokens}~\cite{thomas2025cascade}: the positions of a prompt are dealt among several holders, and separate parties compute the attention between each pair of shards, so that a party receives two shards at most. We wrote that pass for the pool and ran it across its sites with a 1.5B model (Figure~\ref{fig:shard}). \emph{It works}: in every configuration it generated the tokens of the whole model, and with three hosts, the third site simulated, each receives \tsShareLo{} to \tsShareHi\,\% of the prompt's positions and none receives all (with two, each receives every position). \emph{Its cost is the path's}, a round trip per layer where a split by layers pays one per token: \tsLanMs\,ms per token between two nodes of one LAN, \tsLanOverWhole{} times the model whole (\tsWholeMs\,ms; \tsLayersLanMs{} split by layers), and \tsSitesTwoS\,s through the relay, \tsLayers{} round trips of \rttWan\,ms. \emph{What speeds it up is a shorter trip}: at the \dpRtt\,ms of the direct path, emulated on the LAN pair, a token takes \tsOptMs\,ms, \tsOptOver{} times less, about what a split by layers takes through the relay (\tsLayersSitesMs\,ms).

\begin{figure}[t]
\centering
\begin{tikzpicture}[x=1cm, y=1cm, font=\sffamily\scriptsize, line cap=butt]
\node[anchor=west, inner sep=0pt, text=sg_body, align=left] at (0.00,0.99) {\textbf{Bar}: of the prompt's positions, the share that reaches the host that receives the most.};
\node[anchor=west, inner sep=0pt, text=sg_body, align=left] at (0.00,0.74) {\textbf{100\,\%}: one host receives the whole prompt. \textcolor{fig_remote}{\textbf{Less}}: no host can read it all.};
\node[anchor=west, inner sep=0pt, text=sg_mute] at (0.00,0.40) {one request, served\ldots};
\node[anchor=west, inner sep=0pt, text=sg_mute] at (3.12,0.40) {largest share};
\node[anchor=east, inner sep=0pt, text=sg_mute] at (6.25,0.40) {ms/token};
\node[anchor=east, inner sep=0pt, text=sg_mute] at (7.30,0.40) {tokens/s};
\node[anchor=east, inner sep=0pt, text=sg_mute] at (8.30,0.40) {first, s};
\draw[sg_line2, line width=0.4pt] (0.00,0.22) -- (8.30,0.22);
\node[anchor=west, inner sep=0pt, text=sg_ink] at (0.00,0.00) {\textbf{whole, one card}};
\fill[fig_node] (3.12,-0.115) rectangle (4.370,0.115);
\node[anchor=west, inner sep=0pt, text=sg_ink] at (4.460,0.00) {\textbf{100}\,\%};
\node[anchor=east, inner sep=0pt, text=sg_body] at (6.25,0.00) {12.1};
\node[anchor=east, inner sep=0pt, text=sg_body] at (7.30,0.00) {82.6};
\node[anchor=east, inner sep=0pt, text=sg_body] at (8.30,0.00) {0.06};
\node[anchor=west, inner sep=0pt, text=sg_ink] at (0.00,-0.40) {\textbf{by layers, two sites}};
\fill[fig_node] (3.12,-0.515) rectangle (4.370,-0.285);
\node[anchor=west, inner sep=0pt, text=sg_ink] at (4.460,-0.40) {\textbf{100}\,\%};
\node[anchor=east, inner sep=0pt, text=sg_body] at (6.25,-0.40) {134};
\node[anchor=east, inner sep=0pt, text=sg_body] at (7.30,-0.40) {7.5};
\node[anchor=east, inner sep=0pt, text=sg_body] at (8.30,-0.40) {0.28};
\node[anchor=west, inner sep=0pt, text=sg_ink] at (0.00,-0.80) {\textbf{by tokens, one card}};
\fill[fig_node] (3.12,-0.915) rectangle (4.370,-0.685);
\node[anchor=west, inner sep=0pt, text=sg_ink] at (4.460,-0.80) {\textbf{100}\,\%};
\node[anchor=east, inner sep=0pt, text=sg_body] at (6.25,-0.80) {23.1};
\node[anchor=east, inner sep=0pt, text=sg_body] at (7.30,-0.80) {43.2};
\node[anchor=east, inner sep=0pt, text=sg_body] at (8.30,-0.80) {0.11};
\node[anchor=west, inner sep=0pt, text=sg_ink] at (0.00,-1.20) {\textbf{by tokens, one LAN}};
\fill[fig_node] (3.12,-1.315) rectangle (4.370,-1.085);
\node[anchor=west, inner sep=0pt, text=sg_ink] at (4.460,-1.20) {\textbf{100}\,\%};
\node[anchor=east, inner sep=0pt, text=sg_body] at (6.25,-1.20) {44.1};
\node[anchor=east, inner sep=0pt, text=sg_body] at (7.30,-1.20) {22.6};
\node[anchor=east, inner sep=0pt, text=sg_body] at (8.30,-1.20) {0.95};
\node[anchor=west, inner sep=0pt, text=sg_ink] at (0.00,-1.60) {\textbf{by tokens, two sites$^{\ast}$}};
\fill[fig_node] (3.12,-1.715) rectangle (4.370,-1.485);
\node[anchor=west, inner sep=0pt, text=sg_ink] at (4.460,-1.60) {\textbf{100}\,\%};
\node[anchor=east, inner sep=0pt, text=sg_body] at (6.25,-1.60) {166};
\node[anchor=east, inner sep=0pt, text=sg_body] at (7.30,-1.60) {6.0};
\node[anchor=east, inner sep=0pt, text=sg_body] at (8.30,-1.60) {1.1};
\node[anchor=west, inner sep=0pt, text=sg_ink] at (0.00,-2.00) {\textbf{by tokens, two sites}};
\fill[fig_node] (3.12,-2.115) rectangle (4.370,-1.885);
\node[anchor=west, inner sep=0pt, text=sg_ink] at (4.460,-2.00) {\textbf{100}\,\%};
\node[anchor=east, inner sep=0pt, text=sg_body] at (6.25,-2.00) {3{,}230};
\node[anchor=east, inner sep=0pt, text=sg_body] at (7.30,-2.00) {0.31};
\node[anchor=east, inner sep=0pt, text=sg_body] at (8.30,-2.00) {8.3};
\node[anchor=west, inner sep=0pt, text=sg_ink] at (0.00,-2.40) {\textbf{by tokens, three sites$^{\dagger}$}};
\fill[fig_remote] (3.12,-2.515) rectangle (3.960,-2.285);
\node[anchor=west, inner sep=0pt, text=sg_ink] at (4.050,-2.40) {\textbf{67}\,\%};
\node[anchor=east, inner sep=0pt, text=sg_body] at (6.25,-2.40) {3{,}090};
\node[anchor=east, inner sep=0pt, text=sg_body] at (7.30,-2.40) {0.32};
\node[anchor=east, inner sep=0pt, text=sg_body] at (8.30,-2.40) {11.7};
\end{tikzpicture}
\caption{\textbf{One request divided among hosts: what each receives, and what it costs.} Qwen2.5-1.5B-Instruct, a 1.5B model of \tsLayers{} layers, and a prompt of \tsPrompt{} tokens: the most that any one host receives of the prompt's positions, the time between two generated tokens, tokens/s and the wait for the first token. Every row generated the whole model's \tsTokens{} tokens. \emph{By tokens}: our pass after~\cite{thomas2025cascade}. $^{\ast}$The LAN pair with the direct path's round trip emulated. $^{\dagger}$The third site simulated.}\label{fig:shard}
\end{figure}

\begin{answer}{7}
Each placement settles who receives the data. One node computes a model held whole, and a host's own work stays in its building. Replicas divide a workload among hosts: no card served more than \dvCardMax\,\% of its tokens, no node more than \dvNodeTwoHi\,\% and, of the two hosts, one \dvSiteALo{} to \dvSiteAHi\,\%, with only the client holding it all. For an agent's sessions the division holds when each session stays on its replica, which is also the faster routing: the node at the other site then read \agPinRemote{} of \agSessions{} sessions, where routed per request it read half of every one. One request sharded by tokens across three sites kept every host at two thirds of the prompt and generated the whole model's tokens, at a round trip per layer.
\end{answer}

\Needspace{8\baselineskip}
\section{RQ8: Wealth-Spreading: What Does a Node Return, and to Whom?}\label{sec:wealth}
Wealth-spreading is the aim in this paper's title: that what compute returns reaches whoever houses it. We measure three things about it on this pool: what it takes to house a node, what a kWh returns when a rented node draws it, and whom that return reaches. We take three more from what others publish: where the revenue of a large data centre goes, what such a centre leaves where it stands, and how a Micro-Node compares (Sections~\ref{sec:dcrevenue} to~\ref{sec:mnvsdc}).

\subsection{What it takes to house a node}\label{sec:capacity}

A node needs only a power socket and an internet connection. The fleet's own record dates the rest: the quickest machine was on offer to tenants \ttcMinLo{} to \ttcMinHi\,minutes after it first answered remote login, and the quicker of the two nodes bought for the fleet, \ttcBoughtLo\,days after its purchase began. One node was later carried to site~B and put back in service by its host alone, with a phone application, in \ttcHostPassMin\,minutes. Summed hour by hour over \flSiteHours{} hours, the nodes that reported at site~A drew \flSiteMean\,W on average (\flSixMean\,W while all six were there) and at most \flSiteMax\,W, with the six nodes and their ten GPUs there: within one small low-voltage supply, of the kind that Spanish rules exempt, up to 100\,kW on urbanised land, from access and connection permits~\cite{boe2020rd1183,boe2013rd1048}.

\begin{figure*}[t]
\centering
\begin{tikzpicture}[x=1cm, y=1cm, font=\sffamily\scriptsize]
\node[anchor=west, inner sep=0pt, text=sg_body, font=\sffamily\scriptsize\bfseries] at (1.150,0.620) {(a)\enspace an hour on offer, \texteuro/h};
\node[anchor=west, inner sep=0pt, text=sg_body, font=\sffamily\scriptsize\bfseries] at (7.050,0.620) {(b)\enspace a kWh at the plug, \texteuro/kWh};
\node[anchor=west, inner sep=0pt, text=sg_body, font=\sffamily\scriptsize\bfseries] at (13.150,0.620) {(c)\enspace of a busy node's draw at the plug};
\path[draw=sg_mute, line width=0.6pt, fill=sg_paper] (1.250,0.320) circle[radius=0.055];
\node[anchor=west, inner sep=0pt, text=sg_body] at (1.390,0.320) {its electricity, as surplus};
\fill[fig_node] (3.750,0.320) circle[radius=0.06];
\node[anchor=west, inner sep=0pt, text=sg_body] at (3.890,0.320) {credited by the marketplace};
\path[draw=sg_mute, line width=0.6pt, fill=sg_paper] (7.150,0.320) circle[radius=0.055];
\node[anchor=west, inner sep=0pt, text=sg_body] at (7.290,0.320) {fed to the grid, 0.04\,\texteuro};
\fill[fig_node] (9.650,0.320) circle[radius=0.06];
\node[anchor=west, inner sep=0pt, text=sg_body] at (9.790,0.320) {drawn by the node};
\fill[fig_node] (13.250,0.250) rectangle (13.510,0.390);
\node[anchor=west, inner sep=0pt, text=sg_body] at (13.570,0.320) {its GPUs};
\fill[fig_node!28!white] (14.700,0.250) rectangle (14.960,0.390);
\node[anchor=west, inner sep=0pt, text=sg_body] at (15.020,0.320) {the rest of the node};
\draw[sg_line, line width=0.3pt] (1.672,0.090) -- (1.672,-1.750);
\node[anchor=north, inner sep=1.5pt, text=sg_mute] at (1.672,-1.750) {0.01};
\draw[sg_line, line width=0.3pt] (2.732,0.090) -- (2.732,-1.750);
\node[anchor=north, inner sep=1.5pt, text=sg_mute] at (2.732,-1.750) {0.1};
\draw[sg_line, line width=0.3pt] (3.792,0.090) -- (3.792,-1.750);
\node[anchor=north, inner sep=1.5pt, text=sg_mute] at (3.792,-1.750) {1};
\node[anchor=north west, inner sep=1.5pt, text=sg_mute] at (4.850,-1.750) {\texteuro/h};
\draw[sg_line, line width=0.3pt] (7.478,0.090) -- (7.478,-1.750);
\node[anchor=north, inner sep=1.5pt, text=sg_mute] at (7.478,-1.750) {0.04};
\draw[sg_line, line width=0.3pt] (7.912,0.090) -- (7.912,-1.750);
\node[anchor=north, inner sep=1.5pt, text=sg_mute] at (7.912,-1.750) {0.1};
\draw[sg_line, line width=0.3pt] (9.001,0.090) -- (9.001,-1.750);
\node[anchor=north, inner sep=1.5pt, text=sg_mute] at (9.001,-1.750) {1};
\draw[sg_line, line width=0.3pt] (10.091,0.090) -- (10.091,-1.750);
\node[anchor=north, inner sep=1.5pt, text=sg_mute] at (10.091,-1.750) {10};
\node[anchor=north west, inner sep=1.5pt, text=sg_mute] at (10.350,-1.750) {\texteuro/kWh};
\draw[sg_line, line width=0.3pt] (13.250,0.090) -- (13.250,-1.750);
\node[anchor=north, inner sep=1.5pt, text=sg_mute] at (13.250,-1.750) {0};
\draw[sg_line, line width=0.3pt] (14.750,0.090) -- (14.750,-1.750);
\node[anchor=north, inner sep=1.5pt, text=sg_mute] at (14.750,-1.750) {50};
\draw[sg_line, line width=0.3pt] (16.250,0.090) -- (16.250,-1.750);
\node[anchor=north, inner sep=1.5pt, text=sg_mute] at (16.250,-1.750) {100\,\%};
\node[anchor=west, inner sep=0pt, text=sg_ink] at (0.000,-0.050) {SG0.25};
\draw[sg_mute, line width=0.6pt] (1.791,-0.050) -- (2.683,-0.050);
\path[draw=sg_mute, line width=0.6pt, fill=sg_paper] (1.791,-0.050) circle[radius=0.055];
\fill[fig_node] (2.683,-0.050) circle[radius=0.06];
\node[anchor=west, inner sep=0pt, text=sg_ink] at (2.803,-0.050) {0.09\,\texteuro/h};
\draw[sg_mute, line width=0.6pt] (7.478,-0.050) -- (8.395,-0.050);
\path[draw=sg_mute, line width=0.6pt, fill=sg_paper] (7.478,-0.050) circle[radius=0.055];
\fill[fig_node] (8.395,-0.050) circle[radius=0.06];
\node[anchor=west, inner sep=0pt, text=sg_ink] at (8.515,-0.050) {0.28\,\texteuro/kWh};
\node[anchor=east, inner sep=0pt, text=sg_mute] at (12.000,-0.050) {$\times$7};
\fill[fig_node] (13.250,-0.135) rectangle (15.113,0.035);
\fill[fig_node!28!white] (15.133,-0.135) rectangle (16.250,0.035);
\node[anchor=west, inner sep=0pt, text=sg_ink] at (16.350,-0.050) {62\,\%};
\node[anchor=west, inner sep=0pt, text=sg_ink] at (0.000,-0.350) {SG0.5};
\draw[sg_mute, line width=0.6pt] (1.431,-0.350) -- (2.605,-0.350);
\path[draw=sg_mute, line width=0.6pt, fill=sg_paper] (1.431,-0.350) circle[radius=0.055];
\fill[fig_node] (2.605,-0.350) circle[radius=0.06];
\node[anchor=west, inner sep=0pt, text=sg_ink] at (2.725,-0.350) {0.08\,\texteuro/h};
\draw[sg_mute, line width=0.6pt] (7.478,-0.350) -- (8.684,-0.350);
\path[draw=sg_mute, line width=0.6pt, fill=sg_paper] (7.478,-0.350) circle[radius=0.055];
\fill[fig_node] (8.684,-0.350) circle[radius=0.06];
\node[anchor=west, inner sep=0pt, text=sg_ink] at (8.804,-0.350) {0.51\,\texteuro/kWh};
\node[anchor=east, inner sep=0pt, text=sg_mute] at (12.000,-0.350) {$\times$13};
\fill[fig_node] (13.250,-0.435) rectangle (15.356,-0.265);
\fill[fig_node!28!white] (15.376,-0.435) rectangle (16.250,-0.265);
\node[anchor=west, inner sep=0pt, text=sg_ink] at (16.350,-0.350) {70\,\%};
\node[anchor=west, inner sep=0pt, text=sg_ink] at (0.000,-0.650) {SG1};
\draw[sg_mute, line width=0.6pt] (1.776,-0.650) -- (2.998,-0.650);
\path[draw=sg_mute, line width=0.6pt, fill=sg_paper] (1.776,-0.650) circle[radius=0.055];
\fill[fig_node] (2.998,-0.650) circle[radius=0.06];
\node[anchor=west, inner sep=0pt, text=sg_ink] at (3.118,-0.650) {0.18\,\texteuro/h};
\draw[sg_mute, line width=0.6pt] (7.478,-0.650) -- (8.734,-0.650);
\path[draw=sg_mute, line width=0.6pt, fill=sg_paper] (7.478,-0.650) circle[radius=0.055];
\fill[fig_node] (8.734,-0.650) circle[radius=0.06];
\node[anchor=west, inner sep=0pt, text=sg_ink] at (8.854,-0.650) {0.57\,\texteuro/kWh};
\node[anchor=east, inner sep=0pt, text=sg_mute] at (12.000,-0.650) {$\times$14};
\fill[fig_node] (13.250,-0.735) rectangle (14.777,-0.565);
\fill[fig_node!28!white] (14.797,-0.735) rectangle (16.250,-0.565);
\node[anchor=west, inner sep=0pt, text=sg_ink] at (16.350,-0.650) {51\,\%};
\node[anchor=west, inner sep=0pt, text=sg_ink] at (0.000,-0.950) {SG2};
\draw[sg_mute, line width=0.6pt] (1.651,-0.950) -- (3.592,-0.950);
\path[draw=sg_mute, line width=0.6pt, fill=sg_paper] (1.651,-0.950) circle[radius=0.055];
\fill[fig_node] (3.592,-0.950) circle[radius=0.06];
\node[anchor=west, inner sep=0pt, text=sg_ink] at (3.712,-0.950) {0.65\,\texteuro/h};
\draw[sg_mute, line width=0.6pt] (7.478,-0.950) -- (9.473,-0.950);
\path[draw=sg_mute, line width=0.6pt, fill=sg_paper] (7.478,-0.950) circle[radius=0.055];
\fill[fig_node] (9.473,-0.950) circle[radius=0.06];
\node[anchor=west, inner sep=0pt, text=sg_ink] at (9.593,-0.950) {2.7\,\texteuro/kWh};
\node[anchor=east, inner sep=0pt, text=sg_mute] at (12.000,-0.950) {$\times$68};
\fill[fig_node] (13.250,-1.035) rectangle (15.476,-0.865);
\fill[fig_node!28!white] (15.496,-1.035) rectangle (16.250,-0.865);
\node[anchor=west, inner sep=0pt, text=sg_ink] at (16.350,-0.950) {74\,\%};
\node[anchor=west, inner sep=0pt, text=sg_ink] at (0.000,-1.250) {SG3};
\draw[sg_mute, line width=0.6pt] (1.747,-1.250) -- (4.253,-1.250);
\path[draw=sg_mute, line width=0.6pt, fill=sg_paper] (1.747,-1.250) circle[radius=0.055];
\fill[fig_node] (4.253,-1.250) circle[radius=0.06];
\node[anchor=west, inner sep=0pt, text=sg_ink] at (4.373,-1.250) {2.72\,\texteuro/h};
\draw[sg_mute, line width=0.6pt] (7.478,-1.250) -- (10.053,-1.250);
\path[draw=sg_mute, line width=0.6pt, fill=sg_paper] (7.478,-1.250) circle[radius=0.055];
\fill[fig_node] (10.053,-1.250) circle[radius=0.06];
\node[anchor=west, inner sep=0pt, text=sg_ink] at (10.173,-1.250) {9.2\,\texteuro/kWh};
\node[anchor=east, inner sep=0pt, text=sg_mute] at (12.000,-1.250) {$\times$230};
\fill[fig_node] (13.250,-1.335) rectangle (15.440,-1.165);
\fill[fig_node!28!white] (15.460,-1.335) rectangle (16.250,-1.165);
\node[anchor=west, inner sep=0pt, text=sg_ink] at (16.350,-1.250) {73\,\%};
\node[anchor=west, inner sep=0pt, text=sg_ink] at (0.000,-1.550) {SG7};
\draw[sg_mute, line width=0.6pt] (2.119,-1.550) -- (4.543,-1.550);
\path[draw=sg_mute, line width=0.6pt, fill=sg_paper] (2.119,-1.550) circle[radius=0.055];
\fill[fig_node] (4.543,-1.550) circle[radius=0.06];
\node[anchor=west, inner sep=0pt, text=sg_ink] at (4.663,-1.550) {5.10\,\texteuro/h};
\draw[sg_mute, line width=0.6pt] (7.478,-1.550) -- (9.969,-1.550);
\path[draw=sg_mute, line width=0.6pt, fill=sg_paper] (7.478,-1.550) circle[radius=0.055];
\fill[fig_node] (9.969,-1.550) circle[radius=0.06];
\node[anchor=west, inner sep=0pt, text=sg_ink] at (10.089,-1.550) {7.7\,\texteuro/kWh};
\node[anchor=east, inner sep=0pt, text=sg_mute] at (12.000,-1.550) {$\times$190};
\fill[fig_node] (13.250,-1.635) rectangle (14.978,-1.465);
\fill[fig_node!28!white] (14.998,-1.635) rectangle (16.250,-1.465);
\node[anchor=west, inner sep=0pt, text=sg_ink] at (16.350,-1.550) {58\,\%};
\end{tikzpicture}
\caption{\textbf{What a Micro-Node returned, per hour and per kWh.} Each class over the days of Table~\ref{tab:kwh}, hardware not counted. (a)~What the marketplace credited for an hour on offer, beside what the same electricity would earn as surplus. (b)~The same per kWh that its plug counted, beside the \krCredit\,\texteuro{} of a kWh fed to the grid: the multiple is that of (a). (c)~Of the watts that a busy node draws at its plug, the part that its GPUs draw: the kWh of (b) counts the rest as well, and the idle hours.}\label{fig:return}
\end{figure*}

\subsection{What a kWh returned, and to whom}\label{sec:kwh}\label{sec:reach}

\begin{table}[t]
\centering\sgtable\footnotesize\setlength{\tabcolsep}{3.6pt}
\caption{\textbf{What a kWh returned.} For each node, what the marketplace credited for it over whole days of its metered plug, between 16~August and 13~November 2026, in euros at the reference rate of those days~\cite{ecb2026eurofxref}, over the kWh that its plug counted in them, idle hours included, hence a little under the days and kWh of Table~\ref{tab:wall}; hardware not counted. \emph{W per PFLOPS}: the node's mean draw over its catalogue figure. \emph{Credit}: 0.04\,\texteuro{} for a kWh of surplus fed to the grid.}\label{tab:kwh}
\begin{tabularx}{\linewidth}{@{}Y r r r r r r@{}}
\toprule
\tabhead & & & W per & \texteuro{} per & times the & \texteuro{} per \\
\tabhead Class & Days & kWh & PFLOPS & kWh & credit & PFLOPS\,$\cdot$\,h \\
\midrule
SG0.25 & 56 & 435 & 1{,}348 & 0.28 & 7 & 0.38 \\
\tabalt SG0.5 & 83 & 295 & 390 & 0.51 & 13 & 0.20 \\
SG1 & 62 & 467 & 373 & 0.57 & 14 & 0.21 \\
\tabalt SG2 & 70 & 401 & 139 & 2.7 & 68 & 0.38 \\
SG3 & 45 & 318 & 86 & 9.2 & 230 & 0.79 \\
\tabalt SG7 & 78 & 1{,}235 & 96 & 7.7 & 190 & 0.74 \\
\midrule
The six nodes & & 3{,}151 & & 4.5 & 112 & \\
\bottomrule
\end{tabularx}
\end{table}

A site with photovoltaics has two ordinary uses for a kWh that it does not consume at once. One is to feed it to the grid. Spanish low-voltage self-consumers did so with about 40\,\% of what they generated in 2025, 3.0 of 7.5\,TWh by the regulator's estimate for the year's close~\cite{cnmc2025autoconsumo}, and retailers' plans credit such a kWh at \krCreditLo{} to \krCreditHi\,\texteuro{} before taxes~\cite{iberdrola2026plansolar,iberdrola2026plans,endesa2026solarplus,naturgy2026solar,repsol2026solar}, the largest of them at \krCredit\,\texteuro{} on the fleet owner's account, the figure used here. The other is to avoid buying one later, at \krPrice\,\texteuro~\cite{endesa2026solarplus}: \krBuyOverLo{} to \krBuyOverHi{} times what the surplus earns.

\emph{Spain is no exception.} Where a country publishes a national figure, plants that self-consume fed into the grid 48\,\% of what they generated in Italy in 2025~\cite{gse2026fotovoltaico}, about 62\,\% in Germany in 2023~\cite{reuther2025photovoltaik} and 66\,\% in the Netherlands' dwellings in 2024~\cite{cbs2026woningen}; Portugal's regulator estimates 27\,\% for 2024, the one country found below Spain~\cite{erse2025autoconsumo}. A new German roof earns 0.08\,\texteuro{} for a surplus kWh, and Flanders paid 0.03\,\texteuro{} on average in 2025, where a household pays 0.36 to 0.38\,\texteuro{} for one, all taxes and fixed charges included (0.26\,\texteuro{} in Spain on that basis)~\cite{bnetza2026eeg,vnr2026prijzen,eurostat2026prices}; the Netherlands still nets one against the other until the end of 2026, and nobody publishes a measured figure for the Union as a whole.

A third use is to run a Micro-Node on it. For each node we set what the marketplace credited for it over the whole days of its metered plug, up to \krTo, against the kWh that the plug counted in those days, idle hours included (Table~\ref{tab:kwh}); Figure~\ref{fig:teaser}c gives the same per hour of a node on offer, \krHourLo{} to \krHourHi\,\texteuro{} by class, beside the \krSurHourLo{} to \krSurHourHi\,\texteuro{} that the electricity of that hour earns as surplus. Over \krDaysLo{} to \krDaysHi{} days and \krKwh\,kWh, a kWh returned \krLo{} to \krHi\,\texteuro: \krFleet\,\texteuro{} over the six nodes, \krXFleet{} times the credit for surplus, and by node \krBuyXLo{} to \krBuyXHi{} times the \krPrice\,\texteuro{} of a kWh bought. These are a marketplace's credits of those weeks, with the hardware not counted.

\emph{Why per kWh.} Figure~\ref{fig:return} sets the two measures side by side. An hour on offer says what a class of node returns; a kWh says what it returns for what it takes from its site. We count that kWh at the plug, so it holds all that the node draws and not its cards alone: of a busy node's draw its GPUs take \flShareLo{} to \flShareHi\,\%, the rest going to its processor, memory, fans and power supply, and \flFloorLo{} to \flFloorHi\,\% of its energy goes on waiting (Section~\ref{sec:power}). Per kWh a node is thus rewarded for what it does not waste, which is what makes it sustainable. And the measure scales: a kWh is the unit in which a site's surplus is credited, its supply sized and its array rated, so a pool's return is the kWh that it draws times it. Per hour the classes stand more than 60 times apart; per kWh, \krKwhOver.

\emph{Large GPUs earn most.} Weighted by the kWh that each node drew, \krLargeSharePct\,\% of what the marketplace credited fell on the three nodes with 96\,GB cards: a kWh returned \krSmallLo{} to \krSmallHi\,\texteuro{} in the three small nodes and \krLargeLo{} to \krLargeHi\,\texteuro{} in those three. Most of that spread is watts: per catalogue PFLOPS on offer the marketplace paid \krCellLo{} to \krCellHi\,\texteuro{} an hour across the six nodes, a spread of \krCellSpread{} times, while the nodes drew from \krWpfLo{} to \krWpfHi\,W for each PFLOPS, a spread of \krWpfSpread{} times. The return of a kWh is the first over the second, $\pi/w$: what the market pays for one cell of the pool in an hour, occupancy included, over the kilowatts that the node draws for each of its cells, idle hours included. A host can do little about $\pi$; $w$ is the node that it houses. A site, its supply and a machine are enough to take part, and in this pool two hosts did; the card that its node carries sets what each receives. What a host earns depends mainly on its GPU: that, more than the number of roofs, is the limit that this pool measures for the aim in the paper's title.

\subsection{Spreading further: rent, inference, agents}\label{sec:further}

What Section~\ref{sec:kwh} measured is the first of three steps by which the platform of Figure~\ref{fig:teaser}(a) carries a site's electricity to those who house a node. Each stands on the one before and sells more of the work.

\emph{(a) Rent.} A tenant rents the node by the hour and brings its own work. It is the step measured in Section~\ref{sec:kwh}.

\emph{(b) Inference.} The platform keeps a model on the node and sells what it serves by the token, through a compatible interface, so the node does not wait for a tenant's work. For a model served privately the platform's plan asks about ten times what the same node returns as rent: a plan's factor, not a measurement. We measured its physical side: a kWh at the wall serves \pwCtlJ{} tokens of the 27B at 3 bits, one request, on a small node's card that holds it, and loading raised a 9B's tokens per kWh up to \stNover{} times (Sections~\ref{sec:saturation} and~\ref{sec:power}), so what a kWh returns as tokens depends on load as much as on price.

\emph{(c) Agents.} An agent uses those tokens to carry a process through, and what the agent sells is the solved process, priced by its result: a share of what it saves. The plan sets no figure per kWh for it; it is the future work of Figure~\ref{fig:teaser}(a).

The plan expects each step to multiply what a kWh returns before counting the hardware, and so what there is to share with whoever houses the node. How the parties share it is a contract's matter, and we do not report it here.

\subsection{Where a large data centre's revenue goes}\label{sec:dcrevenue}

Section~\ref{sec:kwh} asked what a kWh returns at the site that houses a node, and to whom. We can ask the same of a large data centre: when a tenant pays there for an hour of an accelerator, who receives each euro, and who owns what is left?

\emph{A market held by few.} Cloud infrastructure services took in an estimated \dcCloudRev~billion\,\$ in the third quarter of 2026, \dcCloudGrowth\,\% more than a year before by the same firm's count; about a third of it was services specific to AI, and three providers took most of it: Amazon \dcCloudA\,\%, Microsoft \dcCloudB\,\% and Google \dcCloudC\,\%~\cite{synergy2026cloud}. In Europe, three providers from outside the Union hold about 70\,\%~\cite{synergy2025european}. The two that report their cloud's profit earned it at wide margins that quarter: Amazon Web Services \dcAwsInc~billion\,\$ of operating income on \dcAwsRev~billion\,\$ of sales, an operating margin of \dcAwsMargin\,\%~\cite{amazon2026q3}, and Google Cloud \dcGcInc{} on \dcGcRev~billion\,\$, \dcGcMargin\,\%~\cite{alphabet2026q3}. One layer down, Nvidia's data-centre business took in \dcNvDc~billion\,\$ in its fiscal year 2026, which closed in January 2026, at a gross margin of \dcNvGm\,\% for the company as a whole~\cite{nvidia2026results}. And the largest buyers keep adding capacity: at their results for the first quarter of 2026 the four largest planned up to \dcCapex~billion\,\$ of capital spending for the year, \dcCapexGrowth\,\% more than in 2025, by a newspaper's count~\cite{tomshardware2026capex}.

\emph{A euro of a rented hour.} We price an hour of an H100, the accelerator whose rental the market's price indices follow. By March 2026 a one-year contract for one cost \dcHourUsd\,\$ an hour on an index of such contracts~\cite{semianalysis2026rental}. The same analysts put the cost of owning one, at the volume of a large cloud, at \dcOwnUsd\,\$ an hour~\cite{semianalysis2026h100}, in a model that counts the server and its network, the space in a building, the power and the cost of capital~\cite{semianalysis2026tco}: the operator keeps \dcMarginPct\,\% of what the tenant pays. With its host processor, its network cards and its share of the cooling, an H100 draws \dcKw\,kW~\cite{semianalysis2026h100}. At \dcEurKwh\,\texteuro{} per kWh, the average price in the first half of 2026 for Spanish businesses that use 500 to 2{,}000\,MWh a year, before recoverable taxes~\cite{eurostat2026nonhousehold}, its electricity costs \dcElecEur\,\texteuro{} an hour: \dcElecPct\,\% of the \dcHourEur\,\texteuro{} that the tenant pays at that March's \dcUsdEur\,\$ per euro~\cite{ecb2026eurofxref}, the rest of owning it taking \dcOwnPct\,\% (Figure~\ref{fig:euro}a). The margin is not a large cloud's alone: in the same analysts' estimate of 2023, a smaller operator that bought an H100 server with debt at \dcSmallDebt\,\% still owned it for \dcSmallOwnUsd\,\$ an hour~\cite{semianalysis2023gpucloud}, \dcSmallBelowPct\,\% below that contract price. Per kWh that an H100 draws at full load, its tenant pays \dcKwhEur\,\texteuro, of which \dcKwhMargin\,\texteuro{} is margin.

\begin{figure}[t]
\centering
\begin{tikzpicture}[x=1cm, y=1cm, font=\sffamily\scriptsize]
\node[anchor=west, inner sep=0pt, text=sg_ink, font=\sffamily\scriptsize\bfseries] at (0.000,0.000) {(a)\enspace a tenant's euro: an H100-hour on a one-year contract};
\node[anchor=west, inner sep=0pt, text=sg_body] (ka0) at (0,-0.310) {{\color{fig_node}\rule{0.13cm}{0.13cm}}\hspace{0.07cm}operator's margin};
\node[anchor=west, inner sep=0pt, text=sg_body] (ka1) at ([xshift=0.32cm]ka0.east) {{\color{fig_seen}\rule{0.13cm}{0.13cm}}\hspace{0.07cm}owning it: hardware, building, capital};
\node[anchor=west, inner sep=0pt, text=sg_body] (ka2) at ([xshift=0.32cm]ka1.east) {{\color{sg_line2}\rule{0.13cm}{0.13cm}}\hspace{0.07cm}electricity};
\fill[fig_node] (0.000,-0.780) rectangle (4.113,-0.520);
\node[anchor=west, inner sep=0pt, text=sg_paper] at (0.070,-0.650) {50\,\%};
\fill[fig_seen] (4.143,-0.780) rectangle (7.477,-0.520);
\node[anchor=west, inner sep=0pt, text=sg_ink] at (4.213,-0.650) {41\,\%};
\fill[sg_line2] (7.507,-0.780) rectangle (8.220,-0.520);
\node[anchor=west, inner sep=0pt, text=sg_ink] at (7.577,-0.650) {9\,\%};
\node[anchor=west, inner sep=0pt, text=sg_ink, font=\sffamily\scriptsize\bfseries] at (0.000,-1.200) {(b)\enspace what owning one costs, before capital: one bill of materials};
\node[anchor=west, inner sep=0pt, text=sg_body] (kb0) at (0,-1.510) {{\color{fig_node}\rule{0.13cm}{0.13cm}}\hspace{0.07cm}the chip's maker};
\node[anchor=west, inner sep=0pt, text=sg_body] (kb1) at ([xshift=0.32cm]kb0.east) {{\color{fig_seen}\rule{0.13cm}{0.13cm}}\hspace{0.07cm}other hardware and the building};
\node[anchor=west, inner sep=0pt, text=sg_body] (kb2) at ([xshift=0.32cm]kb1.east) {{\color{sg_line2}\rule{0.13cm}{0.13cm}}\hspace{0.07cm}electricity};
\fill[fig_node] (0.000,-1.980) rectangle (5.039,-1.720);
\node[anchor=west, inner sep=0pt, text=sg_paper] at (0.070,-1.850) {61\,\%};
\fill[fig_seen] (5.069,-1.980) rectangle (7.342,-1.720);
\node[anchor=west, inner sep=0pt, text=sg_ink] at (5.139,-1.850) {28\,\%};
\fill[sg_line2] (7.372,-1.980) rectangle (8.220,-1.720);
\node[anchor=west, inner sep=0pt, text=sg_ink] at (7.442,-1.850) {11\,\%};
\node[anchor=west, inner sep=0pt, text=sg_ink, font=\sffamily\scriptsize\bfseries] at (0.000,-2.400) {(c)\enspace who owns the shares: US households, by wealth};
\node[anchor=west, inner sep=0pt, text=sg_body] (kc0) at (0,-2.710) {{\color{fig_node}\rule{0.13cm}{0.13cm}}\hspace{0.07cm}richest 1\,\%};
\node[anchor=west, inner sep=0pt, text=sg_body] (kc1) at ([xshift=0.32cm]kc0.east) {{\color{fig_ref}\rule{0.13cm}{0.13cm}}\hspace{0.07cm}next 9\,\%};
\node[anchor=west, inner sep=0pt, text=sg_body] (kc2) at ([xshift=0.32cm]kc1.east) {{\color{fig_seen}\rule{0.13cm}{0.13cm}}\hspace{0.07cm}next 40\,\%};
\node[anchor=west, inner sep=0pt, text=sg_body] (kc3) at ([xshift=0.32cm]kc2.east) {{\color{sg_line2}\rule{0.13cm}{0.13cm}}\hspace{0.07cm}poorer half};
\fill[fig_node] (0.000,-3.180) rectangle (3.784,-2.920);
\node[anchor=west, inner sep=0pt, text=sg_paper] at (0.070,-3.050) {50.9\,\%};
\fill[fig_ref] (3.814,-3.180) rectangle (6.571,-2.920);
\node[anchor=west, inner sep=0pt, text=sg_paper] at (3.884,-3.050) {37.2\,\%};
\fill[fig_seen] (6.601,-3.180) rectangle (7.425,-2.920);
\node[anchor=west, inner sep=0pt, text=sg_ink] at (6.671,-3.050) {11.4\,\%};
\fill[sg_line2] (7.455,-3.180) rectangle (7.480,-2.920);
\node[anchor=west, inner sep=0pt, text=sg_ink] at (7.560,-3.050) {0.6\,\%};
\draw[sg_mute, line width=0.4pt] (0,-3.220) -- (0,-3.290) -- (6.571,-3.290) -- (6.571,-3.220);
\node[anchor=center, inner sep=0pt, text=sg_mute] at (3.285,-3.430) {the richest tenth of households: 88\,\%};
\end{tikzpicture}
\caption{\textbf{Who receives the money for a rented H100-hour, and who owns the shares.} (a)~A tenant's euro for an hour on a one-year contract, \dcHourUsd\,\$, split with a cost of owning the card of \dcOwnUsd\,\$ an hour at a large cloud's volume and \dcKw\,kW at Spain's \dcEurKwh\,\texteuro{} per kWh~\cite{semianalysis2026rental,semianalysis2026h100,eurostat2026nonhousehold}. (b)~The cost of owning each H100 of one cluster before the cost of capital, \dcBomOwn\,\$ an hour, by an independent bill of materials~\cite{pytorchtoatoms2024meta}. (c)~The corporate equities and mutual fund shares that US households hold outside pension plans, by wealth, second quarter of 2026~\cite{fed2026dfa}.}\label{fig:euro}
\end{figure}

\emph{Inside the cost.} What it costs to own the machine is itself paid to a few firms. An independent bill of materials of a cluster of \dcBomGpus{} H100s, published in 2024, put the cost of owning each at \dcBomOwn\,\$ an hour before the cost of capital, over four years; of that, \dcBomMaker\,\$ went to Nvidia, for the cards and their network, and \dcBomElec\,\$ to electricity~\cite{pytorchtoatoms2024meta} (Figure~\ref{fig:euro}b). Nvidia keeps most of what it receives: at its gross margin of \dcNvGm\,\%~\cite{nvidia2026results}, about \dcBomMakerProfit\,\$ of the \dcBomMaker\,\$ is gross profit, and a broker's analysts put the cost of making an H100 in 2023 at \dcMakeCost\,\$, about an eighth of its price~\cite{tomshardware2023h100}. Of the tenant's euro, then, the operator keeps half; and of what it costs to own the machine, three fifths goes to the designer of the chip, which keeps seven tenths of it.

\emph{From margins to owners.} A margin reaches owners as dividends, buybacks or a higher share price. Nvidia returned \dcNvReturned~billion\,\$ to its shareholders in fiscal 2026, nearly all of it by buying back its shares~\cite{nvidia2026results}; Amazon, spending ahead of its revenue, had a free cash flow of $-$\dcAwsFcf~billion\,\$ over the twelve months to September 2026 and expects about \dcAwsCapex~billion\,\$ of capital spending in the year~\cite{amazon2026q3}, so its owners receive, for now, the value of their shares. Filings show part of who the owners are: two managers of index funds each report more than \dcNvHoldLo\,\% of Nvidia's shares, and its directors and officers \dcNvInsiders\,\%~\cite{nvidia2026proxy}. Funds hold shares for their own investors, and in the United States the households among them are far from equal: in the second quarter of 2026 the richest 1\,\% of households held \dcTopOne\,\% of the corporate equities and fund shares that households own outside pension plans, the next 9\,\% held \dcNextNine\,\%, the next 40\,\% held \dcNextForty\,\%, and the poorer half \dcBottomHalf\,\%~\cite{fed2026dfa} (Figure~\ref{fig:euro}c); such accounts are about two fifths of US listed stock, and foreign holders a third~\cite{rosenthal2024whos}. The euro that a European tenant pays thus leaves twice: to a provider from outside the Union~\cite{synergy2025european}, and from it to shareholders among whom, in the United States, the richest tenth of households hold \dcTopTenth\,\% of what households own.

\subsection{What a large data centre leaves in the economy}\label{sec:dceconomy}

Most of a data centre's revenue leaves the place where it stands (Section~\ref{sec:dcrevenue}). What stays is what it spends there: on construction, wages, taxes, electricity and water. We read it on Arag\'on, which by its announced projects would be Europe's third market for data centres~\cite{fbp2025centros}, and use evidence from the United States and Ireland where no Spanish figure exists. Arag\'on's figures are those of two studies by a foundation of Zaragoza's chamber of commerce, of 2025~\cite{fbp2025centros} and of 2026, the second sponsored by Microsoft, one of the promoters~\cite{fbp2026magnitud}, and of the report in which the region's Economic and Social Council (CESA) weighed the first~\cite{cesa2025centros}.

\emph{What the investment buys.} The 2025 study counts \dcArInvPru{} to \dcArInvMax~billion\,\texteuro{} and \dcArMwPru{} to \dcArMwMax\,MW of servers, as only the approved phases or every announced project is built; its update of 2026, about \dcArAnnounced~billion announced and \dcArInvNew~billion on official files, for \dcArMwNew\,MW. Most of such an investment buys equipment rather than buildings: of the \dcSplitTotal~trillion\,\$ that one consultancy estimates data centres for AI would require by 2030, \dcSplitChips\,\% goes to the makers of chips and computing hardware, \dcSplitPower\,\% to power generation and transmission, cooling and electrical equipment, and \dcSplitLand\,\% to land, materials and site development~\cite{mckinsey2025compute}. In Arag\'on about two fifths of the spending would go to firms in the region, each million of it generating \dcArMultiplier~million of activity there~\cite{fbp2025centros}; the CESA warns that the more of the spending goes to imported equipment and outside services, the smaller that effect~\cite{cesa2025centros}.

\begin{figure}[t]
\centering
\begin{tikzpicture}[x=1cm, y=1cm, font=\sffamily\scriptsize]
\node[anchor=west, inner sep=0pt, text=sg_mute] at (0.000,0.360) {phase, and what is counted};
\node[anchor=east, inner sep=0pt, text=sg_mute] at (4.380,0.360) {study};
\fill[fig_node] (4.500,0.300) rectangle (4.760,0.420);
\node[anchor=west, inner sep=0pt, text=sg_mute] at (4.820,0.360) {prudent scenario};
\fill[fig_node!35!sg_paper] (6.550,0.300) rectangle (6.810,0.420);
\node[anchor=west, inner sep=0pt, text=sg_mute] at (6.870,0.360) {to its maximum};
\draw[sg_line, line width=0.3pt] (4.500,0.160) -- (4.500,-1.670);
\node[anchor=north, inner sep=1.5pt, text=sg_mute] at (4.500,-1.670) {0};
\draw[sg_line, line width=0.3pt] (5.175,0.160) -- (5.175,-1.670);
\node[anchor=north, inner sep=1.5pt, text=sg_mute] at (5.175,-1.670) {10{,}000};
\draw[sg_line, line width=0.3pt] (5.850,0.160) -- (5.850,-1.670);
\node[anchor=north, inner sep=1.5pt, text=sg_mute] at (5.850,-1.670) {20{,}000};
\draw[sg_line, line width=0.3pt] (6.525,0.160) -- (6.525,-1.670);
\node[anchor=north, inner sep=1.5pt, text=sg_mute] at (6.525,-1.670) {30{,}000};
\draw[sg_line, line width=0.3pt] (7.200,0.160) -- (7.200,-1.670);
\node[anchor=north, inner sep=1.5pt, text=sg_mute] at (7.200,-1.670) {40{,}000};
\node[anchor=north west, inner sep=1.5pt, text=sg_mute] at (7.620,-1.670) {jobs};
\node[anchor=west, inner sep=0pt, text=sg_ink] at (0.000,0.000) {building: a year in 2026--29, direct};
\node[anchor=east, inner sep=0pt, text=sg_body] at (4.380,0.000) {2025};
\fill[fig_seen!35!sg_paper] (5.685,-0.085) rectangle (5.958,0.085);
\fill[fig_seen] (4.500,-0.085) rectangle (5.685,0.085);
\node[anchor=west, inner sep=0pt, text=sg_ink] at (6.038,0.000) {17{,}600--21{,}600};
\node[anchor=west, inner sep=0pt, text=sg_ink] at (0.000,-0.290) {building: the peak year, 2028, with indirect};
\node[anchor=east, inner sep=0pt, text=sg_body] at (4.380,-0.290) {2026};
\fill[fig_seen] (4.500,-0.375) rectangle (7.039,-0.205);
\node[anchor=west, inner sep=0pt, text=sg_ink] at (7.119,-0.290) {37{,}600};
\node[anchor=west, inner sep=0pt, text=sg_ink] at (0.000,-0.580) {running: with indirect and induced};
\node[anchor=east, inner sep=0pt, text=sg_body] at (4.380,-0.580) {2025};
\fill[fig_node!35!sg_paper] (4.922,-0.665) rectangle (5.103,-0.495);
\fill[fig_node] (4.500,-0.665) rectangle (4.922,-0.495);
\node[anchor=west, inner sep=0pt, text=sg_ink] at (5.183,-0.580) {6{,}200--8{,}900};
\node[anchor=west, inner sep=0pt, text=sg_ink] at (0.000,-0.870) {running: with indirect and induced};
\node[anchor=east, inner sep=0pt, text=sg_body] at (4.380,-0.870) {2026};
\fill[fig_node!35!sg_paper] (4.752,-0.955) rectangle (4.934,-0.785);
\fill[fig_node] (4.500,-0.955) rectangle (4.752,-0.785);
\node[anchor=west, inner sep=0pt, text=sg_ink] at (5.014,-0.870) {3{,}700--6{,}400};
\node[anchor=west, inner sep=0pt, text=sg_ink] at (0.000,-1.160) {running: direct};
\node[anchor=east, inner sep=0pt, text=sg_body] at (4.380,-1.160) {2025};
\fill[fig_node!35!sg_paper] (4.712,-1.245) rectangle (4.804,-1.075);
\fill[fig_node] (4.500,-1.245) rectangle (4.712,-1.075);
\node[anchor=west, inner sep=0pt, text=sg_ink] at (4.884,-1.160) {3{,}100--4{,}500};
\node[anchor=west, inner sep=0pt, text=sg_ink] at (0.000,-1.450) {running: direct};
\node[anchor=east, inner sep=0pt, text=sg_body] at (4.380,-1.450) {2026};
\fill[fig_node!35!sg_paper] (4.635,-1.535) rectangle (4.728,-1.365);
\fill[fig_node] (4.500,-1.535) rectangle (4.635,-1.365);
\node[anchor=west, inner sep=0pt, text=sg_ink] at (4.808,-1.450) {2{,}000--3{,}400};
\end{tikzpicture}
\caption{\textbf{Jobs in Arag\'on's planned data centres, as projected.} Full-time jobs a year while the centres are built and once they run, by a foundation's study of 2025~\cite{fbp2025centros} and its update of 2026~\cite{fbp2026magnitud}, each drawn to its prudent scenario and on to its maximum. The study models the jobs of the running centres from assumed jobs per MW of servers.}\label{fig:jobs}
\end{figure}

\emph{Many to build, few to run.} Building the centres would employ \dcArBuildLo{} to \dcArBuildHi{} people a year in 2026--2029 and add \dcArBuildVaLo{} to \dcArBuildVaHi~billion\,\texteuro{} of value over a decade~\cite{fbp2025centros}; the update counts \dcArBuildYears{} job-years to 2033, \dcArBuildPeak{} of them in 2028~\cite{fbp2026magnitud}. Once they run, the 2025 study expects \dcArDirLo{} to \dcArDirHi{} direct jobs, and \dcArJobsLo{} to \dcArJobsHi{} with indirect and induced ones, which the CESA warns do not come about by themselves~\cite{cesa2025centros}; the update, \dcArDirNewLo{} to \dcArDirNewHi{} and \dcArJobsNewLo{} to \dcArJobsNewHi~\cite{fbp2026magnitud} (Figure~\ref{fig:jobs}). Study by study and scenario by scenario, that is one job for every \dcMeurJobLo{} to \dcMeurJobHi~million\,\texteuro{} invested, indirect and induced ones counted, and one direct job for every \dcMeurDirLo{} to \dcMeurDirHi~million; or \dcJobsMwLo{} to \dcJobsMwHi{} jobs for every MW of servers, \dcDirMwLo{} to \dcDirMwHi{} of them direct. Counts made elsewhere are of that order: Virginia, the largest market, had over \dcVaJobs{} full-time jobs at its data centres, contractors on site included, for some \dcVaMw\,MW of load, \dcVaJobsMw{} per MW~\cite{jlarc2024datacenters}; and the permit of one of Amazon's campuses in Arag\'on gives \dcCampusPeople{} people to each of its \dcCampusBuildings{} buildings~\cite{xataka2026empleo}. Amazon's own estimate is of another kind: its \dcPromInv~billion\,\texteuro{} would support \dcPromJobs{} full-time jobs a year across Spain, on average, counting direct, indirect and induced ones~\cite{amazon2026spain}.

\emph{Taxes, and what they cost.} Once the centres run, the study expects \dcArTaxLo{} to \dcArTaxHi~million\,\texteuro{} a year to stay in Arag\'on, as the towns' property tax and the region's half of the income tax and VAT that the centres generate~\cite{fbp2025centros}; a project declared of regional interest can have up to \dcArRelief\,\% of its property and construction taxes waived~\cite{cesa2025centros}. Companies pay corporate tax where they declare profit: Amazon's \dcPromEntities{} companies and branches in Spain, its retail included, declared a pre-tax profit of \dcPromProfit~million\,\texteuro{} on \dcPromRev~billion\,\texteuro{} of revenue in 2025, and paid \dcPromTax~million\,\texteuro{} of corporate tax~\cite{amazon2026cbcr}. Where auditors have measured incentives, these returned less than they cost: Virginia forwent \dcVaForgone~billion\,\$ of sales and use tax on data-centre equipment between fiscal 2021 and 2025, \dcVaShare\,\% of a decade's spending on incentives, and its legislative auditors found that each dollar forgone brought back \dcVaCents~cents of state revenue, local taxes aside~\cite{jlarc2026incentives}.

\emph{Energy, water and bills.} At full operation the centres would use \dcArTwhLo{} to \dcArTwhHi\,TWh a year, cooling included~\cite{fbp2025centros}: \dcArTwhXLo{} to \dcArTwhXHi{} times the \dcArDemand\,TWh that the whole region demanded in 2025~\cite{ree2026aragon}, and the filings of two approved plans alone give \dcArFilings\,TWh~\cite{cesa2025centros}. Their water, \dcArWaterLo{} to \dcArWaterHi\,hm\textsuperscript{3} a year, would be \dcArWaterPctLo{} to \dcArWaterPctHi\,\% of what the region's public networks supply~\cite{cesa2025centros}. Across Spain a database of \dcEsSites{} sites in service and \dcEsPlanned{} planned puts their use at \dcEsTwhNow\,TWh a year today and \dcEsTwhAll\,TWh if every planned one is built and runs at full capacity, \dcEsTwhX{} times as much~\cite{investigate2026datacentres}. Data centres hold \dcGridMw\,MW of the access that Spain's transmission grid has granted to demand, \dcGridPct\,\% of it and none yet in service~\cite{ree2026capacidades}; with the distribution grids they hold over \dcGridAll\,GW, where the national strategy for AI foresaw \dcGridStratLo{} to \dcGridStratHi\,GW of demand for 2030, and the decree that now orders their connection warns that such demand raises prices for every consumer and takes grid capacity that industry, transport and housing need to electrify~\cite{boe2026rd1032}. The regulator counts over \dcGridDenied\,GW more denied and some \dcGridProcess\,GW in process, and warns that building them all could affect the security of supply and the connection of other consumers~\cite{cnmc2026ipn038}. Where they share a market with other consumers, bills do rise: in the PJM (Pennsylvania--New Jersey--Maryland Interconnection) market of the eastern United States the independent monitor attributes to data centres \dcPjmBn~billion\,\$ of capacity costs over four auctions, and a wholesale cost of power \dcPjmPct\,\% higher in the first nine months of 2026, \dcPjmWith{} instead of \dcPjmWithout\,\$ per MWh~\cite{monitoring2026pjm}. Ireland shows how far the share can go: \dcIePct\,\% of its metered electricity in 2025~\cite{cso2026datacentres}.

\emph{The balance.} A large data centre favours the economy of its region mostly during construction: construction, suppliers, and then a few thousand jobs and the taxes above. Once it runs, what it earns leaves as margin (Section~\ref{sec:dcrevenue}), the equipment that most of its investment bought came from elsewhere, and the region keeps a claim on its grid and its water. It is a construction followed by a rent: the construction stays, the rent does not.

\subsection{Micro-Nodes against a large data centre}\label{sec:mnvsdc}

Our pool sells the same kind of hour through a marketplace (Section~\ref{sec:kwh}). What differs is who receives the euro after the marketplace, where the machine stands and what it draws.

\emph{What a kWh returns.} Per kWh that it draws at full load, an H100 on contract costs its tenant \dcKwhEur\,\texteuro, of which \dcKwhMargin\,\texteuro{} is the operator's margin (Section~\ref{sec:dcrevenue}). The pool's nodes returned \krLo{} to \krHi\,\texteuro{} of credit per kWh, \krFleet\,\texteuro{} over the six, and \krSgSeven{} and \krSgThree\,\texteuro{} in the two with more than one 96\,GB card, idle hours included (Table~\ref{tab:kwh}). The figures come from different markets, a year's contract for a data-centre accelerator and weeks of a marketplace's rentals of workstation cards, and are best read as orders of magnitude; they point the same way: per kWh, a node with large cards returned more than a rented H100 costs its tenant (Figure~\ref{fig:stands}).

\begin{figure}[t]
\centering
\begin{tikzpicture}[x=1cm, y=1cm, font=\sffamily\scriptsize]
\node[anchor=west, inner sep=0pt, text=sg_mute] at (0.000,0.000) {\texteuro{} for each MWh drawn; the two thick bars to one scale};
\node[anchor=west, inner sep=0pt, text=sg_ink, font=\sffamily\scriptsize\bfseries] at (0.000,-0.360) {a macro data centre in Arag\'on};
\fill[sg_green!12!sg_paper] (0,-0.750) -- (0.030,-0.750) -- (4.500,-1.035) -- (0,-1.035) -- cycle;
\fill[sg_green] (0,-0.750) rectangle (0.030,-0.530);
\fill[sg_line2] (0.050,-0.750) rectangle (1.044,-0.530);
\node[anchor=west, inner sep=0pt, text=sg_ink, font=\sffamily\scriptsize\bfseries] (dv) at (1.134,-0.640) {1{,}480\,\texteuro};
\node[anchor=west, inner sep=0pt, text=sg_body] (dw) at ([xshift=0.14cm]dv.east) {98\,\% is the data centre's: its operator's margin, its machines, its electricity};
\fill[sg_green] (0.000,-1.185) rectangle (1.411,-1.035);
\fill[sg_green!58!sg_paper] (1.441,-1.185) rectangle (2.376,-1.035);
\fill[sg_green!28!sg_paper] (2.406,-1.185) rectangle (4.500,-1.035);
\node[anchor=west, inner sep=0pt, text=sg_ink, font=\sffamily\scriptsize\bfseries] (zv) at (4.600,-1.110) {27\,\texteuro};
\node[anchor=west, inner sep=0pt, text=sg_ink] (zw) at ([xshift=0.1cm]zv.east) {stay in Arag\'on};
\node[anchor=west, inner sep=0pt, text=sg_mute] (zx) at ([xshift=0.1cm]zw.east) {(enlarged 240 times)};
\node[anchor=west, inner sep=0pt, text=sg_body] (zk0) at (0,-1.380) {{\color{sg_green}\rule{0.13cm}{0.13cm}}\hspace{0.07cm}direct jobs, 8--9\,\texteuro};
\node[anchor=west, inner sep=0pt, text=sg_body] (zk1) at ([xshift=0.3cm]zk0.east) {{\color{sg_green!58!sg_paper}\rule{0.13cm}{0.13cm}}\hspace{0.07cm}indirect and induced jobs, 5--6\,\texteuro};
\node[anchor=west, inner sep=0pt, text=sg_body] (zk2) at ([xshift=0.3cm]zk1.east) {{\color{sg_green!28!sg_paper}\rule{0.13cm}{0.13cm}}\hspace{0.07cm}taxes that stay, 12--13\,\texteuro};
\node[anchor=west, inner sep=0pt, text=sg_ink, font=\sffamily\scriptsize\bfseries] at (0.000,-1.840) {a Micro-Node: the pool's SG3};
\fill[sg_solar] (0,-2.230) rectangle (6.500,-2.010);
\node[anchor=west, inner sep=0pt, text=sg_ink, font=\sffamily\scriptsize\bfseries] (nv) at (6.590,-2.120) {9{,}200\,\texteuro};
\node[anchor=west, inner sep=0pt, text=sg_body] at (0.000,-2.400) {credited where the node sits: the owner pays its host's direct income out of it};
\end{tikzpicture}
\caption{\textbf{Macro data centre against Micro-Node: what a MWh earns, and where it goes.} Seen from Arag\'on, in \texteuro{} for each MWh drawn. Above: what a macro data centre's tenants pay for the H100-hours of that MWh at the one-year contract price (Section~\ref{sec:dcrevenue}); enlarged, the part that stays in the region by the study of 2025~\cite{fbp2025centros}, with the indirect and induced jobs priced at the region's mean labour cost, our estimate~\cite{ine2026eacl}, and wages at their cost to the employer. Below: what the marketplace credited for each MWh that the pool's \sg{3} drew, idle hours included and hardware not counted; it is the class with the largest credit, \krLoMwh{} to \krHiMwh\,\texteuro{} across the six (Table~\ref{tab:kwh}). Green is wages and taxes; orange is a credit, out of which the owner pays the node's hardware and operation, and its host's income by contract.}\label{fig:stands}
\end{figure}

\emph{What housing takes.} Arag\'on's projects add up to \dcArMwPru{} to \dcArMwMax\,MW of servers (Section~\ref{sec:dceconomy}). Held all year with their cooling, that is twice what the whole region uses or more, to be met through a grid where a third of the access granted to demand is already data centres': capacity for which the industry, transport and housing on the same grid compete, water from the region's networks and, where such demand has shared a market, higher bills for every consumer. A Micro-Node asks its site for a socket and a router: the pool's ten GPUs drew at most \flSiteMax\,W together, within one existing low-voltage supply exempt from access permits (Section~\ref{sec:capacity}), and its energy is the site's own surplus, which Spanish self-consumers otherwise feed to the grid for \krCreditLo{} to \krCreditHi\,\texteuro{} per kWh (Section~\ref{sec:kwh}).

\emph{What stays where it stands.} Large data centres leave some employment; a Micro-Node leaves direct income for each host (Figure~\ref{fig:stands}). Seen from Arag\'on and its citizens, the studies give \dcJobsMwLo{} to \dcJobsMwHi{} jobs per MW of servers once the centres run, indirect and induced ones counted. A MW of servers held for a year is 8.76\,GWh, \dcGwhPerMw{} at the grid with the studies' cooling, so each GWh that the centres draw sustains \dcJobsGwhLo{} to \dcJobsGwhHi{} jobs for that year, \dcDirGwhLo{} to \dcDirGwhHi{} of them direct (\dcJobsGwhServers{} by the largest ratio, counted at the servers alone). In euros, each MWh pays \dcWageGwhLo{} to \dcWageGwhHi\,\texteuro{} of wages to the direct jobs~\cite{fbp2025centros}, \dcIndGwhLo{} to \dcIndGwhHi\,\texteuro{} to the indirect and induced ones if each costs the region's mean labour cost per worker, \dcLabourCost\,\texteuro{} a year~\cite{ine2026eacl}, which is an estimate of ours, and \dcTaxGwhLo{} to \dcTaxGwhHi\,\texteuro{} of taxes that stay there~\cite{fbp2025centros}: \dcStayGwhLo{} to \dcStayGwhHi\,\texteuro{} in all, wages at their cost to the employer, or \dcStaySharePct\,\% of the \dcMwhEur\,\texteuro{} that the MWh earns from tenants at the H100's contract price (Section~\ref{sec:dcrevenue}). The rest is the data centre's: its operator's margin, its machines and their makers, its electricity. A Micro-Node needs no one on site (Section~\ref{sec:capacity}); what it leaves is income where it sits. The marketplace credited \krSgThreeMwh\,\texteuro{} for each MWh that the \sg{3} drew, \krSgThree~million per GWh, and \krLoMwh{} to \krHiMwh\,\texteuro{} across the pool's classes, \krFleetMwh{} over the six (Table~\ref{tab:kwh}): a credit out of which the owner pays the node's hardware and operation, and its host's income by contract (Section~\ref{sec:further}). The two sides are different kinds of money, a wage or a tax against a credit before its hardware; and different scales: at its rate of those weeks the \sg{3} draws \dcSgThreeMwh\,MWh a year, so a GWh is a year of some \dcSgThreeNodes{} such nodes, and we did not measure whether a marketplace would rent that many at that credit. Within those limits the reading holds per unit of energy: of what a MWh earns in a large data centre, under two hundredths stays in the region, with a fraction of a job for each GWh; what a marketplace credits for a MWh in a rented Micro-Node goes to the side of the meter that houses it.

\emph{Limits.} The comparison does not remove the maker of the chip: the pool's large nodes carry Nvidia cards, and its margin is in their price. Whoever owns a node pays for it out of the node's credit, as an operator pays for its machines out of its revenue. The pool's returns are weeks of a marketplace's credit (Table~\ref{tab:kwh}). And a host can be a household, a farm or a factory: a Micro-Node spreads what compute returns by site, not by size.

\emph{What these figures rest on.} We price the hour at an index of one-year contracts among smaller clouds, by March 2026~\cite{semianalysis2026rental}, and the cost of owning the card is the same analysts' for a large cloud, from a model whose inputs they do not publish~\cite{semianalysis2026h100,semianalysis2026tco}; the electricity is our arithmetic at Spain's price~\cite{eurostat2026nonhousehold}, so the line between ownership and electricity is approximate, and we convert dollars at the mean reference rate of that March~\cite{ecb2026eurofxref}. The cluster's bill of materials is one independent estimate, of 2024, before the cost of capital~\cite{pytorchtoatoms2024meta}; Nvidia's margin is its GAAP gross margin for the whole company~\cite{nvidia2026results}, and the cost of making an H100 a broker's estimate of 2023, as the press reported it~\cite{tomshardware2023h100}. The owners are US households' own holdings, without pension plans or foreign holders~\cite{fed2026dfa,rosenthal2024whos}. Arag\'on's figures are projections, by a foundation of its chamber of commerce, from jobs that it assumes per MW of servers, not counts~\cite{fbp2025centros,fbp2026magnitud}; and PJM, Virginia and Ireland show what has happened elsewhere, not what will happen there.

\begin{answer}{8}
A node needs a socket and a router, and the quickest was on offer within the hour of its first login; ten GPUs drew at most \flSiteMax\,W together, within one existing supply. Self-consumers feed much of what they generate into the grid: about 40\,\% of it in Spain by the regulator's estimate, at a sixth to a third of what a kWh costs them, half to two thirds of it in Italy, Germany and the Netherlands, and about a quarter in Portugal. Over \krDaysLo{} to \krDaysHi{} days a kWh drawn by a rented node returned \krLo{} to \krHi\,\texteuro{} from the marketplace, hardware not counted: \krXLo{} to \krXHi{} times what a retailer credits for it as surplus, and \krBuyXLo{} to \krBuyXHi{} times what one charges for a kWh. The return follows the card, mostly because a small node draws more watts for each of its cells, and the host earns it where the node sits. Rent is its first step; inference and agents on the same node are the platform's plan to carry it further. Of what a tenant pays for an hour of an H100 rented in a large data centre, about half is its operator's margin, and most of the rest pays the firms that make and finance its machines; in the United States the richest tenth of households hold \dcTopTenth\,\% of the shares that households own. Large data centres leave some employment; a Micro-Node leaves direct income for each host. Arag\'on's planned data centres would sustain, once running, one job for every \dcMeurJobLoR{} to \dcMeurJobHiR~million\,\texteuro{} invested, indirect and induced ones counted: \dcJobsGwhLo{} to \dcJobsGwhHi{} jobs for each GWh that they would draw in a year, and of the \dcMwhEur\,\texteuro{} that a MWh earns there, \dcStaySharePct\,\% stays in the region as wages and taxes. For each MWh that the \sg{3} drew, the marketplace credited \krSgThreeMwh\,\texteuro{} where the node sits, \krSgThree~million per GWh, and \krLoMwh{} to \krHiMwh\,\texteuro{} across the pool's classes, hardware not counted.
\end{answer}

\Needspace{8\baselineskip}
\section{When, What and How}\label{sec:discussion}
The eight answers say when, for what and how private Micro-Nodes can do work that is otherwise concentrated. Table~\ref{tab:when} sets three columns side by side: the small nodes and a large node of the same pool, measured under one engine, and data-centre accelerators, from published figures with their own engines, precisions and loads. One pair of cells matches in size, precision, load and kind of engine: a 27B at 16 bits under a serving engine, 32 requests at once. The large node is itself a Micro-Node: four cards and \lrFourWall\,W at full load, behind the same existing supply.

\subsection{The argument}\label{sec:argument}
That such a pool is a step towards an alternative to macro data centres rests on four steps, each with its evidence, and has one bound.

\emph{Many of AI's jobs are of a node's size.} Of one leading laboratory's compute, \wkResearch\,\% went to research and experiments and \wkInference\,\% to inference (Figure~\ref{fig:work}), and in four production clusters more than half of the jobs asked for a single GPU~\cite{hu2021characterization}.

\emph{Work of that size adds up on unequal private nodes.} Ten cards on five nodes and two sites served \rlPoolPct\,\% of the sum of what each serves alone, an adapter trained across three nodes \ftThreePct\,\% (\rqn{3}), and by the same sums \rlScale{} PFLOPS are \rlScaleSeven{} large nodes of \rlSevenKw\,kW each, the draw of one with the 9B on every card (Figure~\ref{fig:compose}).

\emph{A node's card stands beside a data-centre accelerator.} With the same engine a 70B at four bits runs at \lgSeventyTps{} tokens/s on a 96\,GB card of the large node and at 25.0 on an H100~\cite{xiongjiedai2024llamacpp}; loaded under a serving engine, that card serves \egBigVLoad{} tokens/s of a 27B at 16 bits where others publish 1{,}088 for an H100 with another 27B~\cite{mlenergy2026data} (Table~\ref{tab:when}); the 70B's pair also sets today's engine against a 2024 build of it. The distance is a matter of how many cards, which is what a pool adds.

\emph{The capacity arrives where a hall cannot, and its return with it.} A node is on offer within hours of its first login, behind a supply that already exists and a site's own photovoltaics (\rqn{8}); a kWh that it draws returned \krXLo{} to \krXHi{} times its credit as surplus, at the site that houses it; and what it computes whole stays inside it (\rqn{7}).

\emph{The approach works for jobs that fit on one node.} In those clusters the few jobs that asked for eight GPUs or more took about 60\,\% of the resources~\cite{hu2021characterization}, and a model split across sites runs at \mdWanLo{} to \mdWanHi{} tokens/s: the claim is for work that fits a node, and it grows with the cards that a host can house.

\subsection{When, what and how}\label{sec:distributed}\label{sec:what}\label{sec:how}\label{sec:twoproblems}

\emph{When.} When the work fits a node and the pool can keep the nodes busy (\rqn{3}, \rqn{4}); when no one party should hold all of a user's data (\rqn{7}); and when someone wants capacity sooner than anyone can build and connect a site~\cite{ember2025grids} (\rqn{8}).

\begin{table*}[t]
\centering\sgtable
\caption{\textbf{Where this work sits.} Systems that split one model by layers across machines their operator does not hold in one room. \emph{Who else}: who uses a machine besides the system. \emph{Measured between sites}: what the work measured over real wide-area links. \emph{Drafting}: speculative decoding inside the split. SwarmLLM is software with public design notes, not a paper.}\label{tab:related}
\begin{tabularx}{\textwidth}{@{}l Y Y Y Y Y@{}}
\toprule
\tabhead System & Machines; who else & Network between them & Split; path of a token & Measured between sites & Drafting \\
\midrule
Petals~\cite{borzunov2023petals,borzunov2023distributed} & volunteers' GPU servers; their owners & internet; relays for peers behind NAT & blocks of layers; a chain of servers closed by the client & emulated delay; a swarm on two continents & a separate draft model, in code only \\
\tabalt BloomBee~\cite{chen2026bloombee} & independent nodes' GPUs; their owners & internet & blocks of layers; a chain & three sites in North America; bandwidth emulated & a draft model with a tree of candidates \\
EXO~\cite{exo,exo2024benchmarks} & one owner's devices, Apple silicon in 1.0; nobody & one local network, or direct cables & layers in proportion to memory, around a ring; tensor parallel over RDMA & nothing published between sites & not in its releases \\
\tabalt prima.cpp~\cite{li2026prima} & one home's devices; nobody & Wi-Fi and LAN & windows of layers around a ring, several laps & nothing; delay emulated & a separate small draft model \\
Kafila~\cite{rangwala2026kafila} & a trusted group's machines; their owners & direct where NAT allows, relayed otherwise & planned for each machine; a ring & fleets up to two continents & none \\
\tabalt SwarmLLM~\cite{swarmllm} & volunteers' home PCs; their owners & peer to peer, relayed as a fallback & parts of layers; a ring & home machines on several continents & a draft model, and the model's own head \\
\textbf{This work} & \textbf{nodes housed by third parties; external tenants, who come first} & \textbf{outbound tunnels to one relay, whose rate the platform caps to protect the tenants' traffic} & \textbf{layers in proportion to free memory, stock engine; a hub, one round trip per lending node} & \textbf{two sites, and three with the third simulated; ordinary fibre lines} & \textbf{the model's own head} \\
\bottomrule
\end{tabularx}
\end{table*}

\emph{What.} Models that a node holds whole, on the largest cards that a site's supply and budget allow. A small card gives \shOneLo{} to \shOneHi\,\% of a large one per request (median \shOneMed\,\%) and small cards add up to it as replicas (\rqn{6}); a mixture of experts brings a larger model to a small card, 35 billion parameters at \qfSoneTps{} tokens/s on 16\,GB (\appModels{}); the nodes with large cards returned the most per kWh (\rqn{8}).

\emph{How.} Whole models on each card; a second card or a neighbour on the LAN for what one card cannot hold; across sites, replicas, each session kept on its replica, and a split only when gigabytes would otherwise fall to a processor (\rqn{1}, \rqn{7}). A router that counts capacity (\rqn{3}), the two relations to plan a placement (\rqn{5}), and nodes kept loaded, with their power treated as adjustable (\rqn{4}). A tenant can take a node whole or card by card, and the relations give either: its cards' tokens/s add, and its draw is a floor and so much a card at work, a floor that the more cards at work share (\appModels{}).

\Needspace{8\baselineskip}
\section{Related Work}\label{sec:related}
\subsubsection{One model across machines} A model divides between machines \emph{by layers}, each machine holding a contiguous block and passing a token's activations on~\cite{huang2019gpipe}, or \emph{inside layers}, which needs an exchange for every layer~\cite{shoeybi2019megatron} and on an operator's wide-area network worked within a single hop, where a split by layers kept working beyond it~\cite{parra2026inferslice}. We split by layers. Petals serves a model from volunteers who each hold some blocks, reached across the internet~\cite{borzunov2023petals,borzunov2023distributed}, and BloomBee extends it and measures it between three places in North America~\cite{chen2026bloombee}; EXO joins the devices of one owner~\cite{exo,exo2024benchmarks}; prima.cpp~\cite{li2026prima} and Kafila~\cite{rangwala2026kafila} plan the split for the unequal machines of a home or of a trusted group; SwarmLLM~\cite{swarmllm} and Mesh-LLM~\cite{meshllm} are open projects that split models between machines shared over the internet. Our engine lends a remote GPU to a main node through its stock backend~\cite{llamacpp}. Table~\ref{tab:related} places this work among the closest of these: its hardware, engine and split are ordinary, and what differs is that a third party houses every node, and a marketplace rents it out, and that the path between sites is a relay which also carries its tenants.

\subsubsection{What a split costs} The time of a token across a split is the compute of every device plus the latency of every link, $T=\sum_{d}T_d+\sum_{\ell}\mathrm{RTT}_{\ell}$. Petals found single-stream generation bound by latency~\cite{borzunov2023distributed}; EXO reported that adding devices lowers the speed of one request and raises total throughput, and writes that sum~\cite{exo2024benchmarks,exo2025placement}; it is the cost model of schedulers for unequal and distant GPUs~\cite{jiang2024hexgen,mei2025helix,sun2025optimizing} and of recent decentralised engines~\cite{song2025dsd,chen2026bloombee,rangwala2026kafila}, validated to within 2.4\,\% on one real link~\cite{cunningham2026split} and swept under injected delay~\cite{berenbaum2026shards}. Others have also shown that the prompt is what loads the link~\cite{jin2025molink,jin2026feasibility}, that pipelining buys throughput and not latency~\cite{li2023alpaserve,wu2025deserve}, and that splits belong inside a site and replicas across sites~\cite{jiang2024hexgen,parra2026inferslice}. Our measurements confirm each on ordinary fibre lines, a relay, consumer GPUs and a stock engine, and give the rule's constants on this pool (Equation~\ref{eq:line}): $\lawC+\lawK\cdot\mathrm{RTT}$\,ms per token, within \lawRealPct\,\% on real links across two and three sites.

\subsubsection{Scaling relations} A card generates at most $B/W$ tokens/s, its memory's rate over the gigabytes of weights~\cite{pope2022efficiently,kapoulkine2024speed}, and engines reach from a quarter to nearly all of that bound~\cite{kapoulkine2024speed,qiu2026gguf}. Adding a fixed time, $T=\tau+W/B$ (one card's case of Equation~\ref{eq:time}), is in a model of decoding validated on data-centre GPUs~\cite{davies2025liminal}, and the form is Hockney's~\cite{hockney1982characterization,hockney1993parkbench,hockney1994communication}. The same bytes over a rate price each stage of a split~\cite{jiang2024hexgen,rangwala2026kafila,exo2025placement} and each unit of a hybrid of processor and GPU~\cite{song2024powerinfer}, and the break-even between a node's processor and a distant card, about \mdBreakGb\,GB through our relay, is a rule of thumb in an open project's notes~\cite{swarmllm}. Erdil's inverse square root law covers a model cut across chips that compute at once~\cite{erdil2025inference,pope2022efficiently}. For energy, three relations of 2026 carry the word «law» in their title~\cite{chen2026onew,niu2026tokenenergy,pizzini2026simple}; the nearest to ours, the token-energy law, covers the GPU boards of one node. Others have measured that energy follows time on single H100 and H200 cards~\cite{vellaisamy2026characterization}, and that devices which wait for a straggler spend their static power is noted inside one server~\cite{chung2026joules}. Section~\ref{sec:scaling} adds the composition and its fit to every run: constants tied to each card's specified rate and to the engine's own count of graph nodes, one account across the boundary between nodes and the one between GPU and processor, and energy at the wall with the waiting node counted.

\subsubsection{Drafting ahead, and the transport} In speculative decoding a drafter proposes several tokens and the full model verifies them in one pass~\cite{stern2018blockwise,leviathan2023fast,chen2023accelerating}; models now ship their drafter as a multi-token head~\cite{gloeckle2024better,deepseek2024v3}, which our engine takes as a built-in draft model since May 2026~\cite{llamacpp22673}. Across nodes a verifying pass costs one round trip whatever the number of tokens it confirms, as observed with injected latency~\cite{song2025dsd} and, on real links, in a few reports~\cite{cunningham2026split,swarmllm,exo}; ours is an independent measurement with a stock engine, and with large batches the payload of a pass can outgrow the trips it saves~\cite{chen2026bloombee}. TCP shrinks the window of a connection that has paused~\cite{rfc5681,rfc6298,rfc2861,linuxipsysctl}, a scheme since superseded for request--response traffic~\cite{rfc7661}, whose cost is on record between distant clusters~\cite{matsuda2005tcp} and that others have raised for splits~\cite{swarmllm,berenbaum2026shards}; Section~\ref{sec:transport} isolates it with a controlled measurement.

\subsubsection{Other people's machines, where energy is} Running guest work on machines while their primary users do not goes back to Condor~\cite{litzkow1988condor}; volunteer computing~\cite{anderson2020boinc}, harvested cloud capacity~\cite{ambati2020harvest,miao2024spotserve} and platforms in people's homes~\cite{sundaresan2014bismark} do it at scale, and a tunnel confined to a set of containers is a property of WireGuard~\cite{donenfeld2017wireguard}. This fleet combines them where the machine's primary user is a stranger's container. Others have built and metered servers on local renewable generation~\cite{goiri2013parasol,brain2022solar}; others have proposed moving compute to where renewable energy would go unused, for data centres~\cite{akoush2011freelunch,chien2015zccloud} and for private solar installations~\cite{martinez2022exploiting}, servers in homes are older still~\cite{valancius2009nano,liu2011datafurnace}, and for language models others have emulated inference at wind farms~\cite{reddy2026xwind}, simulated a split across solar devices~\cite{khoshsirat2024decentralized} and announced GPU nodes in homes~\cite{sunrun2026pilot,span2026xfra}. For the largest fleets their operators publish the energy of a request, counted with the machines that stand idle or spare and with cooling: a median of 0.24\,Wh for a text prompt at Google in 2025~\cite{elsworth2025google} and of 0.33\,Wh for a query at OpenAI in 2026, which allots GPU energy to requests by their tokens and notes that generation on site is a small fraction of what the sites that serve it draw~\cite{openai2026inference}. We add the wall power of every node over weeks of production, the energy of a token in each placement and the comparison with a large node of the same pool. Lowering a GPU's power limit trades little throughput for much power~\cite{mcdonald2022great,patel2023polca,mayr2026benchmarking}, and a cluster of 256 GPUs cut a quarter of its power for three hours at a utility's request~\cite{colangelo2025grid}; Section~\ref{sec:cap} measures that lever on a consumer card at its plug. Proposals to share what AI returns start from the centre~\cite{altman2021moore,zhu2023case}, and a basic income pays everyone, individually and without conditions~\cite{bien2026basic}; Section~\ref{sec:wealth} measures the other end, what a kWh returns to a node on a site's own electricity.

\Needspace{8\baselineskip}
\section{Scope and Future Work}\label{sec:limits}
\emph{Scope.} We measured inference and one adapter's fine-tuning on six nodes housed by two hosts, at two sites; we simulated a third site. Training beyond that and an adversarial evaluation of privacy remain future work. Each section states the limits of its own figures; four hold for all. One engine ran the model set: its tokens/s and tokens per kWh are that engine's, and a serving engine~\cite{kwon2023vllm} gives more (\appEngine{}), about \whDecodeOut~million generated tokens from a kWh on one card of the large node. A cell is 5 runs (3 for the longest prompt and the concurrent cells), which agree within \spreadMaxPct\,\% in tokens/s over \spreadCells{} cells, and \dyCells{} cells run again three days later came within \dyMaxPct\,\%. The plugs are consumer ones whose maker states no accuracy, and a lending node's draw estimated from its card's counter was \pgEstPct\,\% high where we checked it. The pool's unit is the makers' catalogue figure (\appRepro{}).

\emph{Future work.} Three studies would extend these measurements from six nodes to a pool of many hosts. The first is \emph{the return after hardware}. Section~\ref{sec:kwh} counts what the marketplace credited each node before its hardware, over weeks and for two hosts. The same count, kept over a node's service life and across many hosts, would give what a node returns to its host once we count its hardware, and how that return spreads among hosts. The second is \emph{operation at scale}. We operated six nodes, and one host put a node back in service alone (Section~\ref{sec:capacity}). A pool of a thousand nodes needs every host to do the same, upkeep with no one on site, and a router and relays of a size that Section~\ref{sec:relations} reaches only by sums. We would count the hours that each node is on offer and the operator's work per node. The third is \emph{a basic allocation of compute}. The pool's unit lets us state one in the same terms for everyone: PFLOPS-hours a year. We would size two such allocations: one for every citizen of the Union, as others have proposed for computing power~\cite{zhu2023case}, and one for every holder of a node. For each we would count the nodes, the energy and the sites that it requires.

\emph{Decentralised inference and training.} This pool split a model by layers with a stock engine and trained one adapter. The systems built to decentralise both are the comparison to run next, on the same nodes, plugs and relay: for inference, engines that serve a model from blocks held by volunteers~\cite{borzunov2023petals,chen2026bloombee}; for training, schedules for unequal GPUs on slow links~\cite{yuan2022decentralized}, pipelines that re-form when a peer leaves~\cite{ryabinin2023swarm} and replicas that synchronise once every few hundred steps~\cite{douillard2023diloco}. We would count each as we count here, in tokens per second and per kWh at the wall and in what it returns to a host, and the last three would say whether a pool of Micro-Nodes trains more than adapters.

\emph{Privacy.} Section~\ref{sec:privacy} counts what each host received; we have yet to evaluate it against an adversary. What a host that holds some of a model's layers rebuilds of a prompt from the activations it passes on, as attacks on collaborative inference already do~\cite{qu2025prompt,dong2025depth}; what the router and the relay learn from the timing and size of the traffic; and the enclaves that some accelerators support~\cite{nvidia2026confidential}, set beside partition on the cards that have them. In training, a host's data can stay in its building while only updates leave it, as in federated learning~\cite{mcmahan2017communication}; what those updates reveal belongs to the same evaluation.

\emph{Certification.} A company or a public administration asks for an audit before it sends its data anywhere, and a pool of Micro-Nodes would have to pass the ones that data centres pass: internationally, SOC~2's trust services criteria~\cite{aicpa2022tsc} and ISO/IEC~27001~\cite{iso2022iec27001}; in Europe, Germany's C5 catalogue for cloud services~\cite{bsi2020c5}, Spain's National Security Scheme (ENS), which binds the public sector and those who serve it~\cite{rd2022ens}, and the Union's scheme for cloud services, EUCS, still a candidate under the Cybersecurity Act~\cite{enisa2020eucs,eu2019cybersecurity}. These controls assume that the operator holds the building, the power and the network; at a Micro-Node the host holds them. What physical access, continuity and the host's own people mean then, and how to evidence them across a thousand sites, is a question of its own, and its answer decides which workloads such a pool may take.

\Needspace{8\baselineskip}
\section{Conclusion}\label{sec:conclusion}
We asked whether private Micro-Nodes, distributed and pooled, can compete with data centres and spread the energy, the data and the wealth that data centres concentrate. On a pool of \fleetNodes{} Micro-Nodes at two sites, a Micro-Node serves the models that its cards hold and trains an adapter for a small one. The nodes also add up as replicas. Ten unequal cards on five nodes and two sites served a 9B at \rlPoolTps{} tokens/s, \rlPoolPct\,\% of the sum of what each serves alone. The four large cards of one node served a 27B at \lrFourTwentySeven{} tokens/s. A model that no card holds runs faster with a second node on the LAN (the 70B: \mdSevOne{} tokens/s on one node, \mdSevLan{} with two). For the models in the model set, splitting a model that a card does hold costs a round trip per token: at most \mdLanLossHi\,\% of a request's speed on a LAN, \mdFarLossLo{} to \mdFarLossHi\,\% through the pool's relay. Between the same two sites, a split gives \dRemote{} tokens/s through the relay and \dpOptTps{} on the direct path. One request runs faster on a 96\,GB card: a small card gives \shOneLo{} to \shOneHi\,\% of its speed and two small nodes on a LAN \shLanLo{} to \shLanHi\,\%. A kWh buys the small nodes \shKwhLo{} to \shKwhHi\,\% of its tokens. Loaded as replicas, four small cards serve \shRepOverOne{} times what it serves. The Micro-Node that stands beside concentrated hardware is the one with large cards, and small ones join it as replicas. We can plan such a pool before it runs. Three constants per card and the round trips of each join give a token's time within \sfLooMed\,\% and the node's draw within \sfWattLooMed\,\%, in the median, for a model left out of the fit. On a 16\,GB card, files that the fit never used stood within \njSmallMed\,\% of it. On the three problems of concentration, the measurements say this.

\emph{Energy.} A Micro-Node stands behind a supply that already exists. Each node sits at a site with its own photovoltaic array, and the pool's ten GPUs drew at most \flSiteMax\,W together. A node is on offer within hours of its first login. Its idle floor is \flFloorLo{} to \flFloorHi\,\% of its energy, so a kWh buys more under load: up to \stNover{} times the tokens of one request (a 9B). Its power is adjustable too. On either card of a small node, a lower limit bought about a fifth more tokens per kWh for at most a twentieth of its speed. The node draws a fifth less. The change took about two seconds where we timed it. A 96\,GB card had no such margin. The array of the main site, read since November, supplied \pvmDirectPct\,\% of that site's draw directly in its first \pvmDays{} days. Over a year, a model of it (PVGIS) gives \eqArrayOver{} times what the nodes draw.

\emph{Privacy.} One node computes a model held whole, and the router divides a workload served as replicas among its nodes. No node served more than \dvNodeTwoHi\,\% of the tokens, and of the pool's two hosts one served \dvSiteALo{} to \dvSiteAHi\,\%. When we keep an agent's session on its replica, only that replica reads it, which is also the faster routing. We also sharded one request by tokens across three sites, the third simulated. No host then received more than two thirds of the prompt. This counts what each host received; it is not a test against an attacker.

\emph{Wealth.} Self-consumers feed much of what they generate into the grid. In Spain this was about 40\,\% in 2025, by the regulator's estimate, credited \krCreditLo{} to \krCreditHi\,\texteuro{} a kWh where a kWh bought costs \krPrice\,\texteuro. The share is half to two thirds in Italy, Germany and the Netherlands, and about a quarter in Portugal (Section~\ref{sec:kwh}). A kWh is worth more in a node. One that a retailer credits at \krCredit\,\texteuro{} as surplus returned \krLo{} to \krHi\,\texteuro{} when a rented node drew it: \krXLo{} to \krXHi{} times as much before hardware, earned where the node sits. The return follows the card. A kWh returned \krLargeLo{} to \krLargeHi\,\texteuro{} in the nodes with 96\,GB cards and \krSmallLo{} to \krSmallHi\,\texteuro{} in the small ones. A few large operators change where the money goes: in a large data centre, about half of what a tenant pays for an accelerator's hour is its operator's margin. Arag\'on's planned centres would sustain one job for every \dcMeurJobLoR{} to \dcMeurJobHiR~million\,\texteuro{} invested, and \dcJobsGwhLo{} to \dcJobsGwhHi{} jobs for each GWh that they draw in a year (Sections~\ref{sec:dcrevenue} to~\ref{sec:mnvsdc}). Rent is the first step. The platform means to carry it further with inference and agents on the same nodes (Section~\ref{sec:further}).

Those are the three terms of this paper's subtitle: a \emph{sustainable, private and wealth-spreading} alternative to macro data centres, each with a measurement behind it. The step is as wide as the work that fits a node. By number, most jobs do: over half ask for a single GPU. And in a leading laboratory, research and experiments take \wkResearch\,\% of its compute (Section~\ref{sec:argument}). The title names where they lead. When compute stands behind private meters, what it returns reaches those who house it. A pool that a roof with a socket and a router can join, carrying the largest cards its supply allows, is how sustainable compute can become a generator of universal basic income.

\setlength{\bibsep}{1pt plus 0.8pt minus 0.4pt}
\renewcommand{\bibfont}{\footnotesize}
\bibliography{platform-bibliography}

\FloatBarrier
\makeatletter\setlength\@fptop{0pt}\setlength\@fpsep{8pt}\setlength\@fpbot{0pt plus 1fil}\setlength\@dblfptop{0pt}\setlength\@dblfpsep{8pt}\setlength\@dblfpbot{0pt plus 1fil}\makeatother
\appfloats{A}
\Needspace{7\baselineskip}%
\section*{Appendix A: Reproducibility}\label{app:repro}
\addcontentsline{toc}{section}{Appendix A: Reproducibility}
\small

We generate every figure from the recorded outputs of its experiment, and we type no measured number into the text. For each experiment the research notebook keeps the client, the prompt text, the verbatim outputs and the analysis, and the paper's sources map each figure and table to its experiment. Captions mark what is estimated, emulated, modelled, fitted or taken from a catalogue or a publication. We read what Sections~\ref{sec:dcrevenue} to~\ref{sec:mnvsdc} take from others at its source in December 2026, at the primary one where a report gave another's figure. Tables~\ref{tab:split} to~\ref{tab:largerep} are the grids of runs behind Sections~\ref{sec:measure}, \ref{sec:levers}, \ref{sec:power} and~\ref{sec:large}, and Tables~\ref{tab:newfiles} and~\ref{tab:loo} the files and the models that Section~\ref{sec:scaling} asked its relations for: every placement, path and node, of which the text quotes the rows that carry its argument.

\begin{table*}[t]
\centering\sgtable\footnotesize
\caption{\textbf{One model, by placement.} Qwen3.8-27B at 4 bits, split by layers where a placement has several stages; the main node's configurations on consecutive rows. Medians of 3--5 runs, 128 generated tokens; first token for prompts of 36, 512 and 2{,}048 tokens. \emph{GPU W}: the cards' own counters.}\label{tab:split}
\begin{tabularx}{\textwidth}{@{}l Y l r r r r r r r r@{}}
\toprule
\tabhead & & & Tokens/s & With the & \multicolumn{3}{c}{First token (s)} & Tokens/s, & GPU & Tokens per \\
\tabhead Class & Placement & GPUs & per request & head & \thb 36 & \thb 512 & \thb 2{,}048 & 4 at once & W & kWh, GPUs \\
\midrule
\textbf{GPU-only} & SG3, one of its GPUs holds the model whole & {\scriptsize PRO\,6000} & 67.5 & 124--141 & 0.03 & 0.16 & 0.62 & 230 & 300 & 810{,}000 \\
\tabalt  & \sgsub{SG1}{AMD}, its GPU holds the model whole & {\scriptsize R9700} & 29.7 & 46--52 & 0.08 & 0.41 & 1.67 & 85 & 300 & 357{,}000 \\
\textbf{Intra-bus} & \textbf{GPU~+~GPU}: SG3, the model across its two GPUs & {\scriptsize 2\,$\times$\,PRO\,6000} & 72.2 & 127--144 & 0.03 & 0.14 & 0.40 & 235 & 443 & 586{,}000 \\
\tabalt  & \textbf{GPU~+~GPU}: \sgsub{SG2}{NVIDIA+AMD}, the model across its two cards & {\scriptsize 4080\,S\,+\,R9700} & 31.1 & -- & 0.07 & 0.35 & -- & 94 & 301 & 372{,}000 \\
 & \textbf{CPU~+~GPU}: \sgsub{SG1}{NVIDIA}, 10 layers on its CPU & {\scriptsize 4080\,S} & 13.0 & 18.3--20.5 & 0.19 & 0.37 & 1.45 & 42 & 97 & 484{,}000 \\
\tabalt \textbf{Intra-network} & SG0.25\,$\rightarrow$\,\sgsub{SG1}{NVIDIA} & {\scriptsize 3080, 4080\,S} & 35.3 & 60--67 & 0.07 & 0.51 & 1.65 & 106 & 389 & 327{,}000 \\
 & SG0.25\,$\rightarrow$\,\sgsub{SG1}{AMD} & {\scriptsize 3080, R9700} & 29.7 & 45--54 & 0.10 & 0.60 & 1.54 & 87 & 378 & 283{,}000 \\
\tabalt  & SG0.25\,$\rightarrow$\,\sgsub{SG2}{NVIDIA+AMD} & {\scriptsize 3080, 4080\,S\,+\,R9700} & 30.8 & -- & 0.09 & 0.55 & -- & 90 & 386 & 287{,}000 \\
\textbf{Inter-network} & SG0.5\,$\rightarrow$\,\sgsub{SG1}{NVIDIA} & {\scriptsize 5060\,Ti, 4080\,S} & 6.3 & 13.7--17.2 & 0.66 & 3.95 & 18.8 & 24 & 97 & 235{,}000 \\
\tabalt  & SG0.5\,$\rightarrow$\,\sgsub{SG1}{AMD} & {\scriptsize 5060\,Ti, R9700} & 6.1 & 12.8--15.8 & 0.24 & 3.08 & 19.0 & 21 & 111 & 198{,}000 \\
 & SG0.5\,$\rightarrow$\,\sgsub{SG2}{NVIDIA+AMD} & {\scriptsize 5060\,Ti, 4080\,S\,+\,R9700} & 6.3 & -- & 0.50 & 3.19 & -- & 21 & 148 & 153{,}000 \\
\tabalt  & \textbf{+\,intra-network}: SG0.5\,$\rightarrow$\,SG0.25\,$\rightarrow$\,\sgsub{SG1}{NVIDIA} & {\scriptsize 5060\,Ti, 3080, 4080\,S} & 6.3 & 13.3--17.1 & 0.24 & 3.26 & 18.0 & 24 & 194 & 117{,}000 \\
 & \textbf{+\,intra-network}: SG0.5\,$\rightarrow$\,SG0.25\,$\rightarrow$\,\sgsub{SG1}{AMD} & {\scriptsize 5060\,Ti, 3080, R9700} & 6.0 & 12.5--15.0 & 0.34 & 3.98 & 18.3 & 22 & 206 & 106{,}000 \\
\tabalt  & \textbf{+\,intra-network}: SG0.5\,$\rightarrow$\,SG0.25\,$\rightarrow$\,\sgsub{SG2}{NVIDIA+AMD} & {\scriptsize 5060\,Ti, 3080, 4080\,S\,+\,R9700} & 6.3 & -- & 0.57 & 3.37 & -- & 23 & 247 & 92{,}400 \\
 & \textbf{$\times$\,2}: SG0.5\,$\rightarrow$\,SG0.25\,$\rightarrow$\,\sgsub{SG1}{NVIDIA} & {\scriptsize 5060\,Ti, 3080, 4080\,S} & 3.6 & 3.8--5.2 & 2.10 & 9.44 & 38.6 & 6 & 175 & 74{,}600 \\
\midrule
\multicolumn{11}{@{}l}{\textcolor{sg_mute}{\emph{Controls, without the head: the model at 3 bits (every layer on a GPU) and the rerouted pair. One variant: inter-network~$\times$\,2 with one transport setting changed}}} \\
\textbf{GPU-only} & \sgsub{SG1}{NVIDIA}, the 3-bit model & {\scriptsize 4080\,S} & 46.1 & -- & 0.04 & 0.23 & 0.92 & 152 & 299 & 556{,}000 \\
\tabalt \textbf{Intra-network} & SG0.25\,$\rightarrow$\,\sgsub{SG1}{NVIDIA}, the 3-bit model & {\scriptsize 3080, 4080\,S} & 43.3 & -- & 0.07 & 0.50 & 1.71 & 134 & 396 & 394{,}000 \\
\textbf{Inter-network} & the \textbf{rerouted pair}: SG0.25\,$\rightarrow$\,\sgsub{SG1}{NVIDIA} & {\scriptsize 3080, 4080\,S} & 6.9 & -- & 0.20 & 3.17 & 18.6 & 26 & 170 & 146{,}000 \\
\tabalt  & \textbf{$\times$\,2} with TCP's restart after idle switched off & {\scriptsize 5060\,Ti, 3080, 4080\,S} & 3.8 & 8.5--10.2 & -- & 8.10 & -- & 14 & 176 & 76{,}800 \\
\midrule
\multicolumn{11}{@{}l}{\textcolor{sg_mute}{\emph{The inter-network pair again with the relay's limits lifted (22~November; Section~\ref{sec:nocap}, Table~\ref{tab:direct}): its cap, and then the relay itself}}} \\
\textbf{Inter-network} & \textbf{the cap lifted}: SG0.5\,$\rightarrow$\,\sgsub{SG1}{NVIDIA} & {\scriptsize 5060\,Ti, 4080\,S} & 6.5 & 12.6--17.4 & 0.31 & 2.42 & 10.2 & 25 & 100 & 235{,}000 \\
\tabalt  & \textbf{direct path}: SG0.5\,$\rightarrow$\,\sgsub{SG1}{NVIDIA}, no relay and no cap & {\scriptsize 5060\,Ti, 4080\,S} & 22.9 & 42--51 & -- & 0.58 & 2.03 & 80 & -- & -- \\
\midrule
\multicolumn{11}{@{}l}{\textcolor{sg_mute}{\emph{The same model at 16 bits, 54.7\,GB, which no card of the small nodes holds (Section~\ref{sec:big} and \appMakers{})}}} \\
\textbf{Intra-bus} & \textbf{CPU~+~GPU}: \sgsub{SG1}{AMD} alone, 26 layers on its CPU & {\scriptsize R9700} & 2.3 & -- & 1.55 & 1.84 & -- & -- & 71 & 116{,}000 \\
\tabalt \textbf{Intra-network} & SG0.25\,$\rightarrow$\,\sgsub{SG2}{NVIDIA+AMD}, every layer on a GPU & {\scriptsize 3080, 4080\,S\,+\,R9700} & 11.8 & -- & 0.12 & 0.60 & -- & 43 & 364 & 117{,}000 \\
\textbf{Inter-network} & \textbf{+\,intra-network}: SG0.5\,$\rightarrow$\,SG0.25\,$\rightarrow$\,\sgsub{SG1}{AMD} & {\scriptsize 5060\,Ti, 3080, R9700} & 4.4 & -- & 0.84 & 6.80 & 18.7 & 17 & 230 & 69{,}300 \\
\bottomrule
\end{tabularx}
\end{table*}
\begin{table*}[t]
\centering\sgtable\footnotesize
\caption{\textbf{Two sites, two paths, with the cap and without.} The inter-network pair of Table~\ref{tab:split} (the 27B) and of Table~\ref{tab:models} (the 70B) through the relay, with its cap lifted, with the transport changed as well (TCP's buffers raised and its restart after idle off, in the pilot network), and on a direct path, with the cap kept at each end and without it (\optName); the round trip as measured in each run. One request, medians. $^{\ast}$With the \sgsub{SG1}{AMD} as main node.}\label{tab:direct}
\begin{tabularx}{\textwidth}{@{}l Y r r r r r r r r@{}}
\toprule
\tabhead & & Round & Tokens/s & With the & \multicolumn{3}{c}{First token (s)} & 32 in flight,$^{\ast}$ & First token, prompt \\
\tabhead Model & Path between the two sites & trip (ms) & per request & head & \thb 36 & \thb 512 & \thb 2{,}048 & tokens/s & of 200{,}000 tokens$^{\ast}$ \\
\midrule
\textbf{27B, 4 bits} & through the relay, under its cap & 115 & 6.3 & 13.7--17.2 & 0.66 & 3.95 & 18.8 & 17.9 & 2\,h 54\,min \\
\tabalt  & through the relay, the cap lifted & 111 & 6.5 & 12.6--17.4 & 0.31 & 2.42 & 10.2 & 36.2 & 50\,min \\
 & through the relay, the cap lifted and the transport changed & 111 & 6.7 & -- & 0.30 & 1.52 & 7.52 & 41.6 & 34\,min \\
\tabalt  & direct, the cap kept at each end & 5.1 & 22.8 & 41--48 & 0.18 & 4.39 & 17.9 & -- & -- \\
 & \textbf{direct path}, no cap & 5.5 & 22.9 & 42--51 & -- & 0.58 & 2.03 & 119 & 9.9\,min \\
\tabalt  & \textcolor{sg_mute}{for reference: the \sgsub{SG1}{NVIDIA} alone, 10 layers on its CPU} & -- & 13.0 & 18.3--20.5 & 0.19 & 0.37 & 1.45 & -- & -- \\
\addlinespace[2pt]
\textbf{70B, 4 bits} & through the relay, under its cap & 115 & 4.55 & -- & -- & 13.9 & -- & -- & -- \\
\tabalt  & \textbf{direct path}, no cap & 5.4 & 10.0 & -- & -- & 1.76 & -- & -- & -- \\
 & \textcolor{sg_mute}{for reference: the \sgsub{SG1}{AMD} alone, 26 layers on its CPU} & -- & 3.41 & -- & -- & 1.93 & -- & -- & -- \\
\bottomrule
\end{tabularx}
\end{table*}
\begin{table*}[t]
\centering\sgtable\footnotesize\setlength{\tabcolsep}{3pt}
\caption{\textbf{Every node at the wall}, from its metered plug as the operating loop logged it, 3{,}230\,kWh in all; medians. \emph{GPUs' share}: what the driver's counters see of the wall's watts when busy. \emph{Idle floor}: the idle level over the hours on, as a share of the metered energy. \sgsub{SG1}{NVIDIA}: before and after its idle level rose (its floor: over all its days, then each). $^{\ddagger}$From 64 joint readings. \emph{Adapter trained}: Section~\ref{sec:finetune}'s job on every card of the node at once (italics: wall power estimated; $^{\circ}$node off that day).}\label{tab:wall}
\begin{tabularx}{\textwidth}{@{}l Y r r r r r r r r r r r r@{}}
\toprule
\tabhead & & Metered, & Energy, & \multicolumn{3}{l}{At the wall, W} & GPUs' share, & GPUs busy, & Idle floor, & \multicolumn{2}{l}{W per PFLOPS} & \multicolumn{2}{l}{Adapter trained} \\
\tabhead Class & GPUs & days & kWh & \thb idle & \thb busy & \thb most & busy, \% & \% of readings & \% of energy & \thb idle & \thb busy & \thb tokens/s & \multicolumn{1}{>{\columncolor{sg_solar_lt}[\tabcolsep][0pt]}r@{}}{M per kWh} \\
\midrule
SG7$^{\ddagger}$ & 4\,$\times$\,RTX PRO 6000 Max-Q & 81 & 1{,}285 & 201 & 1{,}455 & 1{,}832 & 58 & 80 & 29 & 29 & 212 & 25{,}666 & 60 \\
\tabalt SG3 & 2\,$\times$\,RTX PRO 6000 Max-Q & 48 & 327 & 112 & 715 & 908 & 73 & 42 & 38 & 33 & 208 & 13{,}331 & 61 \\
SG2 & 1\,$\times$\,RTX PRO 6000 Max-Q & 71 & 404 & 61 & 404 & 468 & 74 & 46 & 23 & 35 & 235 & --$^{\circ}$ & -- \\
\tabalt \sgsub{SG1}{NVIDIA} & 1\,$\times$\,RTX 4080 SUPER & 65 & 479 & 107, then 168 & 447 & 638 & 51 & 46 & 53 (34, then 54) & 197 & 532 & 3{,}582 & 30 \\
SG0.5 & 1\,$\times$\,RTX 5060 Ti & 84 & 296 & 36 & 249 & 375 & 70 & 64 & 22 & 95 & 656 & 1{,}785 & \emph{27} \\
\tabalt SG0.25 & 1\,$\times$\,RTX 3080 & 57 & 439 & 78 & 439 & 531 & 62 & 73 & 24 & 325 & 1{,}829 & 2{,}130 & 17 \\
\bottomrule
\end{tabularx}
\end{table*}
\begin{table*}[t]
\centering\sgtable\footnotesize
\caption{\textbf{A token at the wall, by placement.} One request at a time; under each class, the same placement with each configuration of the main node, at its metered plug. In italics, estimates: a lending node's wall power from its GPU's counter (\pgEstPct\,\% above the one plug read). $^{\S}$Measured the day before.}\label{tab:power}
\begin{tabularx}{\textwidth}{@{}>{\leftskip=0.9em}l Y r r r r r r@{}}
\toprule
\tabhead & & & \multicolumn{2}{l}{At the wall, W} & & \multicolumn{2}{l}{Tokens per kWh} \\
\tabhead \multicolumn{1}{@{}l}{Placement} & Nodes & Tokens/s & \thb main node & \thb lending nodes & GPUs, W & \thb GPUs only & \multicolumn{1}{>{\columncolor{sg_solar_lt}[\tabcolsep][0pt]}r@{}}{at the wall} \\
\midrule
\tabgroup\multicolumn{8}{@{}l@{}}{\textbf{GPU-only}} \\
the reference: one 96\,GB GPU$^{\S}$ & SG3 & 67.5 & 470 & -- & 300 & 810{,}000 & \textbf{517{,}000} \\
the model whole on the node's card & \sgsub{SG1}{AMD} & 29.4 & 465 & -- & 300 & 353{,}000 & \textbf{228{,}000} \\
control: the 3-bit model & \sgsub{SG1}{NVIDIA} & 46.2 & 467 & -- & 293 & 568{,}000 & \textbf{356{,}000} \\
\tabgroup\multicolumn{8}{@{}l@{}}{\textbf{Intra-bus}} \\
GPU~+~GPU, one maker$^{\S}$ & SG3 & 72.2 & 604 & -- & 443 & 586{,}000 & \textbf{430{,}000} \\
GPU~+~GPU, two makers & \sgsub{SG2}{NVIDIA+AMD} & 31.2 & 478 & -- & 92~+~209 & 374{,}000 & \textbf{235{,}000} \\
CPU~+~GPU & \sgsub{SG1}{NVIDIA} & 13.1 & 300 & -- & 92 & 510{,}000 & \textbf{156{,}000} \\
\tabgroup\multicolumn{8}{@{}l@{}}{\textbf{Intra-network}} \\
two nodes & SG0.25\,$\rightarrow$\,\sgsub{SG1}{NVIDIA} & 35.0 & 330 & \emph{316} & 181~+~171 & 357{,}000 & \emph{200{,}000} \\
two nodes & SG0.25\,$\rightarrow$\,\sgsub{SG1}{AMD} & 29.8 & 397 & \emph{277} & 151~+~236 & 274{,}000 & \emph{160{,}000} \\
two nodes & SG0.25\,$\rightarrow$\,\sgsub{SG2}{NVIDIA+AMD} & 30.9 & 430 & \emph{251} & 132~+~77~+~177 & 288{,}000 & \emph{160{,}000} \\
\tabgroup\multicolumn{8}{@{}l@{}}{\textbf{Inter-network}} \\
two sites & SG0.5\,$\rightarrow$\,\sgsub{SG1}{NVIDIA} & 6.5 & 216 & \emph{102} & 45~+~52 & 241{,}000 & \emph{73{,}000} \\
two sites & SG0.5\,$\rightarrow$\,\sgsub{SG1}{AMD} & 6.2 & 227 & \emph{95} & 38~+~75 & 196{,}000 & \emph{69{,}000} \\
two sites & SG0.5\,$\rightarrow$\,\sgsub{SG2}{NVIDIA+AMD} & 6.3 & 279 & \emph{90} & 33~+~47~+~68 & 154{,}000 & \emph{62{,}000} \\
\bottomrule
\end{tabularx}
\end{table*}
\begin{table*}[t]
\centering\sgtable\footnotesize\setlength{\tabcolsep}{3.6pt}
\caption{\textbf{Large cards as replicas, and loaded until they give no more.} As Table~\ref{tab:replicas}, on the \sg{7}: one server a card holding the whole model, or («one model») its layers divided across the cards in one process. Rates are end to end, the first token included, so with one request in flight they fall below the generation speeds of Tables~\ref{tab:models} and~\ref{tab:when}. \emph{W}, tokens per kWh and first token: at the lowest load of the row and at the one that gave the most. $^{\P}$Under the serving engine, the \svInkB{}B divided by tensors and the \svGlmB{}B by stages, in bursts of that many requests of 512 tokens; the last row at both nodes' plugs. $^{\S}$gpt-oss-120b, from the cells of \appModels{}: 30\,s on one card, 60\,s on the four.}\label{tab:largerep}
\begin{tabularx}{\textwidth}{@{}l Y r r r r r r r r r r r r r@{}}
\toprule
\tabhead & & \multicolumn{8}{c}{Tokens/s with requests in flight} & W at the & \multicolumn{2}{c}{Thousand tokens per kWh} & \multicolumn{2}{c}{First token (s)} \\
\tabhead Model & Served by & \thb 1 & \thb 4 & \thb 16 & \thb 32 & \thb 64 & \thb 128 & \thb 256 & \thb 512 & plug & \thb lowest & \thb at the most & \thb lowest & \multicolumn{1}{>{\columncolor{sg_solar_lt}[\tabcolsep][0pt]}r@{}}{at the most} \\
\midrule
\textbf{9B, 4 bits} & one card of the \sg{7} & 171 & 432 & 767 & 851 & 846 & 976 &  &  & 603--572 & 1{,}020 & 6{,}140 & 0.06 & 0.60 \\
\tabalt  & its four cards, a replica each &  & 695 & 1{,}722 &  & 3{,}030 & 3{,}319 & 3{,}359 & 3{,}801 & 1{,}605--1{,}470 & 1{,}560 & 9{,}310 & 0.05 & 0.61 \\
 & its four cards, one model & 186 & 472 & 932 &  & 1{,}262 & 1{,}261 &  &  & 884--909 & 758 & 5{,}130 & 0.05 & 0.15 \\
\addlinespace[2pt]
\tabalt \textbf{27B, 4 bits} & one card of the \sg{7} & 58 & 173 & 320 & 331 & 395 & 429 &  &  & 604--577 & 346 & 2{,}670 & 0.17 & 12.80 \\
 & its four cards, a replica each &  & 239 & 695 &  & 1{,}230 & 1{,}324 & 1{,}522 & 1{,}677 & 1{,}587--1{,}626 & 542 & 3{,}710 & 0.16 & 12.69 \\
\tabalt  & its four cards, one model & 67 & 200 & 411 &  & 565 & 532 &  &  & 878--1{,}006 & 274 & 2{,}020 & 0.15 & 0.57 \\
\addlinespace[2pt]
\textbf{70B, 4 bits} & one card of the \sg{7} & 25 & 71 & 137 & 169 &  &  &  &  & 592--590 & 152 & 1{,}030 & 0.42 & 3.77 \\
\tabalt  & its four cards, a replica each &  & 102 & 274 &  & 430 & 646 &  &  & 1{,}573--1{,}588 & 235 & 1{,}460 & 0.40 & 3.80 \\
\addlinespace[2pt]
\textbf{117B, 4 bits}$^{\S}$ & one card of the \sg{7} & 196 & 350 & 499 & 562 & 621 & 721 &  &  & 572--573 & 1{,}230 & 4{,}530 & 0.08 & 3.17 \\
\tabalt  & its four cards, a replica each &  &  &  &  &  &  &  & 2{,}720 & 1{,}541 &  & 6{,}350 &  & 0.90 \\
\addlinespace[2pt]
\textbf{26B, NVFP4}$^{\P}$ & one card of the \sg{7} & 165 & 411 & 932 & 1{,}249 & 1{,}710 &  &  &  & 578--575 & 1{,}010 & 10{,}600 & 0.04 & 1.20 \\
\tabalt  & its four cards, a replica each &  & 624 & 1{,}529 &  & 3{,}687 & 4{,}347 & 4{,}715 &  & 873--1{,}261 & 2{,}570 & 14{,}700 & 0.04 & 3.15 \\
 & its four cards, one model & 179 & 557 & 1{,}469 & 1{,}916 & 2{,}557 &  &  &  & 1{,}103--1{,}383 & 582 & 6{,}570 & 0.04 & 0.75 \\
\addlinespace[2pt]
\tabalt \textbf{753B, NVFP4}$^{\P}$ & its four cards and the \sg{3}'s two, one model & 26 & 67 & 125 & 185 & 255 &  &  &  & 1{,}545--2{,}072 & 62.0 & 443 & 0.64 & 9.68 \\
\bottomrule
\end{tabularx}
\end{table*}
\IfFileExists{tex/tab_newfiles.tex}{\begin{table*}[t]
\centering\sgtable\footnotesize\setlength{\tabcolsep}{5pt}
\caption{\textbf{The time relation asked for files outside its fit.} The model set's engine, options and request; tokens/s of one request; last column, the relation's time over the measured one, less one. \emph{Of the fit}: four files that the fit used, run again on a 96\,GB card of the \sg{3}, not the card whose runs it used. \emph{New}: files that no run of the fit used: dense models at precisions never served, made from their 4-bit files, and $^{\ddagger}$mixtures of experts, asked with the gigabytes that a token reads (the experts that it is routed to); counted by every byte held, the relation would give them 9.7 and 3.1 times the measured time. That card's clock is its median at work, its power limit 300\,W. The node's other card worked during four of the runs; three of those files, timed again with that card at another load, gave the same tokens/s within 0.34\,\%; we did not time Qwen4-35B-A3B at 4 bits again. $^{\S}$Under a later build of the engine, the model set's not reading the file; on the four files of the fit that build gave 0.0 to 2.8\,\% more. The three blocks after the first are of another day, with files made the same way at 2, 3 and 6 bits; three files of the fit, timed again on the \sg{0.5}'s card, gave their tokens/s of the fit within 0.4\,\%. The split's main node is the \sga's card, the \sg{0.5}'s lending through the relay (107\,ms that day; no clock is given); two splits of the fit ran 3.9 and 4.1\,\% slower that day too, a token's state taking 3 to 4\,ms more to cross than a small echo. $^{\P}$Its second run; the first ($-$14.2\,\%) met a bandwidth test on the relay. With these files on the \sga's card alone its node drew 483 to 490\,W at the plug, where the energy relation gives 465\,W (484\,W with a file of the fit that day).}\label{tab:newfiles}
\begin{tabularx}{\textwidth}{@{}l Y r r r r r r r@{}}
\toprule
\tabhead & & \multicolumn{2}{c}{Gigabytes} & Graph & Card's clock & \multicolumn{2}{c}{Tokens/s of one request} & Relation against \\
\tabhead & File & \thb on the card & \thb a token reads & nodes & at work, MHz & \thb by the relation & \thb measured & what we measured \\
\midrule
\multicolumn{9}{@{}l}{\emph{On one 96\,GB card of the \sg{3}, alone}} \\
Of the fit & Qwen3.5-2B at 4 bits & 1.3 & 1.3 & 1{,}443 & 2{,}235 & 511 & 523 & +2.3\,\% \\
\tabalt  & Qwen3.5-9B at 4 bits & 5.3 & 5.3 & 1{,}921 & 1{,}777 & 200 & 194 & $-$3.0\,\% \\
 & Qwen3.8-27B at 4 bits & 16.5 & 16.5 & 3{,}833 & 1{,}654 & 71.8 & 66.5 & $-$7.3\,\% \\
\tabalt  & Llama-3.3-70B at 4 bits & 41.9 & 41.9 & 2{,}649 & 1{,}462 & 33.1 & 28.6 & $-$13.6\,\% \\
\addlinespace[2pt]
New & Qwen3.5-2B at 2 bits & 1.0 & 1.0 & 1{,}443 & 2{,}268 & 584 & 549 & \textbf{$-$6.0\,\%} \\
\tabalt  & Qwen3.5-9B at 2 bits & 3.5 & 3.5 & 1{,}921 & 1{,}972 & 265 & 254 & \textbf{$-$4.2\,\%} \\
 & Qwen3.8-27B at 2 bits & 10.3 & 10.3 & 3{,}833 & 1{,}800 & 102 & 92.9 & \textbf{$-$9.3\,\%} \\
\tabalt  & Llama-3.3-70B at 2 bits & 26.0 & 26.0 & 2{,}649 & 1{,}545 & 51.3 & 44.8 & \textbf{$-$12.7\,\%} \\
 & Llama-3.3-70B at 3 bits & 33.8 & 33.8 & 2{,}649 & 1{,}470 & 40.4 & 34.6 & \textbf{$-$14.5\,\%} \\
\tabalt  & gpt-oss-120b at 4 bits$^{\ddagger}$ & 62.8 & 3.6 & 2{,}097 & 2{,}040 & 252 & 222 & \textbf{$-$11.8\,\%} \\
 & Qwen4-35B-A3B at 4 bits$^{\ddagger\S}$ & 20.8 & 3.3 & 5{,}420 & 2{,}302 & 161 & 174 & \textbf{+8.0\,\%} \\
\addlinespace[2pt]
\multicolumn{9}{@{}l}{\emph{On the \sg{0.5}'s card, alone}} \\
New & Qwen3.5-2B at 2 bits & 1.0 & 1.0 & 1{,}443 & 2{,}827 & 267 & 267 & \textbf{$-$0.1\,\%} \\
\tabalt  & Qwen3.5-4B at 2 bits & 1.9 & 1.9 & 1{,}921 & 2{,}812 & 153 & 148 & \textbf{$-$3.8\,\%} \\
 & Qwen3.5-9B at 2 bits & 3.5 & 3.5 & 1{,}921 & 2{,}812 & 96.5 & 98.3 & \textbf{+1.8\,\%} \\
\tabalt  & Qwen3.5-9B at 3 bits & 4.2 & 4.2 & 1{,}921 & 2{,}812 & 83.0 & 84.6 & \textbf{+1.9\,\%} \\
 & Qwen3.5-9B at 6 bits & 6.5 & 6.5 & 1{,}921 & 2{,}827 & 56.4 & 58.2 & \textbf{+3.3\,\%} \\
\tabalt  & Llama-3.1-8B at 2 bits & 3.0 & 3.0 & 1{,}065 & 2{,}812 & 120 & 119 & \textbf{$-$0.7\,\%} \\
 & Llama-3.1-8B at 3 bits & 3.8 & 3.8 & 1{,}065 & 2{,}767 & 97.5 & 97.3 & \textbf{$-$0.1\,\%} \\
\addlinespace[2pt]
\multicolumn{9}{@{}l}{\emph{Split between the \sga's card and the \sg{0.5}'s through the relay: gigabytes on the first + on the second}} \\
New & Qwen3.5-9B at 2 bits$^{\P}$ & 2.5 + 1.0 & 3.5 & 1{,}921 & -- & 8.55 & 8.15 & \textbf{$-$4.7\,\%} \\
\tabalt  & Qwen3.5-9B at 3 bits & 2.9 + 1.3 & 4.2 & 1{,}921 & -- & 8.45 & 8.06 & \textbf{$-$4.5\,\%} \\
 & Qwen3.5-9B at 6 bits & 4.4 + 2.1 & 6.5 & 1{,}921 & -- & 8.14 & 7.81 & \textbf{$-$4.1\,\%} \\
\tabalt  & Qwen3.8-27B at 2 bits & 7.1 + 3.2 & 10.3 & 3{,}833 & -- & 7.53 & 6.96 & \textbf{$-$7.5\,\%} \\
\addlinespace[2pt]
\multicolumn{9}{@{}l}{\emph{On the \sga's card, alone}} \\
New & Qwen3.5-9B at 2 bits & 3.5 & 3.5 & 1{,}921 & -- & 108 & 96.8 & \textbf{$-$10.4\,\%} \\
\tabalt  & Qwen3.5-9B at 3 bits & 4.2 & 4.2 & 1{,}921 & -- & 96.3 & 83.8 & \textbf{$-$13.0\,\%} \\
 & Qwen3.5-9B at 6 bits & 6.5 & 6.5 & 1{,}921 & -- & 70.5 & 69.5 & \textbf{$-$1.4\,\%} \\
\bottomrule
\end{tabularx}
\end{table*}}{}
\begin{table*}[t]
\centering\sgtable\footnotesize\setlength{\tabcolsep}{5pt}
\caption{\textbf{The two relations against runs of models we did not fit them to.} Each run's error is the relation's time between two tokens (or the main node's draw at its plug) against the measured one, as an absolute share of the measured. \emph{One model left out}: the constants refitted without any run of that run's model, then asked for it. Medians and maxima over the runs of each placement (Section~\ref{sec:bytes}). $^{\dagger}$The four placements with layers on the processor (alone, on a LAN, through the relay, two cards), of one to three runs each: the range of their medians.}\label{tab:loo}
\begin{tabularx}{\textwidth}{@{}Y r r r r@{}}
\toprule
\tabhead Placement & Runs & Fitted to every run, median\,/\,max & One model left out, median\,/\,max & Within a tenth, left out \\
\midrule
\multicolumn{5}{@{}l}{\emph{Time between two tokens of one request (Equation~\ref{eq:time})}} \\
One card, model whole & 57 & 3.2\,/\,16.7\,\% & \textbf{3.3\,/\,19.9\,\%} & 51 \\
\tabalt \quad of which one 96\,GB card & 17 & 5.5\,/\,16.7\,\% & \textbf{5.4\,/\,18.9\,\%} & 13 \\
Two cards of one node & 18 & 3.0\,/\,8.3\,\% & \textbf{4.7\,/\,25.2\,\%} & 16 \\
\tabalt Two nodes on a LAN & 17 & 3.1\,/\,8.7\,\% & \textbf{4.8\,/\,8.2\,\%} & 17 \\
Two sites, through the relay & 10 & 3.5\,/\,11.2\,\% & \textbf{3.5\,/\,11.2\,\%} & 9 \\
\tabalt Three nodes, relay and LAN & 8 & 4.2\,/\,8.1\,\% & \textbf{4.4\,/\,8.1\,\%} & 8 \\
Two cards and a lending node: LAN, relay, both & 4\,$\cdot$\,4\,$\cdot$\,4 & 1.7\,$\cdot$\,3.3\,$\cdot$\,4.0\,\% & \textbf{3.2\,$\cdot$\,3.7\,$\cdot$\,4.4\,\%} & 12 of 12 \\
\tabalt Part of the model on the processor$^{\dagger}$ & 8 & 0.3--6.4\,\% & \textbf{1.9--7.0\,\%} (at most 8.0) & 8 of 8 \\
\addlinespace[2pt]
\textbf{All runs} & \textbf{130} & \textbf{3.1\,/\,16.7\,\%} & \textbf{4.0\,/\,25.2\,\%} & \textbf{121} \\
\addlinespace[3pt]
\multicolumn{5}{@{}l}{\emph{The main node's draw at its plug (Equation~\ref{eq:energy})}} \\
Runs with 2.5\,GB or more on the main node's card & 46 & 1.1\,/\,12.6\,\% & \textbf{1.6\,/\,12.9\,\%} & 43 \\
\bottomrule
\end{tabularx}
\end{table*}

\textbf{Engines.} llama.cpp, build b12359, in its published binaries for each maker's libraries, with four slots in a context of 16{,}384 tokens; the looped mixture of experts, Inkling-2-Mini, under a later build (b12676) at 4 bits, and Qwen4-35B-A3B with four files of the fit under b12977 (Table~\ref{tab:newfiles}); the two models in NVFP4 under vLLM~0.34.0rc1, each series served twice and the second reported.
\textbf{Models.} Qwen3.8-27B (64 layers) at 4 bits (17.4\,GB), at 3 bits (13.4\,GB, the control) and at 16 bits (54.7\,GB). The model set adds the Qwen family at 4, 8 and 16 bits and Llama-3.3-70B at 4 bits; the relations' fit, seven other models of 3B to 32B as well; \appModels{}, gpt-oss-120b in the engine authors' 4-bit conversion (\pmGoGb\,GB). Section~\ref{sec:scaling}'s test adds Qwen4-35B-A3B~\cite{qwen4moe} at 4 bits and five dense files at 2 and 3 bits, made on the node from the model set's 4-bit files. Every file downloaded at a pinned revision, checked against its published checksum.
\textbf{Workload.} Streaming completions, greedy, the prompt cache off: prompts of exactly 36, 512 and 2{,}048 tokens cut from a public-domain text at a different offset for every repetition, and 128 generated tokens; medians of the runs of a cell, after a warm-up. We send \emph{requests in flight} at the same instant and time them to the group's last token. \emph{Replicas}: one server per card and a client that keeps a number of requests in flight for 40\,s (the last 30 counted), each sent to the replica with fewest in flight; in the pools of Section~\ref{sec:relations} and \appModels{}, for 60\,s (the last 50 counted), each unit held at its own number. \emph{Long prompts}: one slot of \lpContext{} tokens, 16 generated tokens.
\textbf{The path.} The cap is a token bucket of \capMib\,MiB/s on the relay, shared by every pair of the pilot; lifted, it stood at 200\,MiB/s. The transport's two settings (TCP's restart after idle off; buffers up to 64\,MiB) apply inside the pilot network only.
\textbf{Power.} We read each node's metered plug twice a second; a window runs from the first to the last token of a group of requests, and tokens per kWh are the generated tokens per second over its mean watts. We compute a lending node's wall power from its GPU's counter with that node's own relation over weeks of production. The power limit's three curves: the \sgn's of 16 November, three repetitions a limit; the other two of 3 December, five counted a limit, the 96\,GB card after three minutes of load. The array's model is the PVGIS hourly series (30\,kWp, fixed optimal tilt, 14\,\% losses, SARAH3, 2023) with a battery of 30\,kWh at 90\,\% round trip.
\textbf{The unit.} A node's PFLOPS are its maker's catalogue figure for sparse FP8 where the maker publishes one (the RTX~4080~SUPER; a peak 8-bit figure for the AMD card~\cite{smith2025r9700}). We derive three cards' figures from the catalogue: the RTX~5060~Ti at half its sparse FP4 figure; the RTX~3080 at its sparse FP16 figure; and the RTX~PRO~6000 Max-Q at 1.72, the platform's registry value, 2\,\% below half the maker's sparse FP4 figure (3{,}511\,TFLOPS)~\cite{nvidia2026rtxpro}. The classes thus mix precisions, and part of the \krWpfSpread-fold spread in W per PFLOPS is the unit's: we read speed from the measurements (loaded with the 9B, the \sg{0.25}'s card gives \rpZmost{} tokens/s and the \sg{1}'s AMD card \rpAmost). We read Table~\ref{tab:fleet} on the nodes (the \sg{2} and the \sg{7}, from an earlier record); its rates are nominal.
\textbf{What a kWh returned.} For each node, the whole UTC days of its metered plug up to 13~November, the energy of the plug's counter in those days and what the marketplace's account credited for that machine over them, in dollars turned into euros at the mean of the European Central Bank's reference rates of those days~\cite{ecb2026eurofxref}. The notebook holds the ratios; the amounts stay with the operator.

\FloatBarrier

\appfloats{B}
\onecolumn\makeatletter\global\@colht\textheight\global\@colroom\textheight\global\vsize\textheight\makeatother\setlength{\multicolsep}{3pt plus 2pt}
\begin{appwide}\begin{table*}[t]
\centering\sgtable\footnotesize\setlength{\tabcolsep}{3.5pt}
\caption{\textbf{The node with both cards, model by model.} One server process holding the RTX~4080~SUPER and the Radeon AI~PRO R9700; one request, medians. \emph{GB on}: the weights on each card and in system memory. \emph{Tokens/s}: the NVIDIA card alone (a pentagon), the AMD card alone (a diamond), both (the two-tone disc) and both over the AMD card alone ($\times$); \emph{Four}: four requests at once. \emph{W} and tokens per kWh: at the node's plug. \emph{With lending nodes}: over the LAN, through the relay, and both. $^{\dagger}$Part in system memory. $^{\ddagger}$A mixture of experts. $^{\S}$Measured the night before with the AMD card only.}\label{tab:sgtwo}
\begin{tabularx}{\textwidth}{@{}Y r r r r r!{\color{sg_mute!75!sg_paper}\vrule width 0.5pt} r r r r!{\color{sg_mute!75!sg_paper}\vrule width 0.5pt} r r!{\color{sg_mute!75!sg_paper}\vrule width 0.5pt} r r!{\color{sg_mute!75!sg_paper}\vrule width 0.5pt} r r r@{}}
\toprule
\tabhead & & & \multicolumn{3}{l!{\color{sg_mute!75!sg_paper}\vrule width 0.5pt}}{GB on} & \multicolumn{4}{l!{\color{sg_mute!75!sg_paper}\vrule width 0.5pt}}{Tokens/s per request} & & & \multicolumn{2}{l!{\color{sg_mute!75!sg_paper}\vrule width 0.5pt}}{Thousand tokens per kWh} & \multicolumn{3}{l}{With lending nodes, tokens/s} \\
\tabhead Model & Bits & GB & \thb NVIDIA & \thb AMD & \thb CPU & \thb \mdmark[2.4pt]{pentagon*} & \thb \mdmark[2.4pt]{diamond*} & \thb \twmark & \thb $\times$ & Four & W & \thb \mdmark[2.4pt]{diamond*} & \thb \twmark & \thb \mdmark[1.7pt]{*} & \thb \mdmark[1.9pt]{square*} & \multicolumn{1}{>{\columncolor{sg_solar_lt}[\tabcolsep][0pt]}r@{}}{\mdmark[2.4pt]{triangle*}} \\
\midrule
\mbox{\mdchip{mdl_q08}~Qwen3.5-0.8B} & 4 & 0.55 & 0.13 & 0.42 & -- & 511 & 256 & 287 & 1.12 & 765 & 443 & 2{,}260 & 2{,}340 & 240 & 8.29 & 8.23 \\
\addlinespace[1.5pt]
\tabalt \mbox{\mdchip{mdl_q2}~Qwen3.5-2B} & 4 & 1.32 & 0.34 & 0.98 & -- & 331 & 210 & 232 & 1.11 & 570 & 502 & 1{,}550 & 1{,}670 & -- & -- & -- \\
\addlinespace[1.5pt]
\mbox{\mdchip{mdl_q4}~Qwen3.5-4B} & 4 & 2.87 & 0.88 & 1.99 & -- & 172 & 126 & 136 & 1.08 & 326 & 534 & 911 & 908 & -- & -- & -- \\
\addlinespace[1.5pt]
\tabalt \mbox{\mdchip{mdl_q9}~Qwen3.5-9B} & 4 & 5.33 & 1.68 & 3.64 & -- & 108 & 84.1 & 90.1 & 1.07 & 215 & 554 & 620 & 584 & -- & -- & -- \\
 & 16 & 15.9 & 5.19 & 10.7 & -- & -- & 34.7 & 35.8 & 1.03 & 118 & 440 & 258 & 293 & -- & -- & -- \\
\addlinespace[1.5pt]
\tabalt \mbox{\mdchip{mdl_q27}~Qwen3.8-27B} & 3 & 12.4 & 4.21 & 8.23 & -- & 46.1 & 36.2 & 38.1 & 1.05 & 91.1 & 482 & 267 & 285 & -- & -- & -- \\
\bottomrule
\end{tabularx}
\end{table*}\end{appwide}
\begin{multicols}{2}
\Needspace{7\baselineskip}%
\section*{Appendix B: NVIDIA and AMD in One Node}\label{app:makers}
\addcontentsline{toc}{section}{Appendix B: NVIDIA and AMD in One Node}
\small

We measured one node, the \sg{1}, with cards of two makers in the same machine and at the same metered plug: an RTX~4080~SUPER (NVIDIA, 16\,GB), a Radeon AI~PRO R9700 (AMD, 32\,GB), and both at once, by the catalogue an \sg{2} of \twPf{} PFLOPS and \twMemGb\,GB (Table~\ref{tab:sgtwo}). The body uses the three configurations as main nodes of the pool (Table~\ref{tab:split}).\label{sec:makers}

\emph{Each card alone.} With the \cdFiles{} models that both hold, the NVIDIA card is \cdRatioLo{} to \cdRatioHi{} times faster per request and draws less: with one request and a model of 2.5\,GB or more, \cdWallN\,W at the node's plug against \cdWallA\,W, a kWh buying \cdKwhLo{} to \cdKwhHi{} times the tokens. The AMD card's 32\,GB hold the reference model (Qwen3.8-27B at 4 bits) whole, \amdOne{} tokens/s in the model set's run (Table~\ref{tab:models}; 29.4 in this table's session) where the NVIDIA card left \cpuLayers{} layers to the processor. Fine-tuning (Section~\ref{sec:finetune}), the AMD card trains at \ftRateA{} tokens/s and the NVIDIA card at \ftRateNSub{} on one code path, the library's forward substitution for a triangular system that PyTorch's build for AMD cards otherwise solves on the host (\ftRateADef{} tokens/s, \ftSolvePct\,\% of the host's time in that solver); both at once, each on its faster path, \ftBothRate{} at \ftBothWall\,W.

\emph{Both cards in one process.}\label{sec:sgtwo} The CUDA build's backend library, placed beside those of the ROCm build, is loaded by the same server, which splits a model across both cards by layers as across two cards of one maker~\cite{llamacppmultigpu}; the practice reported for two makers is Vulkan~\cite{llamacpp11004,mindstudio2026vulkan}. \emph{The second card is for what the first cannot hold}: the 70B at 4 bits, whole on the two, gives \twSevTps{} tokens/s, \twSevOver{} times the node with one card, and the 27B at 16 bits, \twSixCpuGb\,GB of it left to the processor, \twSixTps, \twSixOver{} times; for the \twHeldN{} dense models that the AMD card holds whole (the table gives the model set's files among them), the pair gives \twGainLo{} to \twGainHi{} times that card alone. Made a trip on purpose over the loopback interface, the join between the two cards costs at most \twRpcMs\,ms per token, where a lending node on the LAN costs \srLanMs\,ms: what the pool pays for a lending node is the trip. At the wall the pair draws \twWallLo{} to \twWallHi\,W with one request.

\normalsize

\end{multicols}
\FloatBarrier\clearpage

\appfloats{C}
\begin{appwide}\begin{table*}[t]
\centering\sgtable\footnotesize\setlength{\tabcolsep}{4.2pt}
\caption{\textbf{Three engines on the same cards, models and paths.} The model at 16 bits, whole on one card or split by layers between two, under gLLM, the model set's engine (llama.cpp) and, on the large nodes, the serving engine (vLLM); marks as in Figure~\ref{fig:links}; medians. Tokens/s of one request and, end to end, with 16 and 32 requests in flight; first token of a prompt of 4{,}096 tokens; \emph{W} and thousand tokens per kWh at the plugs with 32 in flight. $^{\ast}$A delay added on the pair's link; the small pair's relay rows are its link sent through the relay. $^{\dagger}$In two stages its answers with this model depend on what its second stage served before (see the text).}\label{tab:engines}
\begin{tabularx}{\textwidth}{@{}l Y r l r r r r r r r@{}}
\toprule
\tabhead & & Round trip & & One & \multicolumn{2}{c}{In flight} & First & kB per & W at the & Thousand tokens \\
\tabhead Model & Placement & (ms) & Engine & request & \thb 16 & \thb 32 & token (s) & prompt token & plugs & per kWh \\
\midrule
\multicolumn{11}{@{}l}{\emph{The \sgsub{SG1}{NVIDIA}'s card and the SG0.25's}} \\
\textbf{Qwen3-4B} & \mdmark[2.2pt]{diamond*}~GPU-only &  & gLLM & 78.5 & 745 & 1{,}062 & 0.35 &  & 441 & 8{,}669 \\
 &  &  & llama.cpp & 79.3 & 411 & 781 & 0.40 &  & 381 & 7{,}373 \\
\tabalt  & \mdmark[2.2pt]{*}~intra-network & 0.7 & gLLM & 72.6 & 555 & 738 & 0.83 & 11.6 & 726 & 3{,}660 \\
\tabalt  &  &  & llama.cpp & 74.6 & 288 & 418 & 1.38 & 28.9 & 476 & 3{,}157 \\
 & \mdmark[2.2pt]{square*}~inter-network, direct$^{\ast}$ & 5.9 & gLLM & 54.1 & 477 & 663 & 0.84 & 11.6 & 707 & 3{,}380 \\
 &  &  & llama.cpp & 54.5 & 249 & 376 & 1.42 & 29.0 & 467 & 2{,}915 \\
\tabalt  & \mdmark[2.2pt]{square*}~inter-network, relay & 110 & gLLM & 8.05 & 102 & 160 & 2.48 & 11.6 & 559 & 1{,}033 \\
\tabalt  &  &  & llama.cpp & 7.89 & 42.5 & 76.4 & 9.45 & 29.0 & 378 & 723 \\
\textbf{Qwen3-8B} & \mdmark[2.2pt]{*}~intra-network & 0.7 & gLLM & 42.6 & 327 & 281 & 1.38 & 18.5 & 765 & 1{,}324 \\
 &  &  & llama.cpp & 42.2 & 189 & 277 & 2.08 & 42.7 & 505 & 1{,}973 \\
\tabalt  & \mdmark[2.2pt]{square*}~inter-network, direct$^{\ast}$ & 5.9 & gLLM & 35.1 & 301 & 262 & 1.39 & 18.5 & 747 & 1{,}245 \\
\tabalt  &  &  & llama.cpp & 34.9 & 170 & 260 & 2.07 & 42.7 & 491 & 1{,}904 \\
 & \mdmark[2.2pt]{square*}~inter-network, relay & 110 & gLLM & 7.42 & 81.5 & 65.8 & 4.37 & 18.5 & 573 & 413 \\
 &  &  & llama.cpp & 7.25 & 33.8 & 56.8 & 12.36 & 42.8 & 385 & 532 \\
\addlinespace[3pt]
\multicolumn{11}{@{}l}{\emph{One 96\,GB card of the SG7 and one of the SG3}} \\
\tabalt \textbf{Qwen3.8-27B} & \mdmark[2.2pt]{diamond*}~GPU-only &  & gLLM & 26.8 & 275 & 402 & 0.90 &  & 649 & 2{,}218 \\
\tabalt  &  &  & llama.cpp & 27.7 & 143 & 260 & 1.34 &  & 610 & 1{,}526 \\
\tabalt  &  &  & vLLM & 25.8 & 283 & 414 & 0.90 &  & 602 & 2{,}479 \\
 & \mdmark[2.2pt]{*}~intra-network & 1.1 & gLLM$^{\dagger}$ & 27.2 & 216 & 289 & 2.02 & 22.7 & 989 & 1{,}051 \\
 &  &  & llama.cpp & 27.6 & 105 & 170 & 3.19 & 52.3 & 786 & 776 \\
 &  &  & vLLM & 27.7 & 228 & 331 & 2.05 & 22.8 & 1{,}032 & 1{,}154 \\
\tabalt  & \mdmark[2.2pt]{square*}~inter-network, direct$^{\ast}$ & 6.3 & gLLM$^{\dagger}$ & 23.9 & 205 & 283 & 1.96 & 22.8 & 1{,}045 & 978 \\
\tabalt  &  &  & llama.cpp & 24.2 & 141 & 165 & 3.16 & 52.4 & 757 & 787 \\
\tabalt  &  &  & vLLM & 24.4 & 215 & 325 & 1.95 & 22.9 & 1{,}034 & 1{,}120 \\
 & \mdmark[2.2pt]{square*}~inter-network, relay$^{\ast}$ & 113 & gLLM$^{\dagger}$ & 6.77 & 86.7 & 144 & 2.08 & 22.7 & 909 & 570 \\
 &  &  & llama.cpp & 6.76 & 40.8 & 88.2 & 4.00 & 52.4 & 656 & 484 \\
 &  &  & vLLM & 4.40 & 62.3 & 63.6 & 2.14 & 22.9 & 687 & 333 \\
\bottomrule
\end{tabularx}
\end{table*}\end{appwide}
\begin{multicols}{2}
\Needspace{7\baselineskip}%
\section*{Appendix C: Other Engines}\label{app:engine}
\addcontentsline{toc}{section}{Appendix C: Other Engines}
\small
We repeated the split by layers of Section~\ref{sec:split} with gLLM~\cite{guo2025gllm}, an engine built for pipeline parallelism across machines, beside the model set's engine and with the same client: on two small cards with two models that both engines read there, Qwen3-4B and Qwen3-8B, and on the large cards with the reference model, Qwen3.8-27B, at 16 bits (\bigGb\,GB), which only a 96\,GB card holds, beside the serving engine too (Table~\ref{tab:engines}). \emph{Per request the engines give the same tokens/s}: gLLM and the model set's engine within about \egOnePct\,\% of each other on every path, each paying one round trip per token, so that the relation of Section~\ref{sec:split} holds for an engine we did not calibrate it with; one large card gives \egBigCardG, \egBigCardL{} and \egBigCardV{} tokens/s under gLLM, the model set's engine and the serving engine, and through the emulated relay the serving engine's pipeline pays \egBigVTrips{} round trips per token, \egBigRelayV{} tokens/s against \egBigRelayG. \emph{With requests in flight an engine that batches gives more}: both stages work at once and the requests share each trip, \egLoadLo{} to \egLoadHi{} times the tokens/s of the model set's engine under gLLM with 16 in flight, a first token of 4{,}096 tokens \egFirstLo{} to \egFirstHi{} times sooner with \egBytesLo{} to \egBytesHi{} times fewer bytes on the link, and \egWattLo{} to \egWattHi\,W more at the two plugs, its cards never idle; on the large cards a kWh buys \egBigKwhLo{} to \egBigKwhHi{} times the tokens with 32 in flight, while with Qwen3-8B split across two small nodes it buys 0.65 to 0.78 times those of the model set's engine, its tokens/s falling from 16 to 32 in flight.

gLLM ran on the small cards as published but for six lines of its start-up across machines. The large cards are of a generation that its prefill kernel leaves out: there those rows went through a portable kernel, a hundred lines more, and so served it answers on one card as the reference implementation does. In two stages its answers with the reference model, whose layers carry a recurrent state, depend on what its second stage served before; the table gives its rates. It reads neither Inkling-2-Mini nor GLM-5.3, whose architectures and format it does not carry. We keep both changes with the experiments.

\normalsize

\end{multicols}
\FloatBarrier\clearpage

\appfloats{D}
\begin{appwide}\begin{figure*}[t]
\centering
\input{tex/fig_poolmodels.tex}
\caption{\textbf{The pool as it grows, with more models, and the cards that serve one together}. (a)~to~(c): Figure~\ref{fig:compose}(b) again, every unit held at its own number of requests in flight, one server a card. A \emph{unit} serves one replica: a card that holds the model whole or, where no card of a node does, cards joined into one. A point is the pool after the units named beside it joined; a ring, a unit measured apart. The dashed line is a pool of one unit by the sum, read at \rlScale{} PFLOPS: past the pool's last point nothing on it is a measurement. (d)~to~(f): the cards that serve a model together, apart from the pool, as a card or a node joins them, with the placements' marks (Figure~\ref{fig:links}). Where the cards hold the whole model the engine still keeps under 1\,GiB in system memory; in (e), where the \sg{0.5} lends alone, we placed whole layers by hand. SG2$'$ is the \sg{1} with both its cards (\sgb).}\label{fig:poolmodels}
\end{figure*}
\end{appwide}
\begin{multicols}{2}
\Needspace{7\baselineskip}%
\section*{Appendix D: The Pool as It Grows, Model by Model}\label{app:models}
\addcontentsline{toc}{section}{Appendix D: The Pool as It Grows, Model by Model}
\small
The pool of Figure~\ref{fig:compose}(b) grew again, the same way, with three more models (Figure~\ref{fig:poolmodels}a--c): a 2B that every card holds; the 27B, which a card of 32\,GB or of 96\,GB holds; and gpt-oss-120b~\cite{gptoss120b}, a mixture of experts of \pmGoB{} billion parameters in \pmGoGb\,GB, which a 96\,GB card holds. GLM-5.3, which only the two large nodes' six cards hold together, stands beside them.

\emph{The sum holds where the cards are the limit.} With the 27B the pool gave \pmTwsPct\,\% of the sum of its units alone, each large card \pmTwsUse\,\% in use by its own counter. One server leaves such a card at \pmGoUse\,\% with gpt-oss-120b, \pmNineUse\,\% with the 9B and \pmTwoUse\,\% with the 2B, and the servers of one node then take from each other: \pmGoSixPct\,\% of the sum for the six large cards with the first, \pmTwoPct\,\% for the pool with the last. On one such card a second server added \pmNineTwoPct\,\% with the 9B, and three gave \pmTwoThreeTimes{} times one with the 2B: one server a card, as we served every pool here, is a floor for a large node with a small model.

\emph{The larger the model, the later the pool begins, and the less of it is the small nodes'}: \pmTwoSmall\,\% of its tokens/s with the 2B, \pmNineSmall\,\% with the 9B, \pmTwsSmall\,\% with the 27B and \pmGoSmall\,\% with gpt-oss-120b, which one 96\,GB card serves at \pmGoOne{} tokens/s with one request in flight and \pmGoCard{} with \pmGoCardN{} (Table~\ref{tab:largerep}) and the small nodes only joined into one unit.

\emph{A supporting node pays over a LAN, by what it takes out of system memory, and costs through the relay} (Figure~\ref{fig:poolmodels}e,f). gpt-oss-120b on the \sg{1}'s two cards leaves \pxGoBothMem{} of its \pmGoGib\,GiB there: \pxGoBothOne{} tokens/s per request, \pxGoBothLoad{} loaded. The \sg{0.25}'s card over the LAN takes \pxGoBothLanTook{} of them: \pxGoBothLanOne{} and \pxGoBothLanLoad. The \sg{0.5}'s card through the relay takes \pxGoBothFarTook: \pxGoBothFarOne{} and \pxGoBothFarLoad, one round trip a token; left to itself the engine put half a layer on that lender, several round trips a token, and a request got \pxGoAutoOne. The 27B on the \sg{1}'s NVIDIA card, a fifth of it on the processor, gains most from the \sg{0.25}'s: \pxTwsOne{} and \pxTwsLoad{} alone, \pxTwsLanOne{} and \pxTwsLanLoad{} together.

\emph{GLM-5.3 gains from how its cards are joined, not from one more} (Figure~\ref{fig:poolmodels}d). Five of the six hold it, a stage a card: \pxGlmFiveOne{} tokens/s per request, as with six, and \pxGlmFiveLoad{} loaded against \pxGlmSixLoad, the sixth card being room for more requests at once. As three pairs in tensor parallelism, a stage a pair, the six give a request \pxGlmPairOne, \pxGlmPairPct\,\% more, and \pxGlmPairLoad{} loaded. The \sg{0.5}'s card, the one small card that can, took the last layer and head as a seventh stage through the relay: \pxGlmSevenOne{} per request and \pxGlmSevenLoad{} with \pxGlmSevenN{} at once, a loaded step waiting some \pxGlmSevenTrips{} round trips. The LAN's smaller cards cannot: the engine has no kernel of this model's attention for them.

\end{multicols}
\FloatBarrier\clearpage

\begin{appwide}\begin{figure*}[t]
\centering
\input{tex/fig_qwen4pool.tex}
\caption{\looseness=-1 \textbf{One model on the pool, relation by relation, and a node taken in part}: Qwen4-35B-A3B at 4 bits, 512 tokens in and 128 out, under the model set's engine at a later build; we count a loaded cell over whole rounds of its requests. (a)~The nodes whose card holds the model that add up to a number of PFLOPS, whole or with so many of their cards at work; a small square is a card of the node, filled when it is at work. (b)~Served as replicas: the \sg{7} with one to four of its cards at work, then the \sg{3} beside it, each node's requests entering at that node; dashed, whole \sg{7} by the sum, with one server a card and with two. (c)~The same for the draw at the wall, a day of it; at \rlScale{} PFLOPS, the \sg{7} whole and one card of each. (d)~One request, its layers on the cards drawn (the \sg{1}'s card holds part of them in system memory): its compute and, at a join, two round trips of the path; dashed, by the sum of parts that we timed. (e)~Each node by its cards at work. (f)~One card of the \sg{3} under one server by the requests in flight, with what each request gets; at the right, two to four servers on it, by the requests that they hold together.}\label{fig:qwen4pool}
\end{figure*}
\end{appwide}
\begin{multicols}{2}
\small
\emph{One model, relation by relation.} Figure~\ref{fig:qwen4pool} draws Figure~\ref{fig:compose} for Qwen4-35B-A3B~\cite{qwen4moe}, a mixture of experts whose \qfFileGb\,GB at 4 bits leave \qfCardGb\,GB on a card and \qfTablesGb\,GB of lookup tables in system memory: a 96\,GB card holds it, the smaller cards do not. A tenant can take a node of such cards in part, so the figure counts cards at work.

\emph{One request} takes \qfOneMs\,ms a token on one card (\qfOneTps{} tokens/s) and \qfTwoMs\,ms with its layers on two cards of one node. At a join a token of this model waits \qfJoinTrips{} round trips of the path, where the reference model waits \qfRefTrips{} with either build of the engine (through an emulated leg between two cards of the \sg{7}, \qfJoinSlope{} round trips over \qfJoinBase\,ms). So \qfJoinMs\,ms on a card of the \sg{7} and one of the \sg{3}, over a path of their LAN of \qfJoinRt\,ms, and \qfRelayMs\,ms (\qfRelayTps{} tokens/s) on a card of the \sg{7} and the \sg{0.5}'s card through the relay, \qfRelayRt\,ms away; with \qfRelayLoadN{} requests in flight that join gave \qfRelayLoad{} tokens/s, its prompts crossing the path too. The \sg{1}'s 16\,GB card serves the model by itself, part of it in system memory, at \qfSoneTps{} tokens/s; joined with a card of the \sg{7} over that LAN path, \qfSeTps: a node that serves a model alone needs no join. With the \sg{0.5} through the relay, \qfSlMs\,ms by the sum of parts that we timed. With \qfSoneLoadN{} requests in flight the \sg{1} alone gave \qfSoneLoad{} tokens/s at \qfSoneW\,W: \qfSoneKwh{} million tokens per kWh at its plug.

\emph{As replicas the cards add where they are the limit.} One server holds a card at \qfCard{} tokens/s with 128 requests in flight and at \qfUse\,\% of use; the \sg{7} at work whole then gave \qfSevenTps{} tokens/s, \qfSevenPct\,\% of the sum of its cards alone, and the \sg{3} \qfThreeTps, \qfThreePct\,\%. Two servers fill a card (\qfSrvTwo{} tokens/s; a third takes away): with every card filled the two nodes gave \qfFilledSeven{} and \qfFilledThree, \qfFilledPct\,\% more.

\emph{The draw is a floor and so much a card.} The \sg{7} waits at \qfSevenWait\,W and adds \qfSevenCardW\,W for a card at work, within \qfLineErr\,\% for one to four cards; a card that holds the model and waits settles under \qfHoldCardW\,W. A kWh at its plug returns \qfSevenKwhOne{} million tokens with one card at work and \qfSevenKwh{} with four; by the cards' own draw, \qfCardsOnlyKwh. So \rlScale{} PFLOPS give \qfExTps{} million tokens/s by the sum as \qfExWhole{} \sg{7} taken whole, on \qfExMwhWhole\,MWh a day, and \qfExTpsPart{} million as one card of each of \qfExPart, on \qfExMwhPart{} with every floor counted: a node is best taken whole, or shares its floor with what its other cards serve.

\emph{Load is paid in each request's pace} (panel~f): \qfOneTps{} tokens/s alone, \qfLoadMidOwn{} with \qfLoadMid{} in flight, \qfLoadTopOwn{} with 128. A loaded card takes prompts in at \qfPromptRate{} tokens/s and gives \qfGenRate{} out, two rates that read the cell of 512 in and 128 out within \qfMixErr\,\%; alone, a prompt of 200{,}000 tokens waits \qfLongS\,s for its first token.

\end{multicols}
\FloatBarrier\clearpage

\end{document}